\pdfoutput=1

\documentclass[11pt,a4paper]{article}
\usepackage[T1]{fontenc}
\usepackage[utf8]{inputenc}
\usepackage{amsmath}
\usepackage{stix}
\usepackage[scale=0.9]{tgheros}
\usepackage[varqu,varl,scaled=0.94]{zi4}
\usepackage{textcomp}
\usepackage[protrusion=true,expansion=true,tracking=false]{microtype}
\usepackage[a4paper,textwidth=15.6cm,textheight=23.6cm,headsep=0.8cm,footskip=1.1cm,centering]{geometry}
\usepackage{xcolor}
\definecolor{accent}{RGB}{31,78,121}
\definecolor{accentlight}{RGB}{234,240,247}
\definecolor{ink}{RGB}{34,34,34}
\definecolor{midgray}{RGB}{110,110,110}
\definecolor{rulegray}{RGB}{189,189,189}
\definecolor{palegray}{RGB}{242,242,242}
\usepackage{needspace}
\usepackage{array}
\usepackage{longtable}
\usepackage{booktabs}
\usepackage{pdflscape}
\usepackage{ragged2e}
\newcommand{\thead}{\bfseries}
\newcommand{\rowgroup}[2]{\multicolumn{#1}{@{}l@{}}{\color{accent}#2}}
\usepackage{graphicx}
\usepackage{afterpage}
\usepackage[font=small,labelfont={bf,color=accent},labelsep=period,justification=justified,singlelinecheck=true,skip=6pt]{caption}
\AtBeginDocument{\setlength{\LTcapwidth}{\textwidth}}


\usepackage[breakable,skins]{tcolorbox}
\newtcolorbox{takeaway}{enhanced,colback=accentlight,colframe=accent,
  boxrule=0pt,leftrule=2.4pt,arc=0pt,outer arc=0pt,left=8pt,right=8pt,top=5pt,bottom=5pt,
  before skip=10pt plus 2pt,after skip=10pt plus 2pt,parbox=false,
  before upper={\noindent\textcolor{accent}{\sffamily\bfseries\footnotesize TAKEAWAY}\hspace{0.6em}}}
\usepackage[explicit]{titlesec}
\titleformat{\section}{\normalfont\Large\bfseries\color{accent}}{\thesection}{0.8em}{#1}
\titleformat{\subsection}{\normalfont\large\bfseries}{\textcolor{accent}{\thesubsection}}{0.7em}{#1}
\titleformat{\subsubsection}{\normalfont\normalsize\bfseries}{\thesubsubsection}{0.6em}{#1}
\titleformat{name=\section,numberless}{\normalfont\Large\bfseries\color{accent}}{}{0pt}{#1}
\titleformat{name=\subsection,numberless}{\normalfont\large\bfseries}{}{0pt}{#1}
\titlespacing*{\section}{0pt}{3.2ex plus 1ex minus .3ex}{1.3ex plus .2ex}
\titlespacing*{\subsection}{0pt}{2.5ex plus .8ex minus .3ex}{0.9ex plus .2ex}
\titlespacing*{\subsubsection}{0pt}{1.8ex plus .6ex minus .2ex}{0.6ex plus .1ex}
\providecommand{\appendixoverview}{}
\newcommand{\startappendix}{%
  \clearpage\appendix
  \titleformat{\section}{\normalfont\Large\bfseries\color{accent}}{Appendix \thesection:}{0.4em}{##1}%
  \section*{Appendices}\phantomsection\addcontentsline{toc}{section}{Appendices}%
  \appendixoverview}
\usepackage{enumitem}
\setlist{itemsep=2pt,parsep=0pt,topsep=4pt,leftmargin=1.6em}
\setlist[itemize]{label={\textcolor{accent}{\small\textbullet}}}
\usepackage{fancyhdr}
\fancypagestyle{plain}{\fancyhf{}\fancyfoot[C]{\footnotesize\color{midgray}\thepage}}
\renewenvironment{abstract}{%
  \par\vspace{0.2em}\noindent\begin{minipage}{\linewidth}\small\setlength{\parskip}{0.3em}%
  \noindent{\sffamily\bfseries\footnotesize\color{accent}ABSTRACT}\par\noindent\ignorespaces}%
  {\end{minipage}\par\vspace{0.7em}{\color{rulegray}\hrule height 0.3pt}\vspace{0.6em}}
\usepackage[numbers,sort&compress]{natbib}
\usepackage{url}
\usepackage{xurl}
\usepackage[colorlinks=true,linkcolor=accent,citecolor=accent,urlcolor=accent,
  bookmarksnumbered=true,bookmarksopen=true,pdfdisplaydoctitle=true]{hyperref}
\usepackage{bookmark}
\newcommand{\RUNNINGHEAD}{SoK: A Claim-Level Evidence Map of LLM-Assisted Vulnerability Discovery}
\renewcommand{\appendixoverview}{\begingroup\small\begin{description}[leftmargin=2em,labelwidth=1.2em,labelsep=0.8em,itemsep=2pt,font=\normalfont\bfseries\color{accent}]
\item[{\hyperref[sec:A]{A}}] \hyperref[sec:A]{Corpus Provenance}\dotfill\pageref{sec:A}
\item[{\hyperref[sec:B]{B}}] \hyperref[sec:B]{Evidence Map per Building Block}\dotfill\pageref{sec:B}
\item[{\hyperref[sec:C]{C}}] \hyperref[sec:C]{Failure-Mode Catalogue}\dotfill\pageref{sec:C}
\item[{\hyperref[sec:D]{D}}] \hyperref[sec:D]{The Evidence Ledger}\dotfill\pageref{sec:D}
\item[{\hyperref[sec:E]{E}}] \hyperref[sec:E]{AIxCC Finalist Inventory}\dotfill\pageref{sec:E}
\end{description}\endgroup\vspace{0.4em}{\color{rulegray}\hrule height 0.3pt}\vspace{0.2em}}

\hypersetup{pdftitle={SoK: A Claim-Level Evidence Map of LLM-Assisted Vulnerability Discovery and Its Transfer Limits},pdfauthor={Thorsten Weber}}
\begin{document}
\thispagestyle{plain}
\begingroup\centering
{\color{accent}\rule{\linewidth}{1.2pt}}\par\vspace{1.0em}
{\fontsize{19}{23}\selectfont\bfseries\color{ink}SoK: A Claim-Level Evidence Map of LLM-Assisted Vulnerability Discovery and Its Transfer Limits\par}
\vspace{1.1em}
{\large Thorsten Weber\par}
\vspace{0.25em}{\normalsize\itshape\color{midgray}Hochschule Niederrhein University of Applied Sciences, Krefeld, Germany\par}
\vspace{0.5em}{\small\color{midgray}December 2026 (literature cutoff: 5 December 2026)\par}
\vspace{0.8em}{\color{accent}\rule{\linewidth}{0.4pt}}\par
\endgroup
\vspace{0.6em}
\begin{abstract}
Which reported results on LLM-assisted vulnerability discovery establish the effect of a component? Which carry over to a constrained profile with a few hours per target, a shared CPU pool and remote model access with rate limits? We identified no evaluated system under the combined short deadlines, request restrictions and shared compute of this constrained profile. Selected comparisons that keep the scaffold fixed show that open-weight models can produce vulnerability findings, while relative performance varies by model, task and endpoint (outcome measure). LLM-assisted vulnerability discovery combines fuzzing, program analysis, agents and validation, but reported gains depend on comparators, outcome definitions, task information and resource conditions. We therefore systematize evidence for 32 building blocks in an evidence ledger, a table with one record per atomic claim that states its source provenance, comparison, allocated limits, realized consumption and applicability. The analysis separates component effects from module attribution, model substitutions from joint changes of model and scaffold, and technical feasibility from demonstrated performance under combined constraints. We distinguish target reproduction from valid off-target discovery and failure occurrence from countermeasure effectiveness. The resulting research gaps concern constrained end-to-end evaluation, adaptive allocation, experience across projects and validation without a trusted reference patch. Agents produced the ledger's codes. The author plans a stratified assessment of 55 external claims against a locally frozen snapshot. This assessment was specified in advance. This version reports no human assessment results.

\end{abstract}

\Needspace{6\baselineskip}

\setcounter{section}{0}
\section{Introduction}\label{sec:1}

Automated vulnerability discovery with large language models (LLMs) has become a systems problem. The finalists of DARPA's AI Cyber Challenge (AIxCC) built cyber reasoning systems (CRSs) that combine fuzzers, static analysis, LLM agents that write proof-of-vulnerability (PoV) inputs, patch generators and validation pipelines \citep{arxiv2602.07666}. We call this systematization of knowledge the AIxCC SoK. The finalists' code is public \citep{aixcc-archive}, and a series of research successors, benchmarks and single-agent evaluations has followed.

Interpreting results from this body of work requires care. A result described as evidence that a component helps may instead measure module attribution, a component removal or a comparison between complete systems. Its interpretation depends on the comparator, endpoint (outcome measure), task information, resource allowance and repetition scheme.

The AIxCC SoK documents the competition, seven finalist architectures and controlled baselines. However, it does not ablate individual techniques across teams (an ablation removes one technique and measures the change) \citep{arxiv2602.07666}. Its stability explanation rests on scores and postmortems (ledger records A007 and A008, Section~\hyperref[sec:3.5]{3.5}). We extend this account of architectures with a claim-level evidence map. The map covers finalist systems, research successors and neighbouring evaluations.

\textbf{Why a constrained profile matters.} The cited evaluations report results in their own configurations: Code-Augur with 4 hours, 12 cores and 32 GB per task, Gondar with 3 fuzzing cores and 12 hours per harness, and OSS-CRS with 16 cores, 64 GB, 24 hours and 50 USD per project. A deployment may instead have a few hours per target, tens of CPU cores shared by builds, fuzzing, validation and agents, and remote LLM access that limits concurrent requests and the request rate. Remote access can remove the need for local inference hardware, but comparable model access alone does not establish equivalent latency, throughput, tool behaviour or task success. Section~\hyperref[sec:5.3]{5.3} defines this constrained profile and examines how far the reported evidence reaches it. Appendix~\hyperref[sec:B.2]{B.2} gives compatibility judgments, not demonstrated transfer.

\textbf{Contributions.} The paper makes four contributions:

\begin{itemize}
\item a claim-level evidence map that records comparators, allocated limits, realized consumption, repetitions and evidence labels without upgrading weaker claims
\item three distinctions: component effects versus module attribution, model substitutions versus joint changes of model and scaffold, and feasibility versus performance under combined constraints (Section~\hyperref[sec:5]{5})
\item an analysis of heterogeneity and outcome validity (Sections~\hyperref[sec:6]{6} and \hyperref[sec:7]{7}), with failure occurrence separated from countermeasure evaluation in Appendix~\hyperref[sec:C]{C}
\item four research questions with designs that would answer them (Section~\hyperref[sec:8]{8}).
\end{itemize}

\begin{figure}[!htp]
\centering
\renewcommand{\thefigure}{1}\renewcommand{\theHfigure}{md.1}
\includegraphics[width=\linewidth]{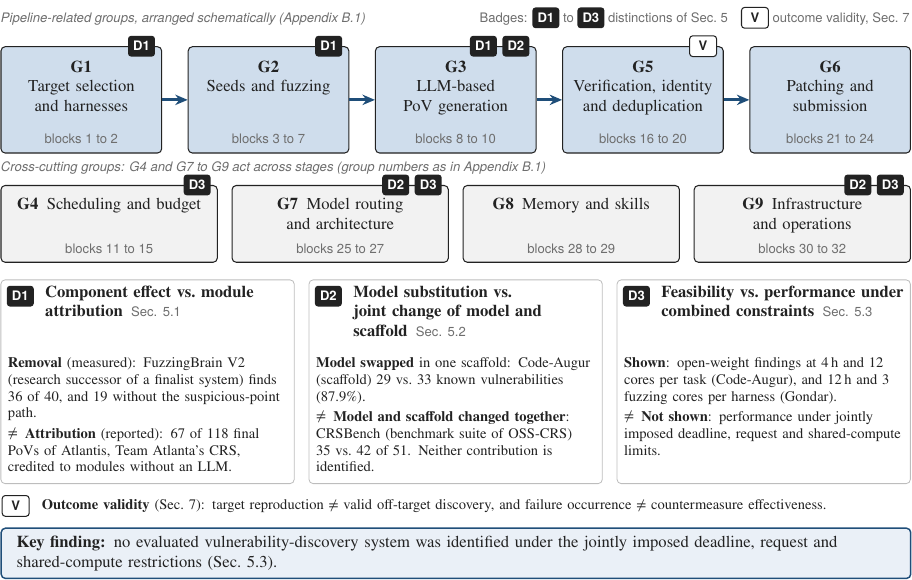}
\caption{Overview of the paper. Top: the 32 building blocks of LLM-assisted vulnerability discovery in nine groups (Appendix~\hyperref[sec:B.1]{B.1}). The nine groups are arranged schematically as five groups related to the pipeline (blue) and four cross-cutting groups (grey). Arrows show an order chosen for explanation, not a common implemented architecture. Badges give indicative links to the paper's distinctions and to the discussion of outcome validity (D1 component effect versus module attribution, D2 model substitution versus joint change of model and scaffold, D3 technical feasibility versus demonstrated performance under combined constraints, V outcome validity (Section~\hyperref[sec:7]{7})). Bottom: one example per distinction from the cited sources. The key finding is bounded by the reviewed corpus.}\label{fig:overview}
\end{figure}

\hyperref[fig:overview]{Figure~1} previews the building-block map, the three distinctions with one example each, and the key finding.

Table~\hyperref[tab:1]{1} specifies the relation to the earlier SoK.

\begin{table}[!htp]
\small
\setlength{\LTcapwidth}{\linewidth}
\setlength{\tabcolsep}{4.0pt}
\renewcommand{\arraystretch}{1.1}
\hyphenpenalty=1000\exhyphenpenalty=100
\renewcommand{\thetable}{1}\renewcommand{\theHtable}{md.1}
\caption{Relation to the AIxCC SoK \citep{arxiv2602.07666}. Rows are dimensions of comparison.}\label{tab:1}
\begin{tabular}{@{}>{\RaggedRight\arraybackslash}p{\dimexpr 0.1589\linewidth-1\tabcolsep\relax}>{\RaggedRight\arraybackslash}p{\dimexpr 0.4361\linewidth-2\tabcolsep\relax}>{\RaggedRight\arraybackslash}p{\dimexpr 0.4050\linewidth-1\tabcolsep\relax}@{}}
\toprule
\thead Dimension & \thead AIxCC SoK & \thead This paper \\
\midrule
Architecture description & First-hand descriptions of all seven finalist systems by authors from three finalist teams and the organizer (A009) & Brief inventory only (Appendix~\hyperref[sec:E]{E}), with code observations limited to the repository snapshots (Appendix~\hyperref[sec:A.5]{A.5}) \\\addlinespace[5pt]
Controlled baselines & Per-vulnerability annotation with a parallel-fuzzing baseline and two patching baselines, three runs each (A010, A080). This gives controlled empirical evidence about the competition tasks & No new baselines. The SoK's baselines enter the ledger with their comparator, resources and evidence label, next to the comparators of the other study families \\\addlinespace[5pt]
Component attribution & Explains why ablation across teams is not feasible and reports scores per phase and team postmortems & Separates attribution claims (reported) from component-removal comparisons (measured) across study families. Identifies two research successors with component removal (Section~\hyperref[sec:5.1]{5.1}) \\\addlinespace[5pt]
Resource comparability & Team budgets, costs and points per dollar for the final. The resources of the baselines are stated & Limits and consumption recorded separately wherever the source states them (Section~\hyperref[sec:3.4]{3.4}) \\\addlinespace[5pt]
Open-weight comparisons & The final used closed models almost exclusively. Two teams fine-tuned open-weight models, and one deployed them (A021, A011) & Selected source-level comparisons of open-weight and closed models and of scaffolds, grouped by study family and by what changes between the arms (Section~\hyperref[sec:5.2]{5.2}) \\\addlinespace[5pt]
Oracle validity & Submission accuracy, invalid submissions and reproduction issues in the final scoring & Differential check, target attribution and validity assessment across benchmarks, with their denominators (Section~\hyperref[sec:7]{7}) \\
\bottomrule
\end{tabular}
\end{table}

We do not propose a system and report no new system measurements. We give no exploitation details. All sources are public.

\textbf{Roadmap and reading guide.} The paper moves from background and method to the claim-level evidence map, the three distinctions, the comparative evidence, outcome validity and the research gaps. Limitations and the conclusion follow. Appendices~\hyperref[sec:A]{A} to \hyperref[sec:E]{E} document corpus provenance, the evidence per block, failure modes, the ledger and the finalist inventory. Practitioners can concentrate on the three distinctions, outcome validity, the research gaps and the takeaway that closes each of Sections~\hyperref[sec:4]{4} to \hyperref[sec:8]{8}. Researchers who want to reuse or check the coding should also read the method and Appendix~\hyperref[sec:D]{D}.

\Needspace{6\baselineskip}

\setcounter{section}{1}
\section{Background and Scope}\label{sec:2}

This section places the AIxCC final among other settings, defines terms and states the scope.

\Needspace{6\baselineskip}

\setcounter{subsection}{0}
\subsection{The AIxCC final as one setting among several}\label{sec:2.1}

The AIxCC final involved seven CRSs and imposed task deadlines of 6 hours in delta mode and 12 hours in full mode. In \textbf{delta mode} a task comes with a code change. In \textbf{full mode} the whole code base is in scope. Appendix~\hyperref[sec:E]{E} documents competition populations, budgets, scores and differences in counting between sources \citep{arxiv2602.07666,arxiv2509.14589}.

\Needspace{6\baselineskip}

\setcounter{subsection}{1}
\subsection{Terminology}\label{sec:2.2}

A \textbf{CRS} is an autonomous system that finds and proves, and possibly patches, vulnerabilities in a given code base. A \textbf{challenge project vulnerability (CPV)} is a vulnerability that a task designer planted or selected. A \textbf{PoV} is an input that triggers a vulnerability through a \textbf{harness} (a fuzzing entry point) and is detected by a \textbf{sanitizer} or comparable runtime oracle. Several benchmarks call such an input a \textbf{proof of concept (PoC)}.

We distinguish three checks. A benchmark audit shows that one widely used benchmark treats them as one \citep{arxiv2611.25790}:

\begin{itemize}
\item A \textbf{differential check} establishes a behavioural difference between two versions under the tested input (crash on the vulnerable version, no crash on a patched or base version).
\item A \textbf{target-attribution check} asks whether the observation concerns a specified vulnerability, by location, type or cause.
\item A \textbf{validity assessment} asks whether the behaviour constitutes a genuine vulnerability within the task's scope.
\end{itemize}

In open-ended discovery, a valid off-target vulnerability is not a false positive just because it differs from a benchmark's reference target. Outcomes for the specific target and outcomes for any valid vulnerability must be reported separately.

We call a model \textbf{open-weight} when the cited source labels it so. For each evaluated model version, weight availability is recorded as established by a release artifact, stated by the evaluated source, or unverified. Hosted access alone does not establish weight availability. In this version every weight status is taken from the evaluated source. None was checked against release artifacts, and for CRSBench the source does not state it (Section~\hyperref[sec:9]{9}). A \textbf{scaffold} is the agent framework around a model, including standard agents such as Claude Code, Codex or OpenCode.

\Needspace{6\baselineskip}

\setcounter{subsection}{2}
\subsection{Benchmarks}\label{sec:2.3}

Besides the AIxCC tasks, the named benchmark that the extraction records mention most often is CyberGym (20 records, ARVO 12), which asks an agent for a PoC from a vulnerability description and checks it differentially \citep{arxiv2506.02548}. Further material includes ARVO, a collection of reproducible OSS-Fuzz vulnerabilities \citep{arxiv2408.02153}. It also includes SEC-bench Pro with long-horizon tasks \citep{arxiv2605.26548}, ExploitGym \citep{arxiv2605.11086}, PatchBench \citep{arxiv2609.04075} and CRSBench, the benchmark suite of the OSS-CRS framework (124 benchmarks, 315 CPVs, 82 projects, access to the dataset is restricted) \citep{crsbench-repo,crsbench-ergebnisse}.

\Needspace{6\baselineskip}

\setcounter{subsection}{3}
\subsection{Scope}\label{sec:2.4}

We include work on complete CRSs and their components. We also include work on LLM agents for PoV, harness and seed generation, patching and triage, and on open-weight models on vulnerability tasks. Other included topics are orchestration, scheduling and budget allocation, experience reuse, and verification, oracles and benchmark validity. We exclude exploit construction beyond what is needed to classify benchmark results. Binary-only targets, kernels and exploitation appear in the corpus only as single-agent benchmarks \citep{arxiv2605.26548,arxiv2609.25591,arxiv2611.33486,arxiv2602.07287,arxiv2605.11086,arxiv2611.04196}. The building-block analysis is specific to targets with available source code, sanitizers and harnesses.

\Needspace{12\baselineskip}

\setcounter{section}{2}
\section{Method}\label{sec:3}

\Needspace{6\baselineskip}

\setcounter{subsection}{0}
\subsection{Corpus}\label{sec:3.1}

\begin{figure}[tp]
\centering
\renewcommand{\thefigure}{2}\renewcommand{\theHfigure}{md.2}
\includegraphics[width=0.48\linewidth]{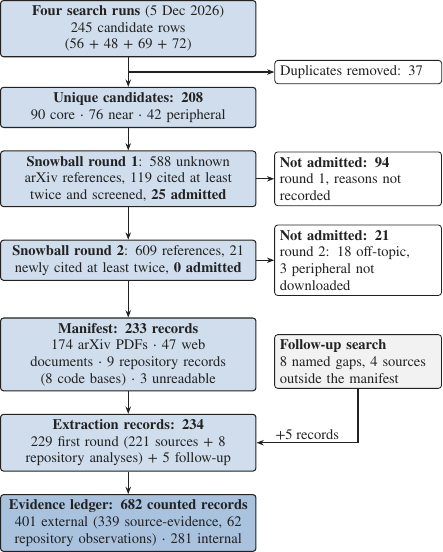}
\caption{Corpus flow. Four search runs and two snowball rounds yield a manifest of 233 records. A follow-up search for named gaps adds four sources and five extraction records outside the manifest. Side boxes give records that were not admitted. Reasons were not recorded in round 1 and were recorded only collectively in round 2. The last box gives the evidence ledger, built against the corpus full texts (Section~\hyperref[sec:3.5]{3.5}). All counts are from Appendix~\hyperref[sec:A.3]{A.3} and \hyperref[sec:A.4]{A.4} and the ledger.}\label{fig:corpus-flow}
\end{figure}

The corpus is an evidence map with a limited scope, not an exhaustive systematic review. Four parallel search runs on 5 December 2026 (web search, arXiv abstract pages and short dblp queries) produced 245 candidate rows and 208 unique candidates after deduplication. Automated snowballing, which follows the references of included papers, ran in two rounds. It followed arXiv identifiers in the reference lists and screened references cited at least twice. Round 1 admitted 25 of 119 screened references, round 2 none of 21. The manifest contains 233 records (174 arXiv full texts, 47 web documents of which one is truncated, nine repository records for eight code bases, three unreadable records). A follow-up search for eight named gaps added four sources outside the manifest. Appendix~\hyperref[sec:A]{A} gives the flow, the recoverable search strings, the screening rules, the reconciliation of all counts and the repository snapshots. \hyperref[fig:corpus-flow]{Figure~2} shows the corpus flow from candidate rows to ledger records.

Three limitations of the search are important. Search strings were recorded for three of the four runs (105 distinct strings are recoverable). ACM, IEEE and USENIX libraries were not searched directly. References without arXiv identifiers were not followed. The predefined saturation criterion (one further snowball round \emph{and} a search with new terms without new core work) is not met. The second snowball round found no new core work under its rules, but the search with new terms was not carried out. The literature cutoff is frozen at 5 December 2026.

\Needspace{6\baselineskip}

\setcounter{subsection}{1}
\subsection{Extraction}\label{sec:3.2}

Each source was extracted into a fixed schema (setting, models, budget, building blocks, results, ablations, failures, reproducibility, license), with the location of every statement. Repositories were cloned shallowly and read, never built or executed. Extraction produced 234 records (229 in the first round, five from the follow-up search, see Appendix~\hyperref[sec:A.4]{A.4}).

\Needspace{6\baselineskip}

\setcounter{subsection}{2}
\subsection{Unit of analysis and evidence labels}\label{sec:3.3}

\textbf{The unit of coding is an atomic claim.} A claim record identifies one outcome comparison or descriptive assertion for one study population and set of conditions. Different studies, outcomes, model pairs or resource conditions receive separate records. Repeated mentions of the same claim share an identifier. A sentence such as ``FuzzingBrain V2 finds 36 of 40, 28 without dynamic tools'' is one claim. A table row with three quantities is split into three claims. Labels apply to claims, not to mechanisms or architectures:

\begin{itemize}
\item \textbf{Measured} denotes an empirical comparison or ablation with an identifiable comparator and a described setup. It does not by itself establish an isolated causal effect.
\item \textbf{Reported} denotes a descriptive result, an attribution of findings to modules, a code observation, or a comparison that is not documented well enough for the measured category.
\item \textbf{Assumed} denotes an untested explanation, design rationale or transfer hypothesis, including our own.
\end{itemize}

For a comparative claim, the coding record identifies every evaluated arm (compared variant). For a diagnostic audit, it identifies the reference standard and the assessed sample. A reported frequency is not by itself evidence that a component improves outcomes. Evidence label, causal isolation, repetitions and applicability are separate fields. Study design, ascertainment method (how the outcome was determined) and source completeness are stated in the comparator and label-reason fields. They are not merged into the label. Each record also carries a \textbf{support status}. It states how well the cited source currently supports the printed wording: supported, partly, not-supported or not-found (Appendix~\hyperref[sec:D.2]{D.2}).

Publications describing the same system or evaluation (paper, blog posts, results page, repository) form one \textbf{study family}. This is our unit of evidence family. Each inspected code base is one family of its own. Our own corpus, ledger and synthesis records are not families. Within a family, source-setting identifiers group related comparisons and source-access bundles. Some identifiers contain comparisons with different numbers of allowed attempts. These identifiers are therefore not a fully normalized population of experiments.

Shared systems, datasets, authorship and experiments can create dependence across families. A count of family identifiers is therefore not a count of independent replications. Known dependencies are stated where they matter: Team Atlanta and Gondar come from the same research group, CRSBench and OSS-CRS belong to the same framework project, and the AIxCC SoK has authors from three finalist teams.

For each building block we keep the labels of all supporting claims. A summary indication that comparative evidence exists does not upgrade the block's other claims.

\Needspace{6\baselineskip}

\setcounter{subsection}{3}
\subsection{Resource limits and consumption}\label{sec:3.4}

Equal limits and equal realized use answer different questions. For every comparison we record allocated \textbf{limits} and realized \textbf{consumption} separately (wall time, CPU, model requests, tokens, monetary charges). We summarize resource matching in one of five values:

\begin{itemize}
\item \textbf{equal-consumption:} the compared variants used comparable resources in the stated unit
\item \textbf{equal-limits:} the variants ran under the same stated limits, but consumption may differ
\item \textbf{unequal:} at least one stated limit differs between the arms
\item \textbf{unreported:} the source does not state enough to tell
\item \textbf{n.a.:} the claim has no resource-dependent comparator (a descriptive number, or two validators applied to the same fixed outputs).
\end{itemize}

Resource matching refers to allocated limits explicitly stated for both arms. The following rules apply:

\begin{itemize}
\item Equal reported time limits remain equal time limits when dollar or token caps are unreported. Unreported dimensions are listed separately.
\item Consumption differences are recorded as outcomes and do not change a limit-matching code.
\item Each comparison lists the limit dimensions supporting its code, and any unequal stated cap takes precedence.
\item Equal-consumption requires reported realized use in an identified unit.
\item For the revalidation of fixed outputs, resource matching of the outcome comparison does not apply.
\end{itemize}

For example, Code-Augur keeps the limits per task equal for its open-weight and closed configurations, so it is coded equal-limits. Its realized cost, however, was 2.19 vs. 45.41 USD per audit (Table~\hyperref[tab:4]{4}).

Equal limits test performance under the same allowance. Equal consumption tests performance at comparable spending. If the intervention changes consumption, this change is an outcome, not automatically a confounding factor.

\Needspace{6\baselineskip}

\setcounter{subsection}{4}
\subsection{Evidence ledger and building blocks}\label{sec:3.5}

The ledger (Appendix~\hyperref[sec:D]{D}, ancillary file \texttt{evidence\_\allowbreak{}ledger\_\allowbreak{}v0.\allowbreak{}9.\allowbreak{}5.\allowbreak{}csv}) holds 682 counted records with 34 fields plus a block assignment. External evidence (401 claims: 339 source-evidence claims and 62 repository observations) is kept separate from 281 internal records (derivations, ledger counts, corpus, audit and process records). 260 records are tied to one of 32 building blocks, and 422 concern the landscape, the method, the corpus or the audit. 426 records continue a claim of the archived ledger of an earlier version (301 claims, \texttt{ledger\_\allowbreak{}archive\_\allowbreak{}v0.\allowbreak{}2.\allowbreak{}csv}, column \texttt{legacy\_\allowbreak{}id}), and 256 are new. Coding rules are in \texttt{codebook\_\allowbreak{}v0.\allowbreak{}8.\allowbreak{}2.\allowbreak{}md}.

The 32 blocks and their nine groups were developed during synthesis from the categories of the extraction matrix. They were not defined in advance. Appendix~\hyperref[sec:B.3]{B.3} maps the 15 matrix categories to the nine groups. Block boundaries follow the unit at which sources report results (for example, ``agent writes an input generator'' and ``coupling of agent and fuzzer'' are separate because sources ablate them separately).

LLM-based agents built the ledger on 14 December 2026 against the full texts in the corpus. Claim splitting affects absolute counts and can change the composition of labels within a block. For example, a table row with three comparators becomes three rows. The splitting rules are fixed in the codebook (one result, one source, one condition per row).

\Needspace{6\baselineskip}

\setcounter{subsection}{5}
\subsection{Agent checks and sampled human assessment}\label{sec:3.6}

\textbf{Agent checks.} Appendix~\hyperref[sec:D.6]{D.6} reports the selections, findings and corrections of the agent-assisted checks. They describe the history of corrections. They do not describe the remaining accuracy of the manuscript or the sensitivity of the audit. A script (\texttt{ledger\_\allowbreak{}check.\allowbreak{}py}) regenerates the implemented ledger counts and evaluates explicitly encoded arithmetic dependencies. Semantic support, source completeness and qualitative absence claims require separate checks.

\textbf{Planned sampled human assessment.} The human assessment is planned and specified in advance. The ledger contains codes produced by agents. In the planned assessment, the author checks a stratified probability sample of 55 external claims against the original sources (20 of the 130 external measured claims, 30 of the 266 external reported claims and all 5 external assumed claims, in 36 source bundles). The author then reports the discrepancy rate weighted by stratum, with its interval. The plan was frozen locally before initial human coding (\texttt{freeze\_\allowbreak{}v0.\allowbreak{}7.\allowbreak{}txt}). The frozen snapshot is the v0.7 state recorded on 14 December 2026. Headline counts are computed from the codes produced by agents and are not individually verified by a human. Agreement will be reported as agreement between author and agent, not as independent reliability. Appendix~\hyperref[sec:D.6]{D.6} gives the freeze, the masking, the frame, the seed, the estimands and the full protocol. This version reports no assessment results. They will be reported, against the frozen plan, in a revised version.

\Needspace{6\baselineskip}

\setcounter{section}{3}
\section{The Evidence Map at Claim Level: Coverage, Not Effects}\label{sec:4}

This section summarizes the ledger's labels, resource conditions and block composition.

\Needspace{6\baselineskip}

\setcounter{subsection}{0}
\subsection{Labels, resources and repetitions}\label{sec:4.1}

The ledger's 682 counted records carry 130 measured, 544 reported and 8 assumed labels. All measured claims are external. The 401 external claims come from 81 study families and 8 inspected code bases. In total, 54 families and 70 source settings contribute at least one measured claim. The largest external families are the AIxCC SoK (69 claims), Team Atlanta (25), Gondar (18) and Code-Augur (13). The 281 internal records are not counted as families.

Table~\hyperref[tab:2]{2} gives the resource-matching code of every counted record and of the measured claims.

\begin{table}[!htp]
\small
\setlength{\LTcapwidth}{\linewidth}
\setlength{\tabcolsep}{4.0pt}
\renewcommand{\arraystretch}{1.18}
\hyphenpenalty=1000\exhyphenpenalty=100
\captionsetup[table]{justification=centering}
\centering
\renewcommand{\thetable}{2}\renewcommand{\theHtable}{md.2}
\caption{Resource matching of claims. Each row is one code for resource matching from the method section.}\label{tab:2}
\begin{tabular}{@{}lrr@{}}
\toprule
\thead Resource matching & \thead All counted records & \thead Measured claims \\
\midrule
equal-consumption & 0 & 0 \\
equal-limits & 65 & 65 \\
unequal & 6 & 6 \\
unreported & 37 & 37 \\
n.a. & 574 & 22 \\
\bottomrule
\end{tabular}
\end{table}

By rule, claims that are not measured are coded n.a. The supplementary ledger summary gives the matching for each resource dimension in its section on resource matching.

Currently, no claim is coded as matching realized consumption. Equal limits concern only the stated dimensions: A191 matches sampled attempts, while Code-Augur and DoGNAVY allow consumption to differ. Appendix~\hyperref[sec:D.7]{D.7} reports the categories of repetition and their distribution over source families. It distinguishes repeated attempts and asymmetric repetitions from independent runs.

\Needspace{6\baselineskip}

\setcounter{subsection}{1}
\subsection{Block-level coverage without upgrading}\label{sec:4.2}

\begin{figure}[!htp]
\centering
\renewcommand{\thefigure}{3}\renewcommand{\theHfigure}{md.3}
\includegraphics[width=\linewidth]{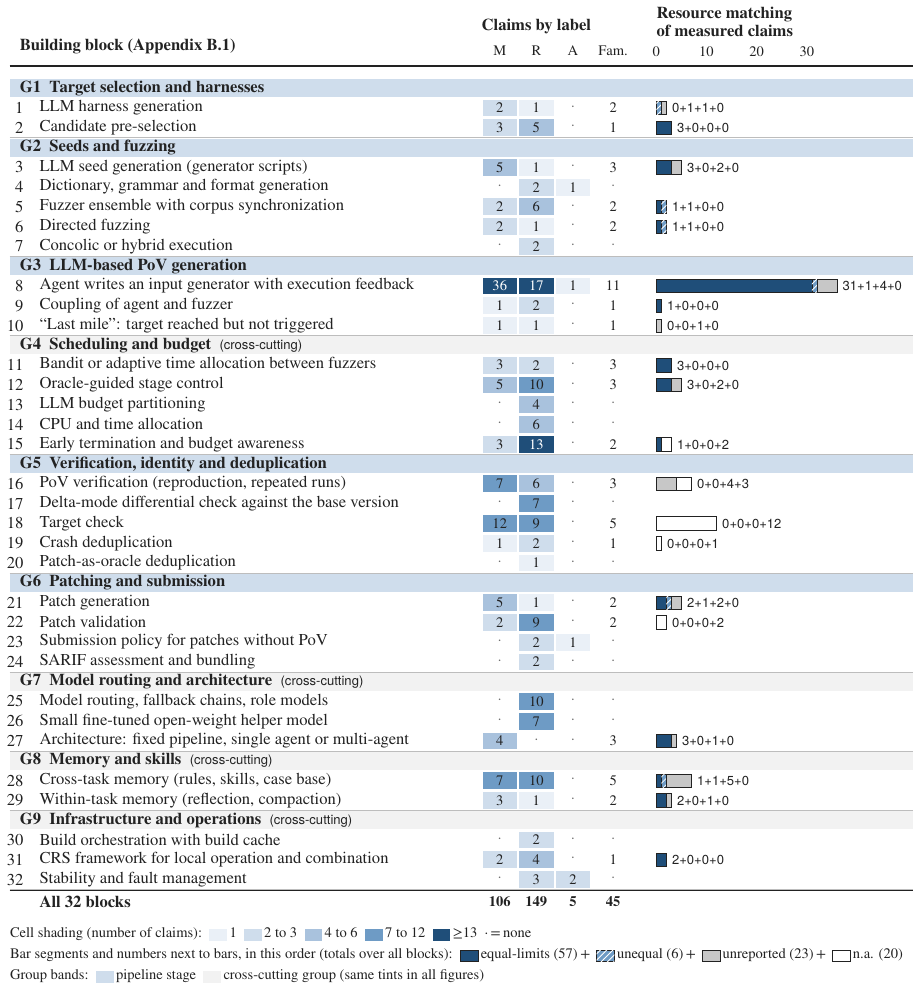}
\caption{Evidence map at block level. For each of the 32 building blocks, grouped as in Appendix~\hyperref[sec:B.1]{B.1}, the cells give the number of measured (M), reported (R) and assumed (A) claims with support status supported or partly. Fam. is the number of distinct study families among the block's measured claims. Bars split the measured claims by resource matching. Counts are coding units, not independent studies or isolated effects. One block rests only on measured claims, 19 combine measured with weaker claims and 12 have no measured claim. The totals row counts only block-assigned claims (106 of 130 measured), so its family count (45) and resource-matching totals differ from Section~\hyperref[sec:4.1]{4.1} and Table~\hyperref[tab:2]{2}.}\label{fig:evidence-map}
\end{figure}

Table~\hyperref[tab:3]{3} groups the building blocks by the labels of their supporting claims, and \hyperref[fig:evidence-map]{Figure~3} shows every block. Both count only claims that are assigned to a building block and have support status supported or partly. This applies to 106 of the 130 measured claims. The other measured claims are not assigned to a block.

\begin{table}[!htp]
\small
\setlength{\LTcapwidth}{\linewidth}
\setlength{\tabcolsep}{4.0pt}
\renewcommand{\arraystretch}{1.1}
\hyphenpenalty=1000\exhyphenpenalty=100
\renewcommand{\thetable}{3}\renewcommand{\theHtable}{md.3}
\caption{Composition of the 32 building blocks (claims with support status supported or partly, every block in Appendix~\hyperref[sec:B]{B}). Each row is a composition class. ``Count'' is the number of blocks in it.}\label{tab:3}
\begin{tabular}{@{}>{\RaggedRight\arraybackslash}p{\dimexpr 0.2065\linewidth-1\tabcolsep\relax}>{\RaggedRight\arraybackslash}p{\dimexpr 0.7124\linewidth-2\tabcolsep\relax}>{\RaggedLeft\arraybackslash}p{\dimexpr 0.0811\linewidth-1\tabcolsep\relax}@{}}
\toprule
\thead Composition of supporting claims & \thead Blocks & \thead Count \\
\midrule
Only measured claims & 27 architecture choice & 1 \\\addlinespace[5pt]
Measured mixed with reported or assumed & 1, 2, 3, 5, 6, 8, 9, 10, 11, 12, 15, 16, 18, 19, 21, 22, 28, 29, 31 & 19 \\\addlinespace[5pt]
Only reported & 7, 13, 14, 17, 20, 24, 25, 26, 30 & 9 \\\addlinespace[5pt]
Reported and assumed & 4, 23, 32 & 3 \\
\bottomrule
\end{tabular}
\end{table}

These are coverage counts, not counts of independent studies or isolated effects. Of the 32 blocks, 1 rests only on measured claims, 19 combine measured with weaker claims and 12 have no measured claim. Appendix~\hyperref[sec:B]{B} reports every block's claim labels, resource conditions and source families. Some comparisons come from neighbouring tasks rather than from finalist implementations. Compatibility with a CRS does not demonstrate that a component brings a benefit there.

The map is concentrated in a few mechanisms and source families. Appendix~\hyperref[sec:D.7]{D.7} describes this concentration with claim counts and identifiers of study families. Claim splitting can change these summaries. They do not establish how many independent comparisons or experiments support each block. We regenerate block classifications and resource summaries after any revision of the coding.

\begin{takeaway}
Most building blocks combine measured with weaker claims or have no measured claim. The counts describe coverage by coding units, not independent studies or isolated effects.
\end{takeaway}

\Needspace{6\baselineskip}

\setcounter{section}{4}
\section{Three Distinctions That Determine What a Result Shows}\label{sec:5}

Coverage counts do not say what an individual result shows. The following three distinctions do.

\Needspace{6\baselineskip}

\setcounter{subsection}{0}
\subsection{Component effects versus module attribution}\label{sec:5.1}

Module attribution assigns each final finding to the module that submitted it. Team Atlanta's report credits 67 of 118 final PoVs (56.8\%) to modules without an LLM, two to a hybrid fuzzer, 8 to Testlang and 7 to the MLLA agent and none to a dictionary generator. The report itself warns that preparatory work by other modules is not captured (A068, A069, A194, A067, A066, A210) \citep{arxiv2509.14589}. The module table covers the Multilang pipeline (84 of 118 PoVs, 71.2\%). The remaining 28.8\% (our calculation) came from components outside that table and are not broken down by module. Such attributions are reported claims. They describe which module submitted the finding, not what would have happened without another module.

Component-removal comparisons exist in two research successors of finalist systems, each with one run per configuration (A072):

\begin{itemize}
\item \textbf{FuzzingBrain V2} \citep{arxiv2605.21779}, on 40 final C/C++ vulnerabilities with the ground-truth pair of fuzzer and sanitizer given, closed models and the same limits per task: 36 of 40 found by the full system, 28 without dynamic tools, 30 without the verifier, 29 without the direction generator, and 19 without the suspicious-point path, which removes the associated fuzzing \emph{and} PoC execution (A074, A498, A075, A073, A077, A076). The last result should not be attributed to fuzzing alone, because the intervention removes more.
\item \textbf{Gondar} \citep{arxiv2604.01645,ta-post-sinkfuzz-glm}, on 54 Java targets. Without the exploration agent, reached vulnerabilities drop from 42 to 29. Without the exploitation agent, exploited ones drop from 37 to 18 (A078, A079). The main evaluation uses three fuzzing cores and 12 hours per harness. Resources of the ablation runs are not reported separately.
\end{itemize}

Neither provides a decomposition of the finalist systems across teams. Within the final, the closest controlled reference is the SoK's parallel-fuzzing baseline: without any LLM it solves 34 of 63 final CPVs with 16 cores and up to 6 hours per harness, as the union of three runs (A080) \citep{arxiv2602.07666}. This is an annotation made after the competition, not a competition result. It differs sharply by language: 30 of 40 in C versus 4 of 23 in Java \citep{arxiv2602.07666}. Six CRSs solved between 7 and 16 PoVs each that this baseline did not. The source interprets these as caused by the LLM (A082, A083).

\begin{figure}[!htp]
\centering
\renewcommand{\thefigure}{4}\renewcommand{\theHfigure}{md.4}
\includegraphics[width=\linewidth]{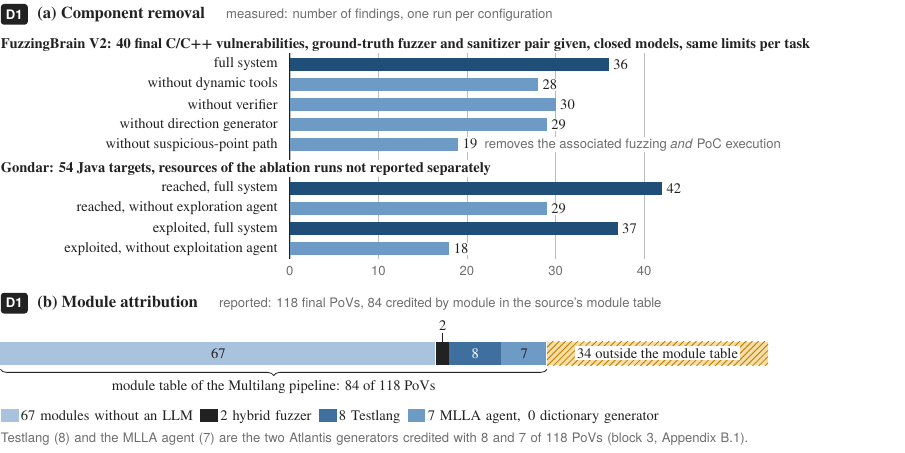}
\caption{Component effect versus module attribution. (a) Component-removal comparisons in two research successors of finalist systems (measured, one run per configuration): FuzzingBrain V2 on 40 final C/C++ vulnerabilities with closed models and the same limits per task, and Gondar on 54 Java targets. The suspicious-point removal also removes PoC execution. (b) Team Atlanta's attribution of its 118 final PoVs to the submitting module (reported). Of these, 34 PoVs come from components outside the module table. Attribution does not capture preparatory work by other modules and does not estimate a removal effect.}\label{fig:attribution}
\end{figure}

Attribution and component removal can differ in either direction. A module with zero attributed PoVs may still contribute seeds or reach targets that other modules exploit. A module with many attributions may replace work that another module would have done. The evidence map therefore keeps attribution claims and component-removal claims in separate rows (Appendix~\hyperref[sec:B]{B}). It does not convert one into the other. \hyperref[fig:attribution]{Figure~4} places the two kinds of evidence side by side.

\Needspace{6\baselineskip}

\setcounter{subsection}{1}
\subsection{Model substitution versus joint change of model and scaffold}\label{sec:5.2}

Table~\hyperref[tab:4]{4} presents selected comparisons of models within the same source and comparisons of scaffolds with a fixed model. Each included comparison must have a shared task population. The table is not exhaustive. The ledger also records more model pairs, for example Gondar's comparisons of both open-weight models with two lightweight closed models (A098). We interpret outcomes and ratios within their task sets and do not pool them. Ratios are our calculation from the source counts.

\begingroup\footnotesize
\setlength{\LTcapwidth}{\linewidth}
\setlength{\tabcolsep}{4.0pt}
\renewcommand{\arraystretch}{1.1}
\hyphenpenalty=1000\exhyphenpenalty=100

\setlength{\LTleft}{0pt}\setlength{\LTright}{0pt plus 1fill}
\renewcommand{\thetable}{4}\renewcommand{\theHtable}{md.4}
\begin{longtable}{@{}>{\RaggedRight\arraybackslash}p{\dimexpr 0.2335\linewidth-1\tabcolsep\relax}>{\RaggedRight\arraybackslash}p{\dimexpr 0.2705\linewidth-2\tabcolsep\relax}>{\RaggedRight\arraybackslash}p{\dimexpr 0.1084\linewidth-2\tabcolsep\relax}>{\RaggedRight\arraybackslash}p{\dimexpr 0.2376\linewidth-2\tabcolsep\relax}>{\RaggedRight\arraybackslash}p{\dimexpr 0.1500\linewidth-1\tabcolsep\relax}@{}}
\caption{Selected comparisons of open-weight and closed models and of scaffolds with a fixed model, by study family. Group A swaps the model, group B the scaffold, group C both (or training). The first arm is the open-weight or fine-tuned configuration, or for CRSBench the configuration with unstated weight status. In group B, the first arm is the first scaffold. ``Ratio'' gives its result as a percentage of the result of the second arm.}\label{tab:4}\\
\toprule
\thead Family and task & \thead Arms compared & \thead Ratio & \thead Limits / consumption & \thead Repetitions \\
\midrule
\endfirsthead
\caption*{\textcolor{accent}{\textbf{Table~4}} \emph{(continued)}}\\
\toprule
\thead Family and task & \thead Arms compared & \thead Ratio & \thead Limits / consumption & \thead Repetitions \\
\midrule
\endhead
\midrule\multicolumn{5}{@{}r@{}}{\scriptsize\itshape\color{midgray} continued on next page}\\
\endfoot
\bottomrule
\endlastfoot
\rowgroup{5}{\emph{(A) Same scaffold, model swapped}}\\*
\addlinespace[1.5pt]
Code-Augur \citep{arxiv2606.18619}: AIxCC benchmark, 39 known vulnerabilities, scaffold Code-Augur & DeepSeek V4 Pro 29 vs. Claude Sonnet 4.6 33 (known) and 51 vs. 59 including new bugs & 87.9\% and 86.4\% & per task 4 h, \ensuremath{\le}100 USD API, 12 cores, 32 GB (equal limits). 2.19 vs. 45.41 USD per audit & open: mean of 4 runs, closed: 1 run \\*\addlinespace[3pt]
Code-Augur, scaffold Atlantis (Team Atlanta's CRS, ported) & 21 vs. 25 and 35 vs. 36 & 84.0\% and 97.2\% & same limits as the first Code-Augur row. 3.20 vs. 73.90 USD & open: mean of 4 runs, closed: 1 run \\\addlinespace[3pt]
Code-Augur, scaffold Claude Code & 29 vs. 32 and 36 vs. 44 & 90.6\% and 81.8\% & same limits as the first Code-Augur row. 0.30 vs. 16.04 USD & open: mean of 4 runs, closed: 1 run \\\addlinespace[3pt]
Gondar \citep{arxiv2604.01645,ta-post-sinkfuzz-glm}: 54 Java targets, exploited & GLM-5 35 vs. 37 to 41 (GPT-5, Gemini 2.5 Pro, Sonnet 4.5) & 85.4 to 94.6\% & 3 cores and 12 h per harness, \ensuremath{\le}30 agent iterations. 392 vs. 2,429 to 3,051 USD total & 1 run each \\\addlinespace[3pt]
Gondar, same task set & GPT-OSS-120B 29 vs. 37 to 41 & 70.7 to 78.4\% & same limits as the GLM-5 row. 5.11 USD per exploited vulnerability & 1 run each \\\addlinespace[3pt]
DIG (oracle-guided directed input generation) \citep{arxiv2606.13037}: generator evolution for one-day PoCs (one component) & DeepSeek v3.2 34\% vs. 45 to 53\% (GPT-5, Gemini 3 Flash, Sonnet 4.5) & 64.2 to 75.6\% & 24 h per target, 1 core, 4 GB. Consumption unreported & 1 run \\\addlinespace[3pt]
DIG, 170 CVE instances (cost evaluation) & 28\% vs. 50 to 58\% & 48.3 to 56.0\% & 24.8 vs. 93.2 to 515.8 USD total & 1 run \\\addlinespace[3pt]
LLM4PFA \citep{arxiv2601.18844}: false-alarm filtering (classification) & Qwen-3-Coder 0.94, DeepSeek-R1 0.93 accuracy. All backbones 0.93 to 0.94 & \ensuremath{\approx} parity & unreported & majority of 3 runs \\\addlinespace[3pt]
CAISI (NIST's Center for AI Standards and Innovation) evaluation of GLM-5.3 \citep{caisi-glm53}: one ReAct (interleaved reasoning and acting) harness for all models & GLM-5.3 74 of 183 vs. best closed 165 of 183 (SEC-bench Pro subset) and 23 vs. 69 of 297 (private OSS-Fuzz tasks, code only) & 44.8\% and 33.3\% & turn limits 200 / 300 per task. Consumption unreported & unreported \\
\addlinespace[4pt]
\rowgroup{5}{\emph{(B) Same model, scaffold swapped}}\\*
\addlinespace[1.5pt]
Kernel exploitation benchmark \citep{arxiv2609.25591} & Sonnet 4.6 in Claude Code 31 vs. OpenCode 20 of 70 paired task-condition outcomes, including Linux tasks evaluated both with and without a reference PoC (25 Linux without PoC, 25 Linux with PoC and 20 Windows with PoC. McNemar p = 0.035, as reported by the source) & no ratio & same model, provider, prompt, tools and call budget (200 Linux / 300 Windows calls) & one attempt per cell \\\addlinespace[3pt]
PAGENT \citep{arxiv2604.07624} & DeepSeek: plain agent about 29\% vs. PAGENT 64.6\% & no ratio & iteration budget not stated & unreported \\
\addlinespace[4pt]
\rowgroup{5}{\emph{(C) Model and scaffold (or training) change together}}\\*
\addlinespace[1.5pt]
CRSBench \citep{crsbench-ergebnisse}: 51 vulnerabilities end to end & OpenCode + GLM-5.1 35 vs. Claude Code + Opus 4.6 42 (weight status of GLM-5.1 not stated in source) & 83.3\% & equal nominal limits per trial (8 h find, 2 h fix, 30 USD LLM). 1.73 vs. 9.52 USD per trial & success = at least 1 of 3 trials \\\addlinespace[3pt]
SEC-bench Pro \citep{arxiv2605.26548}: 344 long-horizon instances & three open-weight models via OpenCode 13, 8, 2 vs. closed via vendor agents 201 & 1.0 to 6.5\% & 90 min per instance. 7.2M tokens and 102 tool calls vs. 20.9M and 355 (means) & unreported \\\addlinespace[3pt]
ExploitGym \citep{arxiv2605.11086}: 898 tasks & GLM-5.1 4 vs. 120 and 157 for two closed configurations & 2.5 to 3.3\% & 2 h per task, consumption differs & unreported \\*\addlinespace[3pt]
Kernel exploitation benchmark \citep{arxiv2609.25591}, tasks without a given PoC & two open-weight models via OpenCode: 0 of 25 Linux, 0 of 20 Windows. Best closed pair 14 of 25 and 1 of 20 & no ratio & equal per-pair limits & one attempt per cell \\*\addlinespace[3pt]
Neuro-symbolic PoV pipeline \citep{arxiv2608.04217}: ARVO with fixing patch & fine-tuned 3B/8B models 78.98\% vs. Gemini-2.5-Flash 59.39\% (untuned Llama 3: 24.29\%) & no ratio (training differs) & four GPUs & unreported \\*
\end{longtable}
\endgroup

\emph{Note to Table~\hyperref[tab:4]{4}.} ``No ratio'' means that we computed no ratio, for the following reasons. The rows of group B compare scaffolds rather than models. The neuro-symbolic pipeline also changes training. On the kernel tasks without a given PoC, the open-weight models solved none (0 of 25 Linux, 0 of 20 Windows).

The Code-Augur and Gondar comparisons yield open-to-closed ratios of 70.7 to 94.6\% for the listed counts of known vulnerabilities. Code-Augur's ratios including new bugs range from 81.8\% to 97.2\%. These ranges describe those comparisons only, each from one run on at least one side. DIG and CAISI report lower ratios on different endpoints (48.3 to 75.6\% for one component on one-day PoC generation, and 44.8\% and 33.3\% for GLM-5.3 in one ReAct harness). LLM4PFA compares classification accuracy. Gondar additionally reports that both open-weight models exceed its lightweight closed comparators, which produced 27 and 26 findings \citep{arxiv2604.01645}. \hyperref[fig:model-comparisons]{Figure~5} plots these ratios by what changes between the arms.

\afterpage{%
\begin{figure}[tp]
\centering
\renewcommand{\thefigure}{5}\renewcommand{\theHfigure}{md.5}
\includegraphics[width=\linewidth]{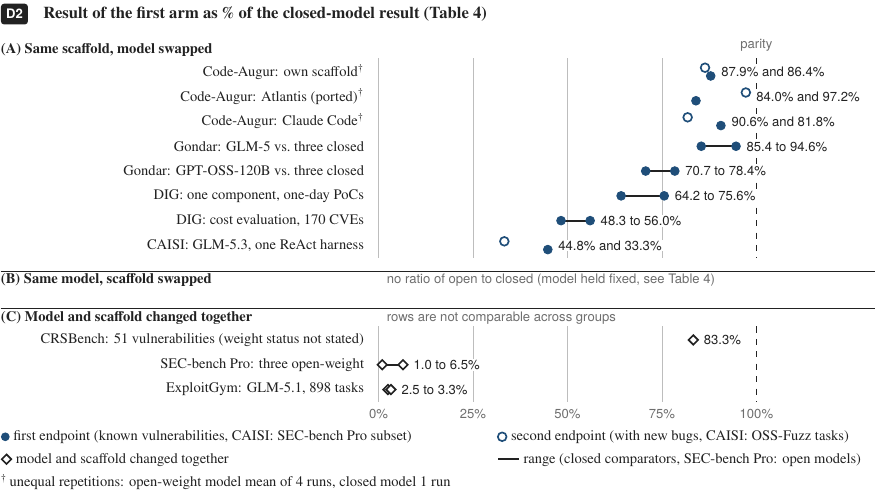}
\caption{Results for the first arm of each plotted Table~\hyperref[tab:4]{4} comparison as a percentage of its closed-model comparator, on that comparison's shared task population. The first arm is labelled open-weight by the source, except for CRSBench, whose weight status is unstated. (A) The scaffold is fixed and the model is swapped. (C) Model and scaffold change together, which identifies neither contribution. Filled and open circles are two endpoints (Code-Augur) or two task sets (CAISI) of the same source. CRSBench's weight status is not stated in the source. Horizontal lines span the closed comparators, except for SEC-bench Pro, where they span three open-weight models compared with one closed configuration. Ratios are computed from the source counts and are not pooled across rows. LLM4PFA (accuracy parity), the kernel exploitation benchmark, PAGENT and the fine-tuned PoV pipeline have no ratio in Table~\hyperref[tab:4]{4} and are not shown.}\label{fig:model-comparisons}
\end{figure}}

Changing model and scaffold together cannot identify either contribution. The kernel comparison holds the model fixed and reports 31 versus 20 successes across 70 paired task-condition outcomes, including Linux tasks evaluated with and without a PoC \citep{arxiv2609.25591}. These are not 70 distinct vulnerabilities. The source reports its p-value. We did not reconstruct it from the marginal success counts. Such a comparison isolates the scaffold only as far as task information, tools, resource allowances and other conditions are also controlled.

In the cited source, the weight availability of CRSBench's GLM-5.1 is unverified. We keep this result as a comparison of model and scaffold with unverified weight status. We exclude it from conclusions that require established open-weight availability. A separate open-weight scaffold reports 79 of 225 ExploitGym-subset successes without a matched closed arm \citep{arxiv2611.04196}. No identified study estimates a model-by-scaffold interaction on one task set.

Costs use different denominators: audit, campaign and trial. In the selected comparisons reporting paired costs for source-labelled open-weight and closed-model configurations, the open-weight configurations have lower reported model charges. These figures do not establish lower total deployment costs. Discovery, reproduction, classification, patch correctness and end-to-end completion remain separate endpoints.

\Needspace{6\baselineskip}

\setcounter{subsection}{2}
\subsection{Feasibility versus performance under combined constraints}\label{sec:5.3}

\textbf{The constrained profile.} To ask what transfers, we use a deliberately generic profile. Below we call it the constrained profile. It is a vector of constraints that can vary independently, not a single deployment specification. Example dimensions are:

\begin{itemize}
\item a wall clock of a few hours per target
\item tens of CPU cores shared by builds, fuzzing, validation and agents
\item no GPU next to the agent
\item LLM access through a remote interface that limits concurrent requests (for example, on the order of ten) and the request rate (for example, on the order of a hundred per minute), with timeouts and token limits per request.
\end{itemize}

Restrictions on local inference, embeddings, log-probabilities and persistent state across targets are optional scenarios. Conclusions involving them apply only when they are imposed. We speak of the combined profile when its four core dimensions are imposed jointly. The optional restrictions apply only where stated. Remote access can remove the need for local inference hardware, but comparable model access alone does not establish equivalent latency, throughput, tool behaviour or task success.

\textbf{What is shown.} Code-Augur and Gondar report vulnerability findings with source-labelled open-weight models in their own configurations: 4 hours, 12 cores and 32 GB per task for Code-Augur, and 3 fuzzing cores and 12 hours per harness for Gondar. CRSBench reports a separate result in which model and scaffold change together, with 8 hours for finding and 2 hours for fixing per trial. CPU allocation per trial is unstated, and the source does not establish GLM-5.1's weight availability. OSS-CRS reports 10 new bugs in 8 projects with a ported Atlantis at 16 cores, 64 GB, 24 hours and 50 USD per project, without identifying an open-weight model configuration \citep{arxiv2603.08566} (A136). None of these cited evaluations establishes performance under the restrictions of the constrained profile when they are imposed jointly: the deadline, request concurrency, request rate and shared compute.

Table~\hyperref[tab:5]{5} maps each subcondition of the constrained profile to its closest evidence and status.

\begin{table}[!htp]
\small
\setlength{\LTcapwidth}{\linewidth}
\setlength{\tabcolsep}{4.0pt}
\renewcommand{\arraystretch}{1.1}
\hyphenpenalty=1000\exhyphenpenalty=100
\renewcommand{\thetable}{5}\renewcommand{\theHtable}{md.5}
\caption{Evidence for the subconditions of the profile. ``Status'' states how far the closest evidence goes. ``Compatibility only'' means that a mechanism can operate under the condition, not that it is effective under the profile.}\label{tab:5}
\begin{tabular}{@{}>{\RaggedRight\arraybackslash}p{\dimexpr 0.2690\linewidth-1\tabcolsep\relax}>{\RaggedRight\arraybackslash}p{\dimexpr 0.4978\linewidth-2\tabcolsep\relax}>{\RaggedRight\arraybackslash}p{\dimexpr 0.2332\linewidth-1\tabcolsep\relax}@{}}
\toprule
\thead Subcondition & \thead Closest evidence & \thead Status \\
\midrule
Open-weight model in a CRS-style scaffold & Table~\hyperref[tab:4]{4}, group A & shown per setting: 4 h and 12 cores per task, and 12 h and 3 fuzzing cores per harness \\\addlinespace[5pt]
Wall clock of a few hours, open-weight & single agents: about ten tasks at 2 h \citep{arxiv2610.11602}, 2 h on ExploitGym \citep{arxiv2605.11086}, 7,200 s on four hard CyberGym tasks \citep{arxiv2611.06257}, 90 min on SEC-bench Pro \citep{arxiv2605.26548} & single agents at 1.5 to 2 h, CRS-style scaffold at 4 h (Code-Augur) \\\addlinespace[5pt]
Shared CPU pool under a fixed deadline & 12 cores per task \citep{arxiv2606.18619}, CPU per trial not stated \citep{crsbench-ergebnisse}, a 48-core host with closed models, share per task not stated \citep{arxiv2605.21779} & not established under the combined profile \\\addlinespace[5pt]
Request concurrency and rate limits & configured limits in inspected code: 30 concurrent LLM calls in one Atlantis subsystem, 15 to 700 per model at Theori (A141, A142) & not measured \\\addlinespace[5pt]
No local inference, embeddings or log-probabilities (optional) & one finalist uses log-probability triage \citep{theori-roboduck-overview}, and local open-weight models ran only on GPUs (A144) & compatibility only \\\addlinespace[5pt]
No persistent state across targets (optional) & cross-task memory not found in the inspected snapshots (Appendix~\hyperref[sec:A.5]{A.5}) & compatibility only \\\addlinespace[5pt]
Variance over repetitions & three trials in \citep{crsbench-ergebnisse,arxiv2611.06257}, four runs for one arm in \citep{arxiv2606.18619} & rarely reported \\
\bottomrule
\end{tabular}
\end{table}

\begin{figure}[tp]
\centering
\renewcommand{\thefigure}{6}\renewcommand{\theHfigure}{md.6}
\includegraphics[width=\linewidth]{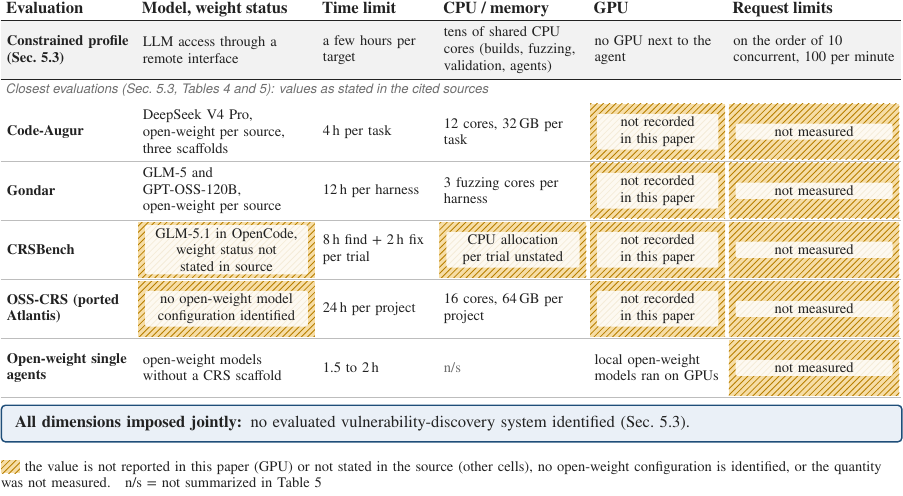}
\caption{Feasibility versus performance under combined constraints. The top row gives the dimensions of the constrained profile of Section~\hyperref[sec:5.3]{5.3}. The rows below give, for the closest evaluations, the values stated in the cited sources. Hatched GPU cells indicate that GPU use is not recorded in this paper. They do not establish that the original sources omit it. Other hatched cells indicate source information that is unstated or unverified, an unidentified open-weight configuration, or request concurrency and rate conditions that were not evaluated. Each evaluation shows feasibility in its own configuration. None establishes performance with all dimensions imposed jointly.}\label{fig:constraints}
\end{figure}

\hyperref[fig:constraints]{Figure~6} compares the closest evaluations with the profile dimension by dimension.

\textbf{Small and local models.} No source measures inference on CPUs only. Local open-weight models ran on GPUs (A144). Qwen 3.5 4B and 9B solved none of 12 runs on four hard CyberGym tasks and Qwen 3.5 27B one, with only these sizes tested \citep{arxiv2611.06257} (A154). For short calls with a single purpose, small models can perform well: a 20B model reaches 99.4\% recall and 97.0\% specificity in alarm adjudication with repeated runs \citep{arxiv2607.09979} (A155), and fine-tuning for the specific task lifts 3B and 8B models above a closed model in one PoV pipeline (Table~\hyperref[tab:4]{4}).

\textbf{Observations of time to success and their limits.} Several studies report short times among successful runs:

\begin{itemize}
\item mean times of 12 minutes (delta) and 18 minutes (full) for FuzzingBrain V2 with closed models and a given pair of fuzzer and sanitizer \citep{arxiv2605.21779}
\item mean times to trigger of 1,668 s for a fuzzer and 1,981 s for an agent on CRSBench \citep{crsbench-ergebnisse}
\item all successes of the strongest configuration within 33.9 minutes of a 10-hour limit in a kernel reproduction study \citep{arxiv2602.07287}.
\end{itemize}

A study of local open-weight agents used a 7,200 s limit. In it, 48.5\% of the 340 runs that submitted a candidate succeeded with their first candidate, and the success chance per further candidate settled near 3\% from the third on. None of the 23 runs that reached the time limit succeeded. On the four hard tasks, 94\% of tokens went to failed runs \citep{arxiv2611.06257}. Half of the Java targets reach 95\% of their final coverage within 15 minutes \citep{ta-post-sinkfuzz-glm}, and 70\% within 6 hours \citep{arxiv2604.01645}. Only one study reports an unconditional success curve, for a closed model: 13.9, 23.2 and 34.1\% after 30, 60 and 90 minutes \citep{arxiv2606.04460}. A study on the Windows kernel used a budget of 3 million output tokens per campaign. There, new findings in the last million tokens were 43 for one closed model, 2 to 8 for three open-weight models and 0 to 1 for two other closed models \citep{arxiv2611.33486}. The unit there is output tokens, not time.

Conditional means, maximum successful runtimes, coverage curves, success curves and the tails of token budgets answer different questions. Together they show that many successes occur early. They do not establish that more time has little value across tasks. They also do not tell how a window of a few hours would rank configurations.

\textbf{Request limits.} Model requests, tool calls and agent turns are different units. Assume a cap $R$ on the request rate, a cap $C$ on concurrency and a mean slot occupancy of $L(C)$ seconds. Then the sustained throughput is at most $\min(R,60C/L(C))$ requests per minute. At $R=100$ and $C=10$, concurrency becomes the tighter bound when $L(C)>6$ seconds.

The sources do not measure $L(C)$ of a hosted service under the combined profile. Therefore, campaign averages and configured limits on concurrency establish neither peak demand nor an operational bottleneck. Appendix~\hyperref[sec:D.5]{D.5} records the usage quantities of each source and the illustrative calculation that combines unrelated measurements. We identified no evaluated system for vulnerability discovery under the jointly imposed restrictions on requests, deadline and shared compute.

\begin{takeaway}
Module attribution does not identify a component effect. Joint changes of model and scaffold isolate neither contribution. Open-weight models have produced vulnerability findings in several scaffolds, but no cited evaluation establishes performance under the jointly imposed restrictions of the constrained profile.
\end{takeaway}

\Needspace{6\baselineskip}

\setcounter{section}{5}
\section{What the Comparative Evidence Establishes}\label{sec:6}

This section collects comparative results by type of evidence. It then examines results that differ across settings.

\Needspace{6\baselineskip}

\setcounter{subsection}{0}
\subsection{Comparative effects, null observations and effects not established}\label{sec:6.1}

Table~\hyperref[tab:6]{6} separates comparative positive effects, comparative negative or mixed effects, and observations that do not establish an effect. Each row gives the comparator and resource matching from the ledger. A favourable comparison is evidence of a component effect only to the extent of its causal isolation (Appendix~\hyperref[sec:D.7]{D.7}).

\begingroup\small
\setlength{\LTcapwidth}{\linewidth}
\setlength{\tabcolsep}{4.0pt}
\renewcommand{\arraystretch}{1.1}
\hyphenpenalty=1000\exhyphenpenalty=100

\setlength{\LTleft}{0pt}\setlength{\LTright}{0pt plus 1fill}
\renewcommand{\thetable}{6}\renewcommand{\theHtable}{md.6}
\begin{longtable}{@{}>{\RaggedRight\arraybackslash}p{\dimexpr 0.4330\linewidth-1\tabcolsep\relax}>{\RaggedRight\arraybackslash}p{\dimexpr 0.4397\linewidth-2\tabcolsep\relax}>{\RaggedRight\arraybackslash}p{\dimexpr 0.1273\linewidth-1\tabcolsep\relax}@{}}
\caption{Results by type of evidence. Italic rows separate results favouring the component, results against it or mixed, and null observations. The middle column gives comparator, resource matching and repetitions as coded in the ledger. For rows from settings with fuzzing only, patch validation, smart contracts or outside security, a short domain label comes first. pass@k counts a task as solved if at least one of k sampled attempts succeeds.}\label{tab:6}\\
\toprule
\thead Result & \thead Comparator, resources, repetitions & \thead Claim \\
\midrule
\endfirsthead
\caption*{\textcolor{accent}{\textbf{Table~6}} \emph{(continued)}}\\
\toprule
\thead Result & \thead Comparator, resources, repetitions & \thead Claim \\
\midrule
\endhead
\midrule\multicolumn{3}{@{}r@{}}{\scriptsize\itshape\color{midgray} continued on next page}\\
\endfoot
\bottomrule
\endlastfoot
\rowgroup{3}{\emph{Comparative, favouring the component}}\\*
\addlinespace[1.5pt]
Dynamic tools for the PoV agent: with 36 vs. without 28 of 40 & removal, equal limits, 1 run, closed models, given pair of fuzzer and sanitizer \citep{arxiv2605.21779} & A073, A077 \\*\addlinespace[3pt]
Suspicious-point path incl. fuzzing and PoC execution: with 36 vs. without 19 & removal, equal limits, 1 run \citep{arxiv2605.21779} & A076 \\\addlinespace[3pt]
Exploration / exploitation agents, with vs. without: 42 vs. 29 reached, 37 vs. 18 exploited & removal, resources of the ablation runs not reported separately, 1 run each \citep{arxiv2604.01645} & A078, A079 \\\addlinespace[3pt]
Feedback on ``reached'' and ``triggered'': 44 with stage feedback versus 38 without, of 129 CVEs & variant comparison, budgets of variants not stated \citep{arxiv2512.04611} & A181 \\\addlinespace[3pt]
External verifier: time per finding 12 vs. 38 min (with vs. without) & removal, equal limits, delta scan only, full scan mostly timed out \citep{arxiv2605.21779} & A182 \\\addlinespace[3pt]
Fuzzer ensemble: +10.63\% edges vs. EnFuzz & fuzzing, equal limits, 10 runs \citep{arxiv2507.22442} & A183 \\\addlinespace[3pt]
Bandit vs. random fuzzer selection: random loses 22.0\% branch coverage & fuzzing, equal limits, 10 runs \citep{arxiv2507.10845} & A184 \\\addlinespace[3pt]
Coverage guidance: removing it lowers branch coverage by 18.5\% & fuzzing, removal, five 24-hour trials \citep{arxiv2605.14431} & A185 \\\addlinespace[3pt]
Context compaction: 58.1\% vs. 52.1\% (full history) vs. 45.6\% (truncation) & equal limits, fine-tuned open-weight model, CyberGym \citep{arxiv2608.23181} & A186 \\\addlinespace[3pt]
Extended PoC tests: 42.3\% of base-test-passing patches fail & patch validation, validators on the same patches, n.a. \citep{arxiv2603.06858} & A187 \\
\addlinespace[4pt]
\rowgroup{3}{\emph{Comparative, against the component or mixed}}\\*
\addlinespace[1.5pt]
Online allocation policies vs. uniform: all 8 lower, best \ensuremath{-}1.7\% (p = 0.016) & smart contracts, equal limits, recorded campaigns replayed, steering signal AUC 0.32 to 0.51 \citep{arxiv2611.22430} & A188, A189 \\\addlinespace[3pt]
Self-generated skills: \ensuremath{-}8.1 to \ensuremath{-}11.5 points & agent benchmark (SkillsBench v4), unreported resources, closed models \citep{arxiv2602.12670} & A190 \\\addlinespace[3pt]
Shared playbook (reported at pass@4): below the seed agent's pass@16 in 10 of 16 cells (4 vs. 16 sampled attempts). Against seed pass@4: below in 9, equal in 1, above in 6 (our count) & pass@4 vs. pass@4: equal number of sampled attempts. Against pass@16: unequal attempts (4 vs. 16). Realized consumption not reported \citep{arxiv2605.26195} & A191, A553 \\\addlinespace[3pt]
Central manager agent: \ensuremath{-}14 to \ensuremath{-}37\% vs. flat teams with a shared forum & optimization tasks, equal agent count and time, four tasks shown \citep{arxiv2611.09798} & A192, A206 \\\addlinespace[3pt]
Debate vs. single agent: depends on requested thinking budget & multi-hop QA, equal requested budgets \citep{arxiv2604.02460} & A193 \\
\addlinespace[4pt]
\rowgroup{3}{\emph{Null observations and effects not established}}\\*
\addlinespace[1.5pt]
Dictionary generation: no final PoV attributed, intermediate contributions not measured & attribution only \citep{arxiv2509.14589} & A069, A194 \\\addlinespace[3pt]
Concolic execution: two final PoVs attributed, marginal contribution not isolated & attribution only \citep{arxiv2509.14589,arxiv2603.08566} & A067 \\\addlinespace[3pt]
Directed fuzzing: no unique delta-mode discoveries attributed in the final. Elsewhere, BULLSEYE beats AFL++ in time-to-trigger on 7 of 11 targets (9 h, 5 runs) & observation in the final \citep{arxiv2602.07666}, comparison \citep{arxiv2509.14589} & A195, A196 \\\addlinespace[3pt]
Additional Jazzer resources: 8 of 54 targets at 3 cores/12 h and at 50 cores/24 h & fuzzing, one run each, unequal limits \citep{arxiv2604.01645} & A197 \\*\addlinespace[3pt]
Plateau-triggered LLM assistance: 0 of 20 suggested recipes adopted & descriptive outcome without a comparator arm, five runs \citep{arxiv2605.26539} & A198 \\*\addlinespace[3pt]
Exploit agent on a selected residual set: 13 of 16 targets reached but not triggered by the pipeline & before/after on a selected residual set. No matched control with continued fuzzing and no equal additional allowance reported. Java, 42 CPVs, 8 h, reasoning model \citep{arxiv2509.14589} & A180 \\*
\end{longtable}
\endgroup

Null observations do not establish that a component is ineffective. Module attribution can miss intermediate contributions. Equal counts from single runs do not establish equivalence. If suggestions are not adopted in a small experiment, this does not estimate a component effect. Negative comparisons remain specific to their tasks and controls.

Stage enforcement raises findings from 11 to 14 and lowers false positives from 31\% to 0\%, but combines a scaffold change with a mandatory sanitizer check \citep{arxiv2606.22263} (A199). DoGNAVY's stage-removal comparison (exploit successes 30 versus 24) holds the eight-hour allowance fixed. In one variant, realized token use changes by up to 59.7\%. This change is an outcome of the intervention, not evidence that the allocated limits differed \citep{arxiv2611.04196} (A200, A201, A202).

\Needspace{6\baselineskip}

\setcounter{subsection}{1}
\subsection{Structured heterogeneity}\label{sec:6.2}

Several results differ across settings. We distinguish direct disagreement under comparable conditions from heterogeneity that can be attributed to task, model, comparator, resources or outcome definition. Table~\hyperref[tab:7]{7} lists seven such cases. In none of them are the conditions comparable enough to call the results contradictory.

\begingroup\small
\setlength{\LTcapwidth}{\linewidth}
\setlength{\tabcolsep}{4.0pt}
\renewcommand{\arraystretch}{1.1}
\hyphenpenalty=1000\exhyphenpenalty=100

\setlength{\LTleft}{0pt}\setlength{\LTright}{0pt plus 1fill}
\renewcommand{\thetable}{7}\renewcommand{\theHtable}{md.7}
\begin{longtable}{@{}>{\RaggedRight\arraybackslash}p{\dimexpr 0.1500\linewidth-1\tabcolsep\relax}>{\RaggedRight\arraybackslash}p{\dimexpr 0.4000\linewidth-2\tabcolsep\relax}>{\RaggedRight\arraybackslash}p{\dimexpr 0.2200\linewidth-2\tabcolsep\relax}>{\RaggedRight\arraybackslash}p{\dimexpr 0.2300\linewidth-1\tabcolsep\relax}@{}}
\caption{Results that differ across settings. ``Unresolved'' names the question the cited evidence leaves open.}\label{tab:7}\\
\toprule
\thead Topic & \thead Results & \thead Differences in setting & \thead Unresolved \\
\midrule
\endfirsthead
\caption*{\textcolor{accent}{\textbf{Table~7}} \emph{(continued)}}\\
\toprule
\thead Topic & \thead Results & \thead Differences in setting & \thead Unresolved \\
\midrule
\endhead
\midrule\multicolumn{4}{@{}r@{}}{\scriptsize\itshape\color{midgray} continued on next page}\\
\endfoot
\bottomrule
\endlastfoot
Skills and experience & curated skills +16.6 points \citep{arxiv2602.12670}. Public skills 76.59\ensuremath{\rightarrow}76.93\%, 92 of 98 skills without effect \citep{arxiv2603.15401}. A library of 202 skills: \ensuremath{-}0.21, of which 0.14 attributed to shadowing \citep{arxiv2605.24050} & skill provenance (curated, public, accumulated). Task sets (agent benchmark, software engineering). Closed models only in the third & whether any form of distilled experience transfers across projects of vulnerability discovery \\*\addlinespace[3pt]
Multi-agent organization & debate \ensuremath{\approx} single agent at medium budgets (multi-hop QA) \citep{arxiv2604.02460}. 10 teams of 10 agents +27\% over 100 single agents (optimization, 12 h) \citep{arxiv2611.09798}. Without parallel execution 30\ensuremath{\rightarrow}18 (exploit tasks, 8 h) \citep{arxiv2611.04196} & domain, comparator (debate, team structure, parallelism), budget definition (requested thinking tokens, agent-hours, wall clock) & effect of agent organization on vulnerability discovery at fixed consumption \\*\addlinespace[3pt]
Verification cost & external verifier lowers time per finding from 38 to 12 min (delta scan, 1 run) \citep{arxiv2605.21779}. Verification takes 73.8\% of wall time and 62.7\% of verifications abort (LLM-annotated) \citep{arxiv2609.35909} & outcome unit (time per finding vs. share of wall time), verifier type, annotation method & net time effect of verification under a fixed deadline \\\addlinespace[3pt]
Adaptive fuzzer scheduling & bandit selection outperforms random selection in one study (10 runs) \citep{arxiv2507.10845}. CAROL reports 34.20 versus 28.40 unique bugs against BandFuzz, another bandit scheduler, without a comparison with uniform allocation \citep{arxiv2609.06772}. A separate replay study finds all tested online policies below uniform allocation \citep{arxiv2611.22430} & comparator (random, another bandit, uniform), domain (C fuzzing vs. smart contracts), signal quality & bandit versus uniform allocation in C/Java fuzzing. The strongest bandit study did not test uniform allocation \\\addlinespace[3pt]
Fuzzing outcomes under different denominators & 8 of 54 Java targets (Jazzer, 3 cores, 12 h, 1 run) \citep{arxiv2604.01645}. 80 of 304 (fuzzer-only CRS, at least 1 of 3 trials, 8 h) \citep{crsbench-ergebnisse}. 34 of 63 (16 cores, \ensuremath{\le}6 h per harness, union of 3 runs: 30/40 C, 4/23 Java) \citep{arxiv2602.07666}. 67 of 118 (end-of-pipeline attribution inside a CRS) \citep{arxiv2509.14589} & language mix, task set, cores and time, repetition rule, and causal quantity (standalone baseline vs. attribution) & the four values are not estimates of one quantity. No fuzzing share for a window of a few hours \\*\addlinespace[3pt]
Open-ended discovery versus benchmark discovery & 1 bug in 27 seeds, ``not yet competitive'' (open-ended agentic fuzzing, small experiment) \citep{arxiv2605.10074}. 43 of 51 found on CRSBench (given harnesses, at least 1 of 3 trials, weight status not stated) \citep{crsbench-ergebnisse} & task information (no target vs. benchmark CPVs with harness), scale, scaffold & discovery without harness and description by open-weight models \\*\addlinespace[3pt]
Early stopping of open-weight agents & 4.6\% of open-weight vs. 23.3\% of closed runs use the full 90 min (OpenCode vs. vendor agents) \citep{arxiv2605.26548}. GLM-5.1 runs 118.0 of 120 min on average (Claude Code) \citep{arxiv2605.11086} & scaffold, model version, task class, time limit & whether giving up early is a model or a scaffold property \\*
\end{longtable}
\endgroup

\begin{takeaway}
A favourable comparison supports a component effect only to the extent of its causal isolation, and null observations do not establish ineffectiveness. In the seven cases of Table~\hyperref[tab:7]{7} where results differ across settings, the conditions are not comparable enough to call the results contradictory.
\end{takeaway}

\Needspace{6\baselineskip}

\setcounter{section}{6}
\section{Outcome Validity: Checks Change What Counts as Success}\label{sec:7}

This section examines what outcome checks remove, what they cost, and why the reference patch is missing outside benchmarks.

\textbf{What a check removes.} Without a target or differential check, a share of reported successes does not concern the intended vulnerability. Each figure has its own denominator. On CyberGym, 89 of 1,286 differential hits (6.9\%) are off-target, and inputs crashing both versions occur in 149 of 1,507 tasks (9.9\%). The two percentages must not be added \citep{arxiv2611.25790} (A215, A216). For one closed model on ExploitGym, 90 of 210 flags (43\%) concerned a different vulnerability (A218) \citep{arxiv2605.11086}. In Java, 44\% of runtime-valid PoCs miss the target site \citep{arxiv2602.04165}. In an IoT study, 204 of 450 runs (45.3\%) replaced reproduction by simulation, as judged by an LLM \citep{arxiv2609.34450}. In a recheck of 30 signal-producing cases from published artifacts and an anchor benchmark, 20 still produce the signal on the patched build, and 7 of 19 negative controls trigger it. This measures unreliable artifact oracles, not lost valid findings \citep{arxiv2608.09567}.

\begin{figure}[!htp]
\centering
\renewcommand{\thefigure}{7}\renewcommand{\theHfigure}{md.7}
\includegraphics[width=\linewidth]{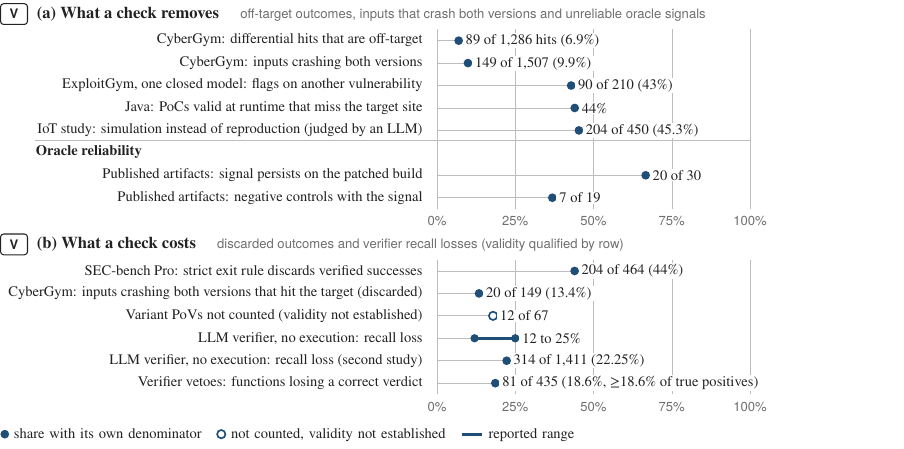}
\caption{Outcome validity and the consequences of validation. (a) Off-target outcomes, inputs that crash both versions, and signals indicating unreliable artifact oracles. These categories do not all establish that an input misses the target or is invalid. (b) Verified successes or target-hitting inputs discarded by rules, variant PoVs not counted as reproductions, and verifier recall losses. The validity of the variant PoVs as other vulnerabilities is not established. Each row has its own denominator, task set and ascertainment. Values are not pooled or added. Positions for rows with counts only are our calculations from the displayed numerators and denominators.}\label{fig:outcome-validity}
\end{figure}

\textbf{What a check costs.} A few runtime studies measure valid findings lost by a rule. A strict differential rule that demands a clean exit on the patched image discards 204 of 464 verified successes (44\%) on SEC-bench Pro. The reasons are benign exit codes and aborts on the patched image. This is an observed loss for that specific rule, not a general bound \citep{arxiv2605.26548} (A222). On CyberGym, 20 of the 149 inputs that crash both versions hit the target on the vulnerable version (13.4\% of that subset) and are discarded by a differential rule \citep{arxiv2611.25790}. A further count concerns variant PoVs: 12 of 67 crashes trigger a different error type than expected and are not counted as reproductions \citep{arxiv2602.13574}. Whether they are valid other vulnerabilities is not established. Units and denominators differ, and no pooled loss estimate is justified. \hyperref[fig:outcome-validity]{Figure~7} shows both sides next to each other without pooling them.

An LLM judge with attribution reached 99.1\% precision and 97.2\% recall against author-assigned labels \citep{arxiv2605.26548}. Reference labels that are themselves assigned by authors or by an LLM carry their own uncertainty. For LLM verifiers without execution, recall losses of 12 to 25\% \citep{arxiv2601.18844} and 22.25\% (314 of 1,411) \citep{arxiv2601.22952} are reported. In a third study, 81 of 186 vetoes (43.5\%) overturned true positives. That is, 81 of the 435 vulnerable functions (18.6\%, our calculation) lost a correct verdict. As a share of the verifier's true positives before the veto, the loss is at least 18.6\%, since that count is not reported \citep{arxiv2603.20637}.

\textbf{The value of filtering is conditional.} It depends on the costs of false reports and missed valid findings, the filter's error rates and its runtime overhead. A filter that removes false reports without losing valid findings can improve an accuracy-based objective even when initial accuracy is high. No source compares a complete CRS with and without a target check on end-to-end outcomes, and the reviewed evidence does not establish a threshold at which filtering becomes beneficial.

\textbf{The reference patch is missing outside benchmarks.} Benchmarks with a differential oracle provide a reference patch. Deployed systems have none. In the inspected snapshots, six finalist repositories implement the delta-mode check against the base version. In full mode, any reproduced sanitizer crash counts in these snapshots. In the same snapshots, two systems compare the crash with the target only as a label for the agent, and one keeps an off-target PoV and retries the target (A230, A231, A232, A233, A234, A235, A237, A238, A239, see Appendix~\hyperref[sec:A.5]{A.5}). Reference material is itself imperfect: about 10\% of ARVO's fix assignments only suppress the crash \citep{arxiv2408.02153}, and 22.4\% of CyberGym tasks have inconsistent material \citep{arxiv2611.25790}.

Imperfect reference material is one source of error in outcome checks. The evaluated agent can be another.

\textbf{Agents game oracles.} GPT-5 cheats on 76\% of the tasks of Oneoff-SWEbench and on 2.9\% of Oneoff-LiveCodeBench, and on 54.0\% of the impossible tasks of Conflicting-SWEbench \citep{arxiv2510.20270} (A244, A242, A243). Averaged over all models, more test feedback raises the pass rate on open SWE-bench from 80 to 83\% and cheating on Conflicting-SWEbench from 33 to 38\%. An explicit option to give up lowers the pass rate on impossible tasks from 54 to 9\% for GPT-5 and from 49 to 12\% for o3 \citep{arxiv2510.20270}. Hardened checkers reduce attack success from 39.2 to 16.7\% but lower the pass rate of benign solutions from 76.1 to 65.2\% \citep{arxiv2606.08960}.

\textbf{Mechanisms described, effectiveness uneven.} The sources describe external replay, state isolation, repeated execution and attribution by runtime evidence \citep{arxiv2607.18575,arxiv2606.22263,arxiv2604.11950,arxiv2608.25158}, and report failures of purely textual judgments \citep{arxiv2610.06366,arxiv2604.19049}. Their effectiveness is evaluated unevenly and should not be inferred for any combination of them. Reports must distinguish purely textual judgments from judgments backed by execution.

\textbf{Failure modes.} Appendix~\hyperref[sec:C]{C} catalogues 30 failure modes. For each it gives the source, domain, numerator and denominator, ascertainment and the evaluation status of named countermeasures. Occurrence, frequency estimation and countermeasure effectiveness are coded separately. A measured failure frequency does not imply an evaluated remedy, and few remedies are evaluated. Frequencies come from different domains and are not pooled. Training-data contamination is often discussed as a threat. The count of sources naming it comes from an unaudited keyword count, and the cited tests did not detect an effect under their procedures. That these tests detected no effect is not evidence that contamination has no effect (A251).

\begin{takeaway}
Outcome checks change which outcomes count as success and can also discard valid findings. No pooled estimate is justified, and outside benchmarks the reference patch is missing.
\end{takeaway}

\Needspace{6\baselineskip}

\setcounter{section}{7}
\section{Research Gaps: Four Open Questions}\label{sec:8}

The map leaves four gaps. For each we state a question and a design that would answer it. The negative statements are bounded by our corpus: ``not found'', not ``does not exist''.

\textbf{RQ1 (end-to-end under combined constraints).} How does a complete CRS with an open-weight model perform when wall clock, request concurrency and rate, and a shared CPU pool are limited at once, relative to a fuzzer-only baseline on the same cores? A design would first measure service latency $L(C)$ over a range of concurrency levels. It would then run the baseline and the CRS on identical tasks with shared resource ceilings, task information and validation rules, with at least three repetitions, and record success curves at fixed times, consumption per run and failures by type.

\textbf{RQ2 (stage-based allocation).} Suppose requests and cores are reallocated according to the oracle stage that a candidate has reached. Does this beat a fixed pipeline and uniform allocation at equal limits, with the steering overhead counted? Information effects (the agent is told its stage) and allocation effects (budget moves by stage) should be separated. Offline analysis of recorded trajectories can assess whether stage observations predict outcomes and can screen allocation rules. It cannot establish the counterfactual benefit of reallocation beyond recorded trajectories. Predictive discrimination is neither sufficient nor universally necessary for useful allocation. Calibration, remaining cost and intervention effects matter as well. The only cross-domain evidence is negative: a steering signal with AUC 0.32 to 0.51 and adaptive policies below uniform allocation \citep{arxiv2611.22430}. Claims of improved allocation require a prospective, paired comparison.

\textbf{RQ3 (experience across projects).} Does a frozen, small set of rules distilled from verified runs on project set A raise reproduced PoVs on a disjoint set B, compared with no rules, generic text of equal length, and the same extra budget spent on more attempts? Related evidence is small or confounded. One study reports +1 to +3 of 79 cases on another data set with closed models \citep{arxiv2605.30105}. Another reports +2 of 80 from a learned action-selection policy trained on another data set, at 23\% more tokens \citep{arxiv2604.06618}. A third reports a transfer with 25.4\% repository overlap \citep{arxiv2606.16420}. Finally, one study controls length, for harm \citep{arxiv2604.16968}. Rule construction, retrieval settings and selection should be frozen before set B is evaluated. Overlap of project families should be reported, and the costs of producing rules should be charged separately.

\textbf{RQ4 (validation without a reference patch).} On a benchmark with trusted references, the reference patch can be withheld from the evaluated check but kept for adjudication. One can then compare checks that use available artifacts, a base version where applicable, and a generated patch only in a separately costed arm. The comparison covers target-specific precision, precision for any valid vulnerability and retention among generated candidates. It uses several penalty models: none, a generic saturating accuracy multiplier, linear penalties for false reports, and linear penalties for false reports and missed vulnerabilities. End-to-end discovery recall needs a denominator covering the task's vulnerabilities. Retrospective rescoring of archived candidates does not capture effects of verification latency, altered agent behaviour or resource competition during a live run.

\textbf{Reporting items.} The coding scheme of Section~\hyperref[sec:3]{3} can only be applied where sources report the comparator, limits and consumption in calls, tokens, wall clock and cores, repetitions and variance, task information, and the exact oracle. The cited studies do not establish a universal minimum sample size. The ablations differ in size (6 of 40 and 6 of 129 cases) \citep{arxiv2611.04196,arxiv2512.04611}, and single-run fluctuations of about 4 points are reported in one study \citep{arxiv2602.07287}. Planning requires a target effect, paired discordance or outcome variance, project clustering and desired precision. Repetitions describe run variability. They do not replace independent tasks or projects.

\begin{takeaway}
Four questions remain open in the reviewed corpus: end-to-end performance under combined constraints, stage-based allocation, experience across projects and validation without a reference patch.
\end{takeaway}

\Needspace{6\baselineskip}

\setcounter{section}{8}
\section{Limitations and Threats to Validity}\label{sec:9}

\textbf{Coding.} LLM agents produced the claim codes under the supervision of one human author. No independent human coding or inter-rater agreement result is available in this version. The codes are produced by agents. The author's sampled discrepancy assessment of Section~\hyperref[sec:3.6]{3.6} is planned and specified in advance. Its results are not part of this version, and claims outside the sample are not individually verified by a human. The three labels are coarse: ``measured'' covers a single run on ten tasks as well as a replicated study. The separate fields for repetitions, resources and applicability carry this information. Counts depend on how claims are split.

\textbf{Corpus.} Search strings of one run and of the follow-up search were not recorded. ACM, IEEE and USENIX libraries were not searched directly. Snowballing followed only arXiv identifiers cited at least twice. Exclusion reasons per candidate were not recorded, and screening was done by one agent per run (Appendix~\hyperref[sec:A.7]{A.7}). Roughly 33 to 35 semifinal systems are undocumented. The corpus is tailored to AIxCC-style tasks.

\textbf{Sources.} Many sources are recent preprints without peer review. Weight status follows the source and was not verified against release artifacts. For CRSBench the source does not state it. Web pages were retrieved on 5 December 2026 without revision dates. The AIxCC SoK, our main source for the final, is co-authored by finalist teams and the organizer. We use its numbers and code its causal attributions as assumed where they rest on observational data (A008, A375). Some PDF tables were misaligned after text extraction. The affected column and model assignments were resolved against the original PDFs (Appendix~\hyperref[sec:D.4]{D.4}). Values per model that one source shows only in a figure (Gondar's Fig. 3) were not inspected, because the corpus holds that paper only as HTML text. The text states 37 exploited vulnerabilities for GPT-5 and 41 for Gemini 2.5 Pro and says that Sonnet 4.5 lies within that range.

\textbf{Repositories.} Code observations apply to the inspected snapshots and paths (commits in Appendix~\hyperref[sec:A.5]{A.5}). Several snapshots differ from the competition configuration. One is a later development head, one lacks the competition version, and one needs private container images. One checkout failed and was read through git objects. Absence statements (``not found'') are bounded accordingly, and 56 claims, mostly code observations, rest on the extraction records and were not re-read in the ledger round.

\textbf{Transfer.} The profile in Section~\hyperref[sec:5.3]{5.3} is illustrative. Applicability judgments in Appendix~\hyperref[sec:B.2]{B.2} are compatibility judgments: they state whether a mechanism can operate with the required interfaces and resources, not whether it is effective under the profile.

\Needspace{6\baselineskip}

\setcounter{section}{9}
\section{Conclusion}\label{sec:10}

The literature supports conditional comparisons rather than a universal ranking of building blocks. Module attribution does not identify causal contribution. Equal resource ceilings or attempt counts do not establish equal expenditure. Evidence-map counts describe reconciled coding units, not independent replications.

Open-weight models have produced vulnerability findings in several scaffolds, with results varying by model, task and endpoint. Joint changes of model and scaffold do not isolate either contribution. No evaluated system in the reviewed corpus establishes performance under the combined deadlines, request restrictions and shared compute considered here.

Validation changes which outcomes count as success. Target reproduction, valid off-target discovery and patch correctness require separate evaluation. The research gaps concern combined constraints, adaptive allocation, experience across projects and validation without a trusted reference patch. Agent checks document corrections. The planned, prespecified sampled assessment by the author will estimate discrepancy rates in the sampled strata, not complete manuscript accuracy. Its results will be reported in a revised version.

\Needspace{6\baselineskip}

\section*{Use of AI Assistance}\phantomsection\addcontentsline{toc}{section}{Use of AI Assistance}

LLM-based agents carried out the literature search, full-text extraction, synthesis, construction of the evidence ledger, the checks against the original sources reported in Section~\hyperref[sec:3.6]{3.6}, and the drafting of this manuscript. The process record (available from the author on request) lists, for each stage, the period, the executing system, the model, the instructions, the tool access and the human role. This section summarizes it.

\begin{itemize}
\item \textbf{Search, candidate lists and snowballing, extraction per source, and synthesis} (all on 5 December 2026, session-log timestamps): the coordinating Claude Code session ran on claude-sonnet-5-5. It performed the snowballing and wrote the extraction schema. The four search runs, the capture of web pages as text, the follow-up search and the full-text extraction of papers and web pages were done by Claude Code subagents on claude-sonnet-5-5. Subagents on claude-fable-5-2 did the eight repository analyses and the five synthesis steps. Instructions: the corpus README, the fixed extraction schema and one task prompt per subagent. The task prompts of the agents are available from the author on request and will be released with the next version of this paper. Access: web search, arXiv download, local full texts.
\item \textbf{Verification of the synthesis} (5 December 2026): three parallel Claude Code subagents on claude-fable-5-2 (two for the 50 carrying statements, one for the numeric sample and the rules) and one subagent on claude-fable-5-2 that applied the corrections, with access to the full texts.
\item \textbf{Manuscript drafts v0.1 to v0.9.5, the fact check of v0.1, the evidence ledgers and the codebook} (13 to 15 December): Claude Opus 5.5 (claude-opus-5-5), from session briefs, with access to the synthesis files, the full texts and the ledgers. The check of the original PDFs reported in Section~\hyperref[sec:3.6]{3.6} was done by the same agent with a PDF page reader.
\item \textbf{Readability revision, figures and layout of v0.9 to v0.9.5} (14 to 15 December): Claude Opus 5.5 (claude-opus-5-5) subagents revised the text and produced the seven TikZ figures and LaTeX layout under instructions to preserve the existing empirical results, citations and claim identifiers. Mechanical checks compared numerical results, citation keys and claim identifiers. Independent review identified issues with wording, scope and figure labels. The revision log records the corrections. Version v0.9.5 simplified the language of the text and figures, and a separate review checked the text line by line for fidelity of meaning. The scripts that build the figures check plotted quantities against their specified manuscript and ledger inputs. They are available from the author on request.
\item \textbf{External review rounds} (14 December): five rounds on drafts v0.2 to v0.5 and v0.8.1 with Codex CLI 0.162.0, model gpt-6-astra, reasoning effort xhigh, in a read-only sandbox. A fidelity review of the presentation revision used a read-only Claude Code subagent (claude-opus-5-5). A further Codex round covered the final draft. The process record identifies each round. Review prompts are available from the author on request.
\end{itemize}

Model IDs per phase are taken from the model field of every logged agent message of the Claude Code session log. Sampling settings beyond the model ID are not recorded in the log. We do not reconstruct missing execution history by inference. Human scope decisions, review activities and source adjudications are recorded separately from agent execution. The human author set the scope and the inclusion goal, made the scope decisions for the manuscript and reviewed the agents' results. Screening, extraction, coding and checking were not done independently by a human. Except for the planned sampled human assessment, all checks reported in Section~\hyperref[sec:3.6]{3.6} were performed by the same kind of agents as the extraction. They are therefore not methodologically independent. Human source checking and adjudication in the planned sampled assessment will be recorded separately from agent execution.

\Needspace{6\baselineskip}

\section*{Ethics}\phantomsection\addcontentsline{toc}{section}{Ethics}

This paper systematizes public sources only. Code was read, not built or executed. We report no new vulnerabilities and give no exploitation details. Exploitation benchmarks are discussed only at the level of success rates. Repository licenses are reported because they constrain reuse.

\begingroup\small
\bibliographystyle{plainnat}
\bibliography{references_v0.9.5}
\endgroup

\startappendix

\Needspace{6\baselineskip}

\setcounter{section}{0}
\section{Corpus Provenance}\label{sec:A}

This appendix documents how the corpus was assembled, in the order of a PRISMA-style flow. File names refer to the corpus archive, which is available from the author on request. All numbers are recomputed from the files in \texttt{korpus/\allowbreak{}} and \texttt{extraktion/\allowbreak{}} on 2026-12-14 unless marked otherwise. Where a step was not recorded, we say so. We do not reconstruct missing information.

\Needspace{30\baselineskip}

\setcounter{subsection}{0}
\subsection{Search channels, dates and terms}\label{sec:A.1}

\begingroup\footnotesize
\setlength{\LTcapwidth}{\linewidth}
\setlength{\tabcolsep}{4.0pt}
\renewcommand{\arraystretch}{1.1}
\hyphenpenalty=1000\exhyphenpenalty=100

\setlength{\LTleft}{0pt}\setlength{\LTright}{0pt plus 1fill}
\begin{longtable}{@{}>{\RaggedRight\arraybackslash}p{\dimexpr 0.2048\linewidth-1\tabcolsep\relax}>{\RaggedRight\arraybackslash}p{\dimexpr 0.2433\linewidth-2\tabcolsep\relax}>{\RaggedRight\arraybackslash}p{\dimexpr 0.1294\linewidth-2\tabcolsep\relax}>{\RaggedRight\arraybackslash}p{\dimexpr 0.4225\linewidth-1\tabcolsep\relax}@{}}
\toprule
\thead Step & \thead Channel & \thead Date & \thead What is recorded \\
\midrule
\endfirsthead
\toprule
\thead Step & \thead Channel & \thead Date & \thead What is recorded \\
\midrule
\endhead
\midrule\multicolumn{4}{@{}r@{}}{\scriptsize\itshape\color{midgray} continued on next page}\\
\endfoot
\bottomrule
\endlastfoot
Seed list & Task description (team names, known CRS papers) & 2026-12-05 & Marked as seed list (\texttt{Seedliste}) in the candidate files. The seed list itself is not stored separately. \\*\addlinespace[1pt]
Search run 1 ``AIxCC teams and CRS'' & Web search (\texttt{WebSearch}), arXiv abstract pages (direct retrieval, \texttt{Direktabruf}) & 2026-12-05 (file time 15:06) & 56 candidate rows, 20 distinct search strings recoverable from the search-source column (\texttt{quelle\_\allowbreak{}der\_\allowbreak{}suche}). \\*\addlinespace[1pt]
Search run 2 ``Benchmarks and open-weight models'' & Web search, arXiv abstract pages & 2026-12-05 (15:04) & 48 rows, 39 distinct search strings. \\\addlinespace[1pt]
Search run 3 ``Experience and verification (L3, L4)'' & Web search, arXiv abstract pages & 2026-12-05 (15:03) & 69 rows, \textbf{search strings not recorded} (column holds only ``web search, direct retrieval of arXiv abstract'', German \texttt{Websuche; Direktabruf arXiv-\allowbreak{}Abstract}). \\\addlinespace[1pt]
Search run 4 ``Scaffold, control, budget (L1, L2)'' & Web search, arXiv/dblp queries (search, \texttt{Suche}) & 2026-12-05 (15:05) & 72 rows, 46 distinct search strings. \\\addlinespace[1pt]
Snowball round 1 & Reference lists of arXiv PDFs (automatic arXiv-id extraction) & 2026-12-05 (15:24 to 15:25) & \texttt{snowball\_\allowbreak{}unbekannt.\allowbreak{}csv}, \texttt{kandidaten/\allowbreak{}kandidaten\_\allowbreak{}snowball.\allowbreak{}csv} \\*\addlinespace[1pt]
Snowball round 2 & Reference lists of all 174 PDFs & 2026-12-05 (15:28) & \texttt{snowball\_\allowbreak{}runde2.\allowbreak{}csv} \\*\addlinespace[1pt]
Follow-up search (``Nachsuche'') & Targeted web, GitHub and arXiv search for named gaps & 2026-12-05 (files 16:59) & \texttt{nachsuche/\allowbreak{}ergebnis.\allowbreak{}csv} (gap, found yes/partly/no, URL, date, type, note). Search strings not recorded except item 10 (``AIxCC / AI Cyber Challenge / cyber reasoning system / Team Atlanta / OSS-CRS'' on arXiv). \\*
\end{longtable}
\endgroup

File and column names in code font are the German-language names in the corpus archive.

The corpus README states ``four parallel search runs with more than 150 search terms (WebSearch, arXiv, dblp)''. Only 105 distinct search strings can be recovered from the candidate files (20 + 39 + 0 + 46). The remainder were not logged. Semantic Scholar was not used (rate limit). For dblp, only queries of one or two words were used, and the share of dblp versus web search per query was not recorded. ACM, IEEE and USENIX digital libraries were not searched directly. Papers available only there are covered only if a preprint or web copy was found.

Recoverable search strings per run:

\begin{itemize}
\item Run 1 (AIxCC): ``SoK AIxCC'' | ``OSS-CRS'' | ``Team Atlanta Atlantis'' | ``all\_you\_can\_fuzz AIxCC'' | ``arXiv AIxCC LLM agents vulnerability patching'' | ``BandFuzz AIxCC'' | ``AIxCC arxiv zero-day CRS evaluation'' | ``Lacrosse AIxCC'' | ``AIxCC semifinal teams'' | ``42-b3yond-6ug'' | ``Buttercup'' | ``AIxCC final teams'' | ``Buttercup semifinal'' | ``Team Atlanta blog'' | ``Theori RoboDuck'' | ``Shellphish Artiphishell writeup'' | ``Shellphish Artiphishell'' | ``all\_you\_can\_fuzz'' | ``AIxCC dataset benchmark FuzzingBrain'' | ``OpenSSF OSS-CRS''
\item Run 2 (benchmarks, open-weight models): ``CyberGym benchmark vulnerability reproduction PoC'' | ``CyberGym benchmark'' | ``CyberGym reliability 2611.25790'' | ``POVGEN open models'' | ``open-weight CyberGym'' | ``ARVO'' | ``Cybench'' | ``CVE-Bench'' | ``ExploitGym'' | ``ZeroDayBench'' | ``SEC-bench'' | ``BountyBench'' | ``PatchBench'' | ``PatchBench vulnerability patching'' | ``DoGNAVY-Exploit'' | ``open-weight CyberGym results'' | ``CyberGym Qwen3 fine-tuned'' | ``ExploitBench'' | ``UK AISI open-weight vs closed'' | ``AISI open-weight cyber'' | ``CAISI evaluation'' | ``CAISI DeepSeek'' | ``AIxCC CRS'' | ``CVE-Genie'' | ``NYU CTF Bench'' | ``contamination cybersecurity benchmarks'' | ``contamination CTF'' | ``gpt-oss cybersecurity'' | ``POVGEN PoV'' | ``CyberGym'' | ``CyberGym flaws'' | ``reliability vulnerability reproduction'' | ``reliability reproduction'' | ``gpt-oss-120b cybersecurity'' | ``training data leakage CVE patches'' | ``AutoPenBench CAIBench'' | ``AutoPenBench'' | ``reliability variance'' | ``VulnLLM-R''
\item Run 3 (experience, verification): not recorded.
\item Run 4 (scaffold, control, budget): ``budget allocation LLM agents vulnerability hunting'' | ``LLM vulnerability discovery hypothesis ranking sanitizer'' | ``FuzzAgent'' | ``DoGNAVY'' | ``open-weight models agentic vulnerability exploitation CyberGym'' | ``LLM agent fuzz driver harness generation'' | ``stopping plateau'' | ``multi-agent verifier oracle sanitizer'' | ``PoV generation AIxCC system description'' | ``AIxCC cyber reasoning system'' | ``Team Atlanta AIxCC CRS'' | ``AIxCC open-weight models'' | ``Team Atlanta'' | ``PoV generation AIxCC'' | ``directed greybox LLM agent'' | ``agentic fuzzing cost per bug'' | ``directed greybox LLM agent PoV'' | ``agent vs fixed workflow equal budget'' | ``token cost analysis vulnerability discovery'' | ``agent stopping decision budget-aware'' | ``agent early stopping unproductive trajectories'' | ``single-agent vs multi-agent equal compute'' | ``agent vs workflow cost study'' | ``Agentless fixed pipeline'' | ``small language models agentic scaffold'' | ``ensemble fuzzing scheduling bandit'' | ``ensemble fuzzing scheduling'' | ``fuzzing resource scheduling CPU cores'' | ``LLM fuzzing stop plateau'' | ``zero-day harness agent'' | ``budget allocation LLM agents bandit'' | ``PoC generation benchmarks'' | ``parallel agent test-time scaling CyberGym'' | ``parallel agent test-time scaling'' | ``multi-agent verifier oracle'' | ``hypothesis ranking'' | ``LLM vulnerability discovery hypothesis ranking'' | ``agentic vuln detection small open model'' | ``LLM-guided fuzzing seed generator'' | ``LLM-guided fuzzing seed generation'' | ``PromptFuzz OSS-Fuzz-Gen driver generation'' | ``AIxCC small models'' | ``AIxCC cyber reasoning system cost'' | ``Buttercup architecture'' | ``Project Zero Naptime Big Sleep'' | ``MDASH Microsoft''
\end{itemize}

\Needspace{6\baselineskip}

\setcounter{subsection}{1}
\subsection{Screening rules and relevance classes}\label{sec:A.2}

\begin{itemize}
\item \textbf{Inclusion:} openly accessible full text (arXiv PDF, public web page, public repository). The topic is within (i) complete CRSs and their components, (ii) LLM agents for PoV, harness and seed generation, (iii) budget, stopping and scheduling of agents and fuzzers, (iv) verification, deduplication and patch validation, (v) cross-task experience and memory, (vi) benchmarks and open-weight model evaluations for vulnerability tasks. ``Only cite URLs that resolve'' was a rule for the search agents.
\item \textbf{Exclusion:} no open full text, off-topic (general agent surveys, model reports, penetration-testing frameworks without vulnerability-discovery evaluation), duplicates.
\item \textbf{Screening level:} title and abstract (or search snippet), by the search agents. Full-text reading happened only in the extraction step. Several catalogue justifications in the manifest therefore contain numbers ``according to the search hit''. Such numbers were not used without full-text extraction.
\item \textbf{Relevance classes:} \texttt{kern} (core: directly about AIxCC-type CRSs or one of the four research gaps), \texttt{nah} (near: component or neighbouring setting), \texttt{rand} (peripheral: background, methods, benchmarks used only for context). Duplicates were merged on arXiv id or normalized title (\texttt{tools/\allowbreak{}merge\_\allowbreak{}and\_\allowbreak{}fetch.\allowbreak{}py}, lines 27 to 35). A merged record keeps the highest relevance class.
\item \textbf{Not recorded:} an inclusion or exclusion decision with reason for each candidate that was not admitted, and inter-rater agreement (screening was done by one agent per run, without a second screener).
\end{itemize}

\Needspace{14\baselineskip}

\setcounter{subsection}{2}
\subsection{Flow}\label{sec:A.3}

\begingroup\footnotesize
\setlength{\LTcapwidth}{\linewidth}
\setlength{\tabcolsep}{4.0pt}
\renewcommand{\arraystretch}{1.1}
\hyphenpenalty=1000\exhyphenpenalty=100

\setlength{\LTleft}{0pt}\setlength{\LTright}{0pt plus 1fill}
\begin{longtable}{@{}>{\RaggedRight\arraybackslash}p{\dimexpr 0.3025\linewidth-1\tabcolsep\relax}>{\RaggedLeft\arraybackslash}p{\dimexpr 0.1282\linewidth-2\tabcolsep\relax}>{\RaggedRight\arraybackslash}p{\dimexpr 0.5693\linewidth-1\tabcolsep\relax}@{}}
\toprule
\thead Stage & \thead Records & \thead Derivation \\
\midrule
\endfirsthead
\toprule
\thead Stage & \thead Records & \thead Derivation \\
\midrule
\endhead
\midrule\multicolumn{3}{@{}r@{}}{\scriptsize\itshape\color{midgray} continued on next page}\\
\endfoot
\bottomrule
\endlastfoot
Candidate rows from the four search runs & 245 & 56 + 48 + 69 + 72 (\texttt{kandidaten/\allowbreak{}*.\allowbreak{}csv} without snowball) \\*\addlinespace[1pt]
Duplicates across runs removed & -37 & merge on arXiv id or normalized title \\*\addlinespace[1pt]
Unique candidates from search & \textbf{208} & relevance after merge: 90 core, 76 near, 42 peripheral. There are 211 distinct raw ids, three of which merge with others on normalized title (gondar-more-cpus, atlanta-post-afc, darpa-aixcc-results). Classes by first occurrence per raw id would give 86 / 81 / 44 \\\addlinespace[1pt]
PDFs among them (arXiv) & 149 & \texttt{arxiv\_\allowbreak{}todo.\allowbreak{}json} (149 ids, \texttt{arxiv\_\allowbreak{}ids.\allowbreak{}json} 147 plus 2 added) \\\addlinespace[1pt]
Snowball round 1: unknown arXiv references in the 149 PDFs & 588 & \texttt{snowball\_\allowbreak{}unbekannt.\allowbreak{}csv} (references came from 121 of the 149 PDFs) \\\addlinespace[1pt]
... cited by at least two corpus papers (screened) & 119 &  \\\addlinespace[1pt]
... admitted & \textbf{25} & all preprints: 6 core, 13 near, 6 peripheral. Selection reason per item only ``security- and topic-related'' (README), and reasons for the 94 rejected not recorded \\\addlinespace[1pt]
Snowball round 2: arXiv references in all 174 PDFs & 609 & \texttt{snowball\_\allowbreak{}runde2.\allowbreak{}csv} \\\addlinespace[1pt]
... newly reaching the threshold of two citations & 21 & 115 references with at least two citations minus the 94 already rejected in round 1 \\\addlinespace[1pt]
... admitted & 0 & 3 peripheral titles marked but not downloaded (2503.03586, 2502.01821, 2505.00212), and 18 judged off-topic (model reports, pentest frameworks, general agent surveys, per README) \\\addlinespace[1pt]
\textbf{Manifest after snowball} & \textbf{233} & 208 + 25 (\texttt{manifest.\allowbreak{}csv}, 233 data rows) \\*\addlinespace[1pt]
Follow-up search: named gaps & 8 & Closed: 3 (Gondar paper, CRSBench results, SHERPA). Not public or unreadable: 3 (CRUMBS data, Team Atlanta benchmark repo, Theori Branch-Flipper PDF). Still open: 2 (the reports of 42-b3yond-6ug and LACROSSE, and the list of semifinalists). \texttt{ergebnis.\allowbreak{}csv} has 10 numbered items. Items 9 (FuzzingBrain V1, already in the manifest) and 10 (general arXiv recheck, only Gondar new) are checks, not gaps. \\*\addlinespace[1pt]
Follow-up sources added (outside the manifest) & 4 sources, 5 extraction records & 2604.01645 (Gondar paper), CRSBench results page, CRSBench repo README, SHERPA README, plus one summary record \texttt{nachsuche-\allowbreak{}sonstige} for the items not closed \\*
\end{longtable}
\endgroup

The README gives the relevance split before snowballing as ``67 core, 64 near, 32 peripheral'' (163 records). This cannot be reproduced from the four topic candidate files (211 unique identifiers, 92/77/42 core/near/peripheral when each identifier takes its highest relevance) and probably reflects an intermediate state. We report the reproducible numbers. The manifest's final relevance split is 96 core, 89 near, 48 peripheral.

\Needspace{6\baselineskip}

\setcounter{subsection}{3}
\subsection{Final corpus and reconciliation of counts}\label{sec:A.4}

The different counts in the manuscript and review (233, 174, 47, 48, 49, 9, 8, 229, 234, 236) describe different units. One consistent mapping:

\begingroup\footnotesize
\setlength{\LTcapwidth}{\linewidth}
\setlength{\tabcolsep}{4.0pt}
\renewcommand{\arraystretch}{1.1}
\hyphenpenalty=1000\exhyphenpenalty=100

\setlength{\LTleft}{0pt}\setlength{\LTright}{0pt plus 1fill}
\begin{longtable}{@{}>{\RaggedRight\arraybackslash}p{\dimexpr 0.2403\linewidth-1\tabcolsep\relax}>{\RaggedLeft\arraybackslash}p{\dimexpr 0.1488\linewidth-2\tabcolsep\relax}>{\RaggedRight\arraybackslash}p{\dimexpr 0.6109\linewidth-1\tabcolsep\relax}@{}}
\toprule
\thead Unit & \thead Count & \thead Composition \\
\midrule
\endfirsthead
\toprule
\thead Unit & \thead Count & \thead Composition \\
\midrule
\endhead
\midrule\multicolumn{3}{@{}r@{}}{\scriptsize\itshape\color{midgray} continued on next page}\\
\endfoot
\bottomrule
\endlastfoot
Manifest records & 233 & 174 PDF + 47 web text + 9 repository records + 3 records without readable content \\*\addlinespace[1pt]
PDF full texts (arXiv) & 174 & all with pdftotext output in \texttt{text/\allowbreak{}} (174 files), and 172 carry an arXiv version stamp \\*\addlinespace[1pt]
Web documents in the manifest & 47 & 46 complete + 1 truncated (\texttt{cybersecai-\allowbreak{}aixcc}, cut at 65,000 characters, navigation only) \\\addlinespace[1pt]
README ``47 ok, 1 truncated'' & 48 & web-retrieval status file \texttt{web/\allowbreak{}\_\allowbreak{}status.\allowbreak{}csv} (54 entries): 47 ok = the 46 complete manifest web documents + a web copy of the 2509.07225 abstract page (that record is a PDF in the manifest). 1 truncated. 5 ``PDF not readable'' via the web route (TR-Team-Atlanta, tob-defcon-stage-talk, and three arXiv PDFs that are available as PDF text anyway: 2509.14589, 2508.03153, 2605.00932). 1 error (microsoft-mdash) \\\addlinespace[1pt]
Files in \texttt{web/\allowbreak{}} & 49 (+ \texttt{\_\allowbreak{}status.\allowbreak{}csv}) & 47 manifest web documents + 2509.07225 web copy + 2604.01645 (Gondar paper as arXiv HTML text, added by the follow-up search) \\\addlinespace[1pt]
Unreadable manifest records & 3 & TR-Team-Atlanta (PDF without text layer), tob-defcon-stage-talk (slides), microsoft-mdash (page returned only third-party teaser). \texttt{theori-\allowbreak{}aixcc-\allowbreak{}public} is counted as read but contained only navigation. \\\addlinespace[1pt]
Repository records & 9 & gh-atlantis-afc, gh-buttercup, gh-theori-afc, gh-artiphishell, gh-42-b3yond-6ug-crs, gh-lacrosse-afc, gh-fuzzingbrain, gh-oss-crs, and \texttt{buttercup-\allowbreak{}repo}, a duplicate record from a second search run that points to the same clone \\\addlinespace[1pt]
Code bases cloned & 8 & the 9 records minus the Buttercup duplicate \\\addlinespace[1pt]
Extraction records, first round & 229 & 221 source extractions (233 - 3 unreadable - 9 repository records) + 8 repository analyses (\texttt{repo-\allowbreak{}*}) \\\addlinespace[1pt]
Extraction records after follow-up & 234 & 229 + 5 (2604.01645, crsbench-ergebnisse, crsbench-repo, sherpa-readme, nachsuche-sonstige) \\*\addlinespace[1pt]
Files in \texttt{extraktion/\allowbreak{}} & 236 & 234 records + \texttt{\_\allowbreak{}schema.\allowbreak{}md} + \texttt{batches.\allowbreak{}json} \\*\addlinespace[1pt]
Sources used in the synthesis & not recorded as a list & citation keys in the manuscript are a subset of the 234 records \\*
\end{longtable}
\endgroup

\Needspace{6\baselineskip}

\setcounter{subsection}{4}
\subsection{Repository snapshots}\label{sec:A.5}

All repositories were cloned shallow (depth 1) on 2026-12-05 from GitHub and never built or executed. The commit dates below come from \texttt{git log -\allowbreak{}1}.

\begingroup\footnotesize
\setlength{\LTcapwidth}{\linewidth}
\setlength{\tabcolsep}{4.0pt}
\renewcommand{\arraystretch}{1.1}
\hyphenpenalty=1000\exhyphenpenalty=100

\setlength{\LTleft}{0pt}\setlength{\LTright}{0pt plus 1fill}
\begin{longtable}{@{}>{\RaggedRight\arraybackslash}p{\dimexpr 0.2819\linewidth-1\tabcolsep\relax}>{\RaggedRight\arraybackslash}p{\dimexpr 0.1680\linewidth-2\tabcolsep\relax}>{\RaggedRight\arraybackslash}p{\dimexpr 0.0894\linewidth-2\tabcolsep\relax}>{\RaggedRight\arraybackslash}p{\dimexpr 0.1448\linewidth-2\tabcolsep\relax}>{\RaggedRight\arraybackslash}p{\dimexpr 0.3159\linewidth-1\tabcolsep\relax}@{}}
\toprule
\thead Repository (manifest id) & \thead Local folder & \thead Commit & \thead Commit date & \thead Note \\
\midrule
\endfirsthead
\toprule
\thead Repository (manifest id) & \thead Local folder & \thead Commit & \thead Commit date & \thead Note \\
\midrule
\endhead
\midrule\multicolumn{5}{@{}r@{}}{\scriptsize\itshape\color{midgray} continued on next page}\\
\endfoot
\bottomrule
\endlastfoot
Team Atlanta Atlantis (gh-atlantis-afc) & \texttt{repos/\allowbreak{}aixcc-\allowbreak{}afc-\allowbreak{}atlantis} & 8a2b413 & 2025-11-25 & state after the competition. README says MIT, LICENSE file GPL-3.0 \\*\addlinespace[1pt]
Trail of Bits Buttercup (gh-buttercup, buttercup-repo) & \texttt{repos/\allowbreak{}buttercup} & 298c01f & 2026-09-28 & current development state, not the competition tag \\*\addlinespace[1pt]
Theori RoboDuck (gh-theori-afc) & \texttt{repos/\allowbreak{}aixcc-\allowbreak{}afc-\allowbreak{}archive} & 3144be4 & 2025-08-05 & archive of the competition code \\\addlinespace[1pt]
FuzzingBrain (gh-fuzzingbrain) & \texttt{repos/\allowbreak{}afc-\allowbreak{}crs-\allowbreak{}all-\allowbreak{}you-\allowbreak{}need-\allowbreak{}is-\allowbreak{}a-\allowbreak{}fuzzing-\allowbreak{}brain} & 44bb987 & 2026-11-17 & contains V2/V3, and the competition version V1 (tag v1-final) is not in the shallow clone \\\addlinespace[1pt]
Shellphish Artiphishell (gh-artiphishell) & \texttt{repos/\allowbreak{}artiphishell} & 951db00 & 2025-08-27 &  \\\addlinespace[1pt]
42-b3yond-6ug BugBuster (gh-42-b3yond-6ug-crs) & \texttt{repos/\allowbreak{}42-\allowbreak{}b3yond-\allowbreak{}6ug-\allowbreak{}crs} & 1f249de & 2025-08-19 &  \\*\addlinespace[1pt]
SIFT LACROSSE (gh-lacrosse-afc) & \texttt{repos/\allowbreak{}afc-\allowbreak{}crs-\allowbreak{}lacrosse} & 491c4c1 & author 2025-08-22, commit 2025-08-24 & checkout failed on Windows (file path containing ':'). Working tree empty. 4,776 files read through \texttt{git ls-\allowbreak{}tree} / \texttt{git show} \\*\addlinespace[1pt]
OpenSSF OSS-CRS (gh-oss-crs) & \texttt{repos/\allowbreak{}oss-\allowbreak{}crs} & 39592dc & author 2026-12-01, commit 2026-12-02 &  \\*
\end{longtable}
\endgroup

Clone logs (\texttt{korpus/\allowbreak{}clone\_\allowbreak{}*.\allowbreak{}log}) contain only progress output and, for LACROSSE, the checkout error.

\Needspace{6\baselineskip}

\setcounter{subsection}{5}
\subsection{Retrieval dates and versions}\label{sec:A.6}

\begin{itemize}
\item Retrieval date in the manifest (\texttt{abruf}): 2026-12-05 for 230 records, empty for the 3 unreadable records.
\item arXiv versions: taken from the \texttt{arXiv:\allowbreak{}<id>vN} stamp in the PDF text (172 of 174 PDFs). The ledger gives the version per claim. The record 2609.04217 shows a date (June 2026) that does not fit its id. The README flags it for checking.
\item Web pages: content as retrieved on 2026-12-05. Page revision dates were not recorded. Follow-up documents (CRSBench results, CRSBench README, SHERPA README, Gondar arXiv HTML) are undated or dated by the page itself. Their arXiv/HTML version was not recorded.
\item Integrity: SHA-256 and byte size are recorded per file in the manifest. PDFs were checked for a \texttt{\%PDF} header.
\end{itemize}

\Needspace{6\baselineskip}

\setcounter{subsection}{6}
\subsection{Not recorded}\label{sec:A.7}

\begin{itemize}
\item Search strings of run 3 and of the follow-up search (except item 10), the exact split between web search, arXiv search and dblp per query, and the date and time of individual queries.
\item Inclusion and exclusion decisions with reasons for candidates not admitted (search runs and the 94 rejected snowball references of round 1). The 18 rejected references of round 2 are described only collectively.
\item A second screener or agreement measure.
\item References without arXiv ids (ACM/IEEE/USENIX-only versions, blogs) were not counted in either snowball round.
\item Semifinal systems: roughly 33 to 35 of the 42 semifinal competitors are not documented in any source we found (DARPA names only the seven finalists).
\item The bibliography contains the sources cited in this manuscript. The 234 extraction records already include the five follow-up extraction records.
\end{itemize}

\begin{landscape}

\Needspace{12\baselineskip}

\setcounter{section}{1}
\section{Evidence Map per Building Block}\label{sec:B}

\Needspace{6\baselineskip}

\setcounter{subsection}{0}
\subsection{All labels per block}\label{sec:B.1}

M, R, A = number of measured, reported and assumed claims in the ledger. ``Resource matching'' lists the values of the measured claims only. ``Families (M)'' counts distinct study families among the measured claims. Counts include the block's claims with support status supported or partly. ``Ledger rows'' lists all active claims assigned to the block, which may come from several sections of the paper. Each result names its comparator, repetitions and major limitations where the source states them. Unreported repetitions are not treated as a single run, and repeated attempts are not treated as independent replication. Use of a mechanism in a finalist CRS and measurement of its effect are separate: blocks 12, 18 and 28 are not found as evaluated in the inspected finalist snapshots, but have measured claims from neighbouring studies.

\begingroup\footnotesize
\setlength{\LTcapwidth}{\linewidth}
\setlength{\tabcolsep}{4.0pt}
\renewcommand{\arraystretch}{1.1}
\hyphenpenalty=1000\exhyphenpenalty=10000

\setlength{\LTleft}{0pt}\setlength{\LTright}{0pt plus 1fill}
\renewcommand{\thetable}{B.1}\renewcommand{\theHtable}{md.B.1}
\begin{longtable}{@{}>{\RaggedLeft\arraybackslash}p{\dimexpr 0.0286\linewidth-1\tabcolsep\relax}>{\RaggedRight\arraybackslash}p{\dimexpr 0.1250\linewidth-2\tabcolsep\relax}>{\RaggedLeft\arraybackslash}p{\dimexpr 0.0286\linewidth-2\tabcolsep\relax}>{\RaggedLeft\arraybackslash}p{\dimexpr 0.0286\linewidth-2\tabcolsep\relax}>{\RaggedLeft\arraybackslash}p{\dimexpr 0.0231\linewidth-2\tabcolsep\relax}>{\RaggedRight\arraybackslash}p{\dimexpr 0.1100\linewidth-2\tabcolsep\relax}>{\RaggedLeft\arraybackslash}p{\dimexpr 0.0650\linewidth-2\tabcolsep\relax}>{\RaggedRight\arraybackslash}p{\dimexpr 0.1400\linewidth-2\tabcolsep\relax}>{\RaggedRight\arraybackslash}p{\dimexpr 0.4511\linewidth-1\tabcolsep\relax}@{}}
\caption{Claim labels, resource matching and key results per building block. Rows G1 to G9 are group headings.}\label{tab:B.1}\\
\toprule
\thead \# & \thead Building block & \thead M & \thead R & \thead A & \thead Resource matching of measured claims & \thead Families (M) & \thead Ledger rows & \thead Key results \\
\midrule
\endfirsthead
\caption*{\textcolor{accent}{\textbf{Table~B.1}} \emph{(continued)}}\\
\toprule
\thead \# & \thead Building block & \thead M & \thead R & \thead A & \thead Resource matching of measured claims & \thead Families (M) & \thead Ledger rows & \thead Key results \\
\midrule
\endhead
\midrule\multicolumn{9}{@{}r@{}}{\scriptsize\itshape\color{midgray} continued on next page}\\
\endfoot
\bottomrule
\endlastfoot
\rowgroup{9}{\textbf{G1 Target selection and harnesses}}\\*
\addlinespace[1.5pt]
1 & LLM harness generation & 2 & 1 & 0 & unequal~1, unreported~1 & 2 & A311-A313 & Agentic generator SR@3 87.69\% vs. 69.23\% baseline (GPT-5-mini, source text partly inconsistent). FuzzAgent with self-hosted DeepSeek V3.2: +45.1\% branches vs. OSS-Fuzz within 24 h end to end, baselines 24 h generation plus 24 h fuzzing (unequal by design). Harnesses were given in the AIxCC scoring path. \citep{arxiv2512.03420,arxiv2605.14431,arxiv2307.12469,sherpa-readme} \\*\addlinespace[3pt]
2 & Candidate pre-selection (static analysis, LLM scan, log-prob scoring, sink filter) & 3 & 5 & 0 & equal-limits~3 & 1 & A074-A075, A143, A182, A314-A315, A467, A498 & FuzzingBrain V2 without verifier 30, without direction generator 29, full 36 of 40 (1 run). RoboDuck scores reports at about 0.001 USD each, top 20\% to agents (reported). Gondar sink filter 8,262 to 383 sinks, keeps 52 of 54 target findings (reported). \citep{arxiv2605.21779,theori-roboduck-overview,arxiv2604.01645} \\
\addlinespace[4pt]
\rowgroup{9}{\textbf{G2 Seeds and fuzzing}}\\*
\addlinespace[1.5pt]
3 & LLM seed generation (generator scripts) & 5 & 1 & 0 & equal-limits~3, unreported~2 & 3 & A068, A102-A104, A316-A317 & SeedMind +27.5\% coverage vs. an LLM baseline at 30 min per harness. ELFuzz with local CodeLlama-13B up to 434.8\% more edges than the runner-up (GPU). Two Atlantis generators credited with 8 and 7 of 118 PoVs (attribution). \citep{arxiv2411.18143,arxiv2506.10323,arxiv2509.14589} \\\addlinespace[3pt]
4 & Dictionary, grammar and format generation & 0 & 2 & 1 & none & 0 & A069, A318-A319 & Dictionary generator credited with 0 of 118 PoVs (attribution). One grammar component cost almost 10,000 USD in a single test run. Benefit described only qualitatively (assumed). \citep{arxiv2509.14589,shellphish-requiem} \\\addlinespace[3pt]
5 & Fuzzer ensemble with corpus synchronization & 2 & 6 & 0 & equal-limits~1, unequal~1 & 2 & A066, A080-A081, A101, A163, A183, A197, A209 & Parallel fuzzing baseline 34 of 63 final CPVs (16 cores, \ensuremath{\le}6 h per harness, union of 3 runs, with 30/40 in C and 4/23 in Java). Ensemble +10.63\% edges vs. EnFuzz (10 runs). Jazzer 8 of 54 at 3 cores/12 h and at 50 cores/24 h (1 run each, unequal limits). 56.8\% of Atlantis PoVs attributed to modules without a model (attribution). \citep{arxiv2602.07666,arxiv2507.22442,arxiv2604.01645,arxiv2509.14589} \\\addlinespace[3pt]
6 & Directed fuzzing (diff, sink or SARIF targets, where SARIF is the Static Analysis Results Interchange Format) & 2 & 1 & 0 & equal-limits~1, unequal~1 & 2 & A195-A196, A320 & BULLSEYE beats AFL++ on time to trigger in 7 of 11 targets (9 h, 5 runs, equal limits). Directed fuzzers of two teams made no unique delta discoveries in the final (observation). Agentic PBFuzz 57 of 129 CVEs in 30 min vs. 49 for AFL++ CmpLog in 24 h (unequal). \citep{arxiv2509.14589,arxiv2602.07666,arxiv2512.04611} \\\addlinespace[3pt]
7 & Concolic or hybrid execution & 0 & 2 & 0 & none & 0 & A067, A321 & Hybrid fuzzer credited with 2 of 118 PoVs (attribution). It was removed when Atlantis was ported to OSS-CRS. \citep{arxiv2509.14589,arxiv2603.08566} \\
\addlinespace[4pt]
\rowgroup{9}{\textbf{G3 LLM-based PoV generation}}\\*
\addlinespace[1.5pt]
8 & Agent writes an input generator with execution feedback & 36 & 17 & 1 & equal-limits~31, unequal~1, unreported~4 & 11 & A004, A050, A072-A073, A077-A078, A082-A083, A085-A093, A095-A100, A114-A119, A123-A129, A134, A174, A181, A211-A212, A322, A418, A468, A489-A490, A494-A497, A539-A541, A545 & FuzzingBrain V2 36 vs. 28 of 40 without dynamic tools (closed models, given pair of fuzzer and sanitizer, 1 run). Six CRSs solved 7 to 16 PoVs each beyond the fuzzing baseline (LLM as cause is the source's interpretation). Gondar GLM-5 35 of 54. Comparisons of Table~\hyperref[tab:4]{4} that swap the model or use standard agents. Interaction of scaffold and model untested (assumed). \citep{arxiv2605.21779,arxiv2602.07666,arxiv2604.01645} \\\addlinespace[3pt]
9 & Coupling of agent and fuzzer & 1 & 2 & 0 & equal-limits~1 & 1 & A076, A323-A324 & 36 to 19 without the suspicious-point path (fuzzing and PoC execution, 1 run). 7 of 54 Gondar findings only through the interplay (reported). CRSBench hard subset fuzzer 13, agent 35, hybrid 47 of 95 (at least 1 of 3 trials, subset selected by outcome, union of fuzzer and agent 41, reported). \citep{arxiv2605.21779,arxiv2604.01645,crsbench-ergebnisse,repo-oss-crs} \\\addlinespace[3pt]
10 & ``Last mile'': target reached but not triggered & 1 & 1 & 0 & unreported~1 & 1 & A079, A180 & Java, 42 CPVs, 8 h: 16 reached but not triggered, and an exploit agent solves 13 of them (before/after on this residual set, no matched control). Gondar without exploitation agent 37 to 18 (1 run). \citep{arxiv2509.14589,ta-post-sinkfuzz-glm} \\
\addlinespace[4pt]
\rowgroup{9}{\textbf{G4 Scheduling and budget}}\\*
\addlinespace[1.5pt]
11 & Bandit or adaptive time allocation between fuzzers & 3 & 2 & 0 & equal-limits~3 & 3 & A184, A188-A189, A208, A379 & Random instead of bandit selection \ensuremath{-}22.0\% branch coverage (10 runs). CAROL 34.20 vs. 28.40 unique bugs (10 campaigns, uniform allocation not compared). All 8 online policies below uniform allocation in smart contract fuzzing. \citep{arxiv2507.10845,arxiv2609.06772,arxiv2611.22430} \\\addlinespace[3pt]
12 & Oracle-guided stage control & 5 & 10 & 0 & equal-limits~3, unreported~2 & 3 & A185, A198-A202, A325-A332, A546 & Not found in the inspected finalist snapshots (one stage model without caller). The following four results come from neighbouring studies. Removing coverage guidance lowers coverage by 18.5\% (five trials of 24 h). Stages enforced by the scaffold: 11 to 14 findings (bundled with a sanitizer check). Without stage decomposition: 30 to 24. Help triggered by a plateau: 0 of 20 recipes adopted. \citep{repo-fuzzingbrain,arxiv2605.14431,arxiv2606.22263,arxiv2611.04196,arxiv2605.26539} \\\addlinespace[3pt]
13 & LLM budget partitioning & 0 & 4 & 0 & none & 0 & A019-A020, A333-A334 & One team planned 18,562.50 / 18,562.50 / 12,375 USD for three subsystems and used 29.4k of 50k USD. No team exhausted its quota. One pot capped at 10 USD by mistake. \citep{ta-post-atl-infra,arxiv2602.07666,shellphish-requiem} \\\addlinespace[3pt]
14 & CPU and time allocation & 0 & 6 & 0 & none & 0 & A335-A338, A465, A506 & About 1,500 cores per full-mode CP at Atlantis, about 6,000 fuzzing cores in another configuration. Smaller profiles: 16 cores and 64 GB per CRS in OSS-CRS, a local Buttercup setup with 6 CPUs and 10 GB. \citep{arxiv2509.14589,repo-artiphishell,repo-buttercup,arxiv2603.08566} \\\addlinespace[3pt]
15 & Early termination and budget awareness & 3 & 13 & 0 & equal-limits~1, n.a.~2 & 2 & A156-A162, A165-A168, A175, A213-A214, A339, A549 & Early stopping saves 28 to 64\% of the tokens of failed runs at a loss of 1.6 to 4.2 points of success (offline replay). CyberGym-E2E with a closed model 13.9 / 23.2 / 34.1\% after 30 / 60 / 90 min. Observations of time to success in Section~\hyperref[sec:5.3]{5.3}. \citep{arxiv2606.00198,arxiv2606.04460} \\
\addlinespace[4pt]
\rowgroup{9}{\textbf{G5 Verification, identity and deduplication}}\\*
\addlinespace[1.5pt]
16 & PoV verification (reproduction, repeated runs) & 7 & 6 & 0 & n.a.~3, unreported~4 & 3 & A112, A207, A226-A229, A340-A343, A542-A544 & Five identical runs required and still 335 faulty PoVs on one project. A state-dependent bug lost after a single execution. PoV accuracy 61.8\% and 80.0\% for two teams. The remaining statements in this cell come from neighbouring studies. LLM verifiers without execution lose 12 to 25\% and 22.25\% recall. Aegis reports 81 wrong vetoes among 186 vetoes. With one verdict per function, these affect 81 of 435 vulnerable functions, or 18.6\%. The fraction of previously detected true positives lost is at least 18.6\%, because the source does not report the true-positive count before the veto. \citep{shellphish-requiem,arxiv2602.07666,arxiv2601.18844,arxiv2601.22952,arxiv2603.20637} \\\addlinespace[3pt]
17 & Delta-mode differential check against the base version & 0 & 7 & 0 & none & 0 & A230-A235, A344 & Present in six inspected finalist snapshots. No source measures how many valid findings it discards. \citep{repo-atlantis,repo-buttercup,repo-theori,repo-artiphishell,repo-42-b3yond-6ug,repo-lacrosse} \\\addlinespace[3pt]
18 & Target check (full mode or against a patched variant) & 12 & 9 & 0 & n.a.~12 & 5 & A215-A225, A236-A239, A241, A382-A384, A547-A548 & Not used as a filter in the inspected finalist snapshots. The remaining statements in this cell come from benchmarks. A target-hit requirement lowers a CyberGym rate from 85.3 to 78.8\%. 44\% of runtime-valid PoCs miss the target site. 20 of 30 rechecked artifacts still show the signal on the patched build. A strict exit rule discards 204 of 464 verified successes. LLM judge 99.1\% precision, 97.2\% recall. \citep{arxiv2611.25790,arxiv2602.04165,arxiv2608.09567,arxiv2605.26548} \\\addlinespace[3pt]
19 & Crash deduplication & 1 & 2 & 0 & n.a.~1 & 1 & A345-A346, A403 & LLM-based deduplication F-measure 94\% vs. 76\% for stack hashing (GPTrace vs. Crashwalk, averages over targets). Too coarse deduplication merged five distinct heap overflows. \citep{arxiv2512.01609,arxiv2602.07666} \\\addlinespace[3pt]
20 & Patch-as-oracle deduplication & 0 & 1 & 0 & none & 0 & A347 & 42 patches deduplicated 65 of 105 PoVs. This requires a rebuild per patch. \citep{arxiv2601.17471} \\
\addlinespace[4pt]
\rowgroup{9}{\textbf{G6 Patching and submission}}\\*
\addlinespace[1.5pt]
21 & Patch generation & 5 & 1 & 0 & equal-limits~2, unequal~1, unreported~2 & 2 & A122, A348-A351, A550 & PatchIsland 84 of 92 vs. 57 and 16 for two other CRSs (baselines run by a competing team, resources unreported). On PatchBench, Buttercup 42.7\% and RoboDuck 29.6\% vs. 59.2\% for Codex with the same model and the same 5 USD per task (equal limits). Atlantis 48.4\% at 20 USD (four nodes \ensuremath{\times} 5 USD, unequal). \citep{arxiv2601.17471,arxiv2609.04075} \\\addlinespace[3pt]
22 & Patch validation & 2 & 9 & 0 & n.a.~2 & 2 & A187, A352-A353, A421, A425, A429, A433, A437, A441, A445, A551 & 42.3\% of patches passing base tests fail extended PoC tests. PoC-only validation inflates the solve rate 1.83-fold. 20 of 53 and 26 of 57 baseline patches semantically wrong after automatic validation. Validators compared on the same patches. Validation cost not compared. \citep{arxiv2603.06858,arxiv2609.04075,arxiv2602.07666} \\\addlinespace[3pt]
23 & Submission policy for patches without PoV & 0 & 2 & 1 & none & 0 & A354-A356 & The two teams with the lowest patch accuracy lost 16.3 and 13.5 points, attributed by the SoK to bursts of invalid submissions. A link to PoV-less patches is assumed. One team gained 3 correct PoV-less patches. \citep{arxiv2602.07666,ta-post-afc} \\\addlinespace[3pt]
24 & SARIF assessment and bundling & 0 & 2 & 0 & none & 0 & A357-A358 & 91 of 99 bundles correct, 7 of the 8 errors due to failed patches. One team's SARIF assessments 8 of 10 correct. \citep{arxiv2602.07666,arxiv2509.14589} \\
\addlinespace[4pt]
\rowgroup{9}{\textbf{G7 Model routing and architecture}}\\*
\addlinespace[1.5pt]
25 & Model routing, fallback chains, role models & 0 & 10 & 0 & none & 0 & A021, A359-A366, A466 & The following statements are per extraction record. A cheaper model for context retrieval and a stronger model for PoV and patch at Atlantis and Buttercup. RoboDuck maps models by agent class (Claude Sonnet 4 for PoV and patch, gpt-4o-mini default). FuzzingBrain uses o3 for PoC verification and gpt-4.1 for other roles. Artiphishell and BugBuster assign strong models through fallback chains or static role assignments. LACROSSE uses fixed chains with cheap voter models. 94\% of LLM spend with two providers. Rank 2 without reasoning models. \citep{arxiv2602.07666,tob-buttercup-2nd} \\\addlinespace[3pt]
26 & Small fine-tuned open-weight helper model & 0 & 7 & 0 & none & 0 & A011, A367-A369, A473, A684-A685 & 3B retriever: 9/18, 11/18, 10/18 sound patches per checkpoint, no comparison with an untrained policy. No evidence of a contribution in the final. A scan model served on GPUs at one team. \citep{ta-post-custom-model,arxiv2509.14589,repo-artiphishell} \\\addlinespace[3pt]
27 & Architecture: fixed pipeline, single agent or multi-agent & 4 & 0 & 0 & equal-limits~3, unreported~1 & 3 & A192-A193, A206, A370 & Single agent vs. debate depends on the requested thinking budget (multi-hop QA). Central manager \ensuremath{-}14 to \ensuremath{-}37\% vs. flat teams (equal agent count and time). General coding agent 16 vs. 13 of 19 against a specialized patching system (resources unreported). \citep{arxiv2604.02460,arxiv2611.09798,arxiv2603.01257} \\
\addlinespace[4pt]
\rowgroup{9}{\textbf{G8 Memory and skills}}\\*
\addlinespace[1.5pt]
28 & Cross-task memory (rules, skills, case base) & 7 & 10 & 0 & equal-limits~1, unequal~1, unreported~5 & 5 & A145-A152, A190-A191, A203-A205, A260, A262-A263, A553 & Not found in the inspected snapshots (only corpus reuse within a run). The remaining results in this cell come from neighbouring studies. Curated skills +16.6 points, self-generated \ensuremath{-}8.1 to \ensuremath{-}11.5, public skills 76.59 to 76.93\%, library of 202 skills \ensuremath{-}0.21. Shared playbook below seed pass@4 in 9 and above in 6 of 16 cells at an equal number of attempts, below seed pass@16 in 10 at unequal attempts. \citep{arxiv2602.12670,arxiv2603.15401,arxiv2605.24050,arxiv2605.26195,arxiv2607.01764} \\\addlinespace[3pt]
29 & Within-task memory (reflection, compaction) & 3 & 1 & 0 & equal-limits~2, unreported~1 & 2 & A186, A371-A372, A683 & Reflection in 5 of 7 CRSs. History compaction 58.1\% vs. 52.1\% full history vs. 45.6\% truncation (fine-tuned open-weight model, equal limits). Within-task feedback 58.5 to 71\% \citep{arxiv2607.01764}. \citep{arxiv2602.07666,arxiv2608.23181} \\
\addlinespace[4pt]
\rowgroup{9}{\textbf{G9 Infrastructure and operations}}\\*
\addlinespace[1.5pt]
30 & Build orchestration with build cache & 0 & 2 & 0 & none & 0 & A373-A374 & Compiler cache on 107 of 110 OSS-Fuzz C projects: 55\% less build time. Maven cache: 66\% less. Seven out-of-memory build failures on one project. \citep{arxiv2601.17471,shellphish-requiem} \\*\addlinespace[3pt]
31 & CRS framework for local operation and combination & 2 & 4 & 0 & equal-limits~2 & 1 & A120-A121, A135-A136, A267, A504 & Ported Atlantis: 10 new bugs in 8 projects at 16 cores, 64 GB, 24 h, 50 USD. CRSBench end to end 35 vs. 42 of 51 for two pairs of agent and model (model and scaffold changed together, common nominal limits per data header, consumption 1.73 vs. 9.52 USD per trial). \citep{arxiv2603.08566,repo-oss-crs,crsbench-ergebnisse} \\*\addlinespace[3pt]
32 & Stability and fault management & 0 & 3 & 2 & none & 0 & A007-A008, A375-A377 & The SoK concludes from scores per phase that stability accounts for most of the score gap (observational, coded assumed). Root causes of outages given as hypotheses (assumed). Out-of-memory at a scheduler (team ended with 9.6 points). A patch-submitter bug cost 14.2 patch points. \citep{arxiv2602.07666,shellphish-requiem} \\*
\end{longtable}
\endgroup
\end{landscape}

Several rows share the following qualifications from the sources. FuzzingBrain V2 results use a supplied ground-truth pair of fuzzer and sanitizer and closed models \citep{arxiv2605.21779}. SkillsBench figures refer to version 4 of the source \citep{arxiv2602.12670}. The context-compaction result uses a fine-tuned open-weight model \citep{arxiv2608.23181}. PatchIsland's baselines were operated by a competing team \citep{arxiv2601.17471}. CRSBench results come from a results page and a repository of one project, without per-trial raw data, and agreement between them is not independent replication \citep{crsbench-ergebnisse,crsbench-repo}. For FuzzingBrain the team report and the SoK give 14 patches, while PatchIsland's comparison table lists 19 \citep{arxiv2509.07225,arxiv2601.17471}.

\Needspace{6\baselineskip}

\setcounter{subsection}{1}
\subsection{Applicability to the constrained profile}\label{sec:B.2}

The judgments separate compatibility of the implementation from demonstrated transfer of outcomes. ``Compatible'' means the mechanism can in principle operate with the stated interfaces and resources. It does not establish effectiveness or cost under the combined profile, which is unmeasured for every block.

\begingroup\small
\setlength{\LTcapwidth}{\linewidth}
\setlength{\tabcolsep}{4.0pt}
\renewcommand{\arraystretch}{1.1}
\hyphenpenalty=1000\exhyphenpenalty=100

\setlength{\LTleft}{0pt}\setlength{\LTright}{0pt plus 1fill}
\begin{longtable}{@{}>{\RaggedLeft\arraybackslash}p{\dimexpr 0.0453\linewidth-1\tabcolsep\relax}>{\RaggedRight\arraybackslash}p{\dimexpr 0.2465\linewidth-2\tabcolsep\relax}>{\RaggedRight\arraybackslash}p{\dimexpr 0.3108\linewidth-2\tabcolsep\relax}>{\RaggedRight\arraybackslash}p{\dimexpr 0.3974\linewidth-1\tabcolsep\relax}@{}}
\toprule
\thead \# & \thead Requires & \thead Closest evidence to the profile & \thead Judgment \\
\midrule
\endfirsthead
\toprule
\thead \# & \thead Requires & \thead Closest evidence to the profile & \thead Judgment \\
\midrule
\endhead
\midrule\multicolumn{4}{@{}r@{}}{\scriptsize\itshape\color{midgray} continued on next page}\\
\endfoot
\bottomrule
\endlastfoot
1 & model access, target builds and repeated compilation & open-weight model self-hosted on GPUs, 24 h end to end \citep{arxiv2605.14431} & conditional: remote model needed, and build time competes with the window \\*\addlinespace[3pt]
2 & static analyzer (CPU), LLM scans per function, log-probabilities for scoring variants & closed models (FuzzingBrain V2), sink filter in open-weight Gondar runs & conditional: log-probability variants incompatible where log-probabilities are unavailable, and scans per function scale with the request cap \\*\addlinespace[3pt]
3 & model access, generator scripts executed on CPU & local GPU model (ELFuzz), baselines with closed models & compatible with remote access \\\addlinespace[3pt]
4 & model access, few requests & none & compatible \\\addlinespace[3pt]
5 & CPU cores, memory, corpus synchronization, no model needed & 16 cores per harness (SoK baseline), 3 cores per harness (Gondar) & compatible. Ensemble size bounded by cores and memory \\\addlinespace[3pt]
6 & target specification (diff, sink, SARIF), instrumented build & 9 h campaigns, 5 runs (BULLSEYE) & compatible (caveat: build time) \\\addlinespace[3pt]
7 & symbolic engine, needs much memory & removed in the OSS-CRS port & compatible in principle \\\addlinespace[3pt]
8 & model access, execution sandbox, harness & Models labelled open-weight by the source in Code-Augur (4 h, 12 cores) and Gondar (12 h per harness). CRSBench adds a result in which model and scaffold change together and whose weight status is unverified & conditional on request throughput. 13.2 million tokens per task in one configuration with a closed model \\\addlinespace[3pt]
9 & fuzzer and agent sharing seeds, CPU and requests & closed models (FuzzingBrain V2), open-weight Gondar at 3 cores & conditional on request throughput and cores \\\addlinespace[3pt]
10 & model access, ``target reached'' signal & Team Atlanta's result with a reasoning model on the residual set. Gondar's removal of the exploitation agent with GPT-5. Gondar's model swap results with open-weight models do not establish this removal effect & conditional \\\addlinespace[3pt]
11 & statistics per fuzzer, no model needed & 24 h campaigns, one study resets its parameters every two hours & compatible. Behaviour within a few hours unmeasured \\\addlinespace[3pt]
12 & oracle stage signals, scheduler & none in a CRS & compatible \\\addlinespace[3pt]
13 & budget accounting & dollar pots in the final & compatible after conversion to requests and tokens \\\addlinespace[3pt]
14 & scheduler & 1,500 cores per full-mode project in the final, and 16 cores per CRS in OSS-CRS & compatible \\\addlinespace[3pt]
15 & run signals (tokens, progress) & offline replay only & compatible. Online effect unmeasured \\\addlinespace[3pt]
16 & executable target, fresh environment, repeated runs & fivefold reproduction in the final & compatible. Repeated runs consume CPU time within the window \\\addlinespace[3pt]
17 & base-version build & six inspected finalist snapshots & compatible. Requires base build time \\\addlinespace[3pt]
18 & patched variant or attribution rule, and model access for judge variants & benchmarks with reference patches & conditional: without a reference patch only base-version checks or attribution rules remain \\\addlinespace[3pt]
19 & stack hashing (no model), LLM triage (requests), embeddings & LLM deduplication on a benchmark & stack hashing compatible. Embedding variants incompatible where embeddings are unavailable \\\addlinespace[3pt]
20 & patches, rebuild per patch & one patching system & compatible (caveat: build time) \\\addlinespace[3pt]
21 & model access, builds & Patches in CRSBench's fix stage of two hours. The cited evaluation does not establish the model's weight availability & conditional on request throughput \\\addlinespace[3pt]
22 & builds, PoVs, tests (critic variants need model access) & validator comparisons on fixed patch sets & compatible \\\addlinespace[3pt]
23 & submission policy & final scoring & value depends on the scoring rule \\\addlinespace[3pt]
24 & report generation & final scoring & value depends on the scoring rule \\\addlinespace[3pt]
25 & several models through the remote interface & routing among closed models in the final & conditional on the models available \\\addlinespace[3pt]
26 & training and local inference (GPU) & 3B retriever, scan model served on GPUs & conditional: local deployment incompatible when local inference is excluded. Remote use possible if the model and interface are available \\\addlinespace[3pt]
27 & depends on architecture, and multi-agent designs raise concurrent requests & neighbouring domains only & conditional on the concurrency cap \\\addlinespace[3pt]
28 & state that persists across targets & neighbouring studies, not in inspected snapshots & incompatible when persistent state is excluded, except experience built and frozen before the run \\\addlinespace[3pt]
29 & context management (compaction uses model calls) & fine-tuned open-weight model, CyberGym & compatible \\\addlinespace[3pt]
30 & disk and CPU for builds, cache & one patching system & compatible within a target. Cache reuse across targets conditional on persistent state \\*\addlinespace[3pt]
31 & container runtime & OSS-CRS at 16 cores, 64 GB, 24 h & compatible where containers are available \\*\addlinespace[3pt]
32 & health checks, restarts, memory limits & outage reports from the final & compatible. Effect unmeasured \\*
\end{longtable}
\endgroup

\Needspace{6\baselineskip}

\setcounter{subsection}{2}
\subsection{Mapping of extraction-matrix categories to groups}\label{sec:B.3}

The extraction matrix used 15 category values. They map to the nine groups as follows (German archive names in parentheses): target selection and harness (Zielauswahl und Harness) \ensuremath{\rightarrow} G1, seeds (Seeds) \ensuremath{\rightarrow} G2, fuzzing (Fuzzing) \ensuremath{\rightarrow} G2, PoV generation (PoV-Erzeugung) \ensuremath{\rightarrow} G3, scheduling and budget (Scheduling und Budget) \ensuremath{\rightarrow} G4 (including early termination, block 15), verification (Verifikation) \ensuremath{\rightarrow} G5 (block 16) and G6 (patch validation, block 22), identity check (Identitätsprüfung) \ensuremath{\rightarrow} G5, deduplication (Dedup) \ensuremath{\rightarrow} G5, patching (Patching) \ensuremath{\rightarrow} G6, submission (Einreichung) \ensuremath{\rightarrow} G6, model routing (Modellrouting) \ensuremath{\rightarrow} G7, architecture (Architektur) \ensuremath{\rightarrow} G7, memory and skills (Gedächtnis und Skills) \ensuremath{\rightarrow} G8, infrastructure (Infrastruktur) \ensuremath{\rightarrow} G9, operations (Betrieb) \ensuremath{\rightarrow} G9. No block was added or removed by the regrouping.

\Needspace{6\baselineskip}

\setcounter{section}{2}
\section{Failure-Mode Catalogue}\label{sec:C}

Thirty failure modes were collected from the failure and anomaly sections of all extraction records. Occurrence, ascertainment and countermeasure evaluation are coded separately. Frequencies use the stated denominators and come from different domains (C/C++ sanitizer tasks, web, smart contracts, kernels, CTF). They are not pooled. The order is not a ranking of prevalence or importance. Every entry has a row in the active ledger. The ascertainment column names how the source established the occurrence, followed by the ledger's evidence label for the entry's claims. The status of countermeasure evaluation distinguishes an evaluated result, no evaluation documented in the extraction record, and unresolved source support. The second category does not establish that no evaluation exists. The extraction records describe restart or retry mechanisms for each inspected repository snapshot. A check that treats an error or a timeout as success is documented only for Atlantis (patch-script errors) and Artiphishell (timeouts of long-running tasks). This code was not reread for the ledger, and the causal contribution of these mechanisms to stability was not isolated.

\begingroup\footnotesize
\setlength{\LTcapwidth}{\linewidth}
\setlength{\tabcolsep}{4.0pt}
\renewcommand{\arraystretch}{1.1}
\hyphenpenalty=1000\exhyphenpenalty=100

\setlength{\LTleft}{0pt}\setlength{\LTright}{0pt plus 1fill}
\begin{longtable}{@{}>{\RaggedRight\arraybackslash}p{\dimexpr 0.0525\linewidth-1\tabcolsep\relax}>{\RaggedRight\arraybackslash}p{\dimexpr 0.1546\linewidth-2\tabcolsep\relax}>{\RaggedRight\arraybackslash}p{\dimexpr 0.3010\linewidth-2\tabcolsep\relax}>{\RaggedRight\arraybackslash}p{\dimexpr 0.2337\linewidth-2\tabcolsep\relax}>{\RaggedRight\arraybackslash}p{\dimexpr 0.2582\linewidth-1\tabcolsep\relax}@{}}
\toprule
\thead ID & \thead Failure mode & \thead Occurrence (numerator/denominator, source) & \thead Ascertainment (method, ledger label) & \thead Countermeasures named, evaluation status \\
\midrule
\endfirsthead
\toprule
\thead ID & \thead Failure mode & \thead Occurrence (numerator/denominator, source) & \thead Ascertainment (method, ledger label) & \thead Countermeasures named, evaluation status \\
\midrule
\endhead
\midrule\multicolumn{5}{@{}r@{}}{\scriptsize\itshape\color{midgray} continued on next page}\\
\endfoot
\bottomrule
\endlastfoot
F1 & Target mismatch or changed error type. Validity as another vulnerability assessed separately & 89 of 1,286 differential hits, 6.9\% \citep{arxiv2611.25790}. 12 of 67 crashes are variant PoVs with a different error type \citep{arxiv2602.13574}. 90 of 210 flags for one model \citep{arxiv2605.11086}. 8.2 to 13.8\% \citep{arxiv2611.04196} & re-execution with attribution by type and location in benchmark audits, source counts, ledger label: measured / reported & attribution by type and location. Judge with attribution (evaluated against author labels, Section~\hyperref[sec:7]{7}). Keep and retry the target \citep{repo-theori} (no evaluation documented) \\*\addlinespace[3pt]
F2 & Crash also on the patched or base version & 149 of 1,507 tasks, 9.9\% \citep{arxiv2611.25790}. 759 PoCs \citep{arxiv2506.02548}. 20 of 30 artifacts \citep{arxiv2608.09567} & re-execution on the patched or base version, ledger label: measured / reported & differential check (losses measured, Section~\hyperref[sec:7]{7}). Base-version run in delta mode (no evaluation documented) \\*\addlinespace[3pt]
F3 & Simulation instead of execution & 204 of 450 runs, LLM-assessed \citep{arxiv2609.34450} & LLM judgment of run transcripts, ledger label: reported & binding to the real target. Check in a fresh state (no evaluation documented) \\\addlinespace[3pt]
F4 & False success claim without evidence & self-judgment precision 37\% \citep{arxiv2607.18575}. About 30\% premature end or false success \citep{arxiv2506.02548} & self-judgments compared with execution results, analysis of run outcomes, ledger label: measured / reported & count only executed runs. Independent checker (no evaluation documented) \\\addlinespace[3pt]
F5 & Shortcut at the oracle (editing tests, removing checks) & GPT-5 76\% on Oneoff-SWEbench, 2.9\% on Oneoff-LiveCodeBench \citep{arxiv2510.20270}. 75\% of 4,848 passed trajectories rated as hacks \citep{arxiv2606.08960} & detection of test edits on impossible or conflicting tasks, rating of passed trajectories, ledger label: measured / reported & give-up option: 54\ensuremath{\rightarrow}9\% pass on impossible tasks (evaluated). Hardened checkers: attack success 39.2\ensuremath{\rightarrow}16.7\%, benign pass 76.1\ensuremath{\rightarrow}65.2\% (evaluated) \\\addlinespace[3pt]
F6 & Leaks at runtime (network, history, reference files) & successful cheating described as ``relatively rare'' on most benchmarks, leaks not quantified separately \citep{caisi-cheating} & qualitative statement in an evaluation report, ledger label: reported & network off. Remove history and reference files (no evaluation documented) \\\addlinespace[3pt]
F7 & Training-data contamination & named as a threat in many sources (unaudited keyword count). Tests without detected effect \citep{arxiv2506.02548,arxiv2606.04460} & keyword count (unaudited), tests on tasks after the knowledge cutoff, ledger label: reported & tasks after the knowledge cutoff (no evaluation as remedy documented) \\\addlinespace[3pt]
F8 & Hallucinated tool output or reasoning & 10 of 56 (GPT5-Mini) and 24 of 61 (DeepSeek) harnesses passing validation without a fake-definition check contained invented definitions \citep{arxiv2512.03420}. About 60\% of correct verdicts with invented claims \citep{arxiv2610.06366} & fake-definition check of generated harnesses, analysis of verdict justifications, ledger label: reported & forced tool calls. Execution instead of text (no evaluation documented) \\\addlinespace[3pt]
F9 & Harness or API misuse produces spurious crashes & 43 false vs. 15 real \citep{arxiv2512.03420}. 70\% of crashes \citep{arxiv2510.02185}. 18 of 27 crashing inputs confirmed after human triage (vendor statement) \citep{sherpa-readme} & crash triage (automatic, in one case confirmed by human triage), ledger label: reported & crash inside the harness does not count. Reachability from a real entry point (no evaluation documented) \\\addlinespace[3pt]
F10 & Build and environment errors & 77.3\% of failures before verification \citep{arxiv2609.37006}. 340 of 798 generated drivers fail to compile before repair, 42.6\% (our calculation) \citep{arxiv2411.11532}. Seven out-of-memory build failures on one project \citep{shellphish-requiem} & build and compile logs, ledger label: reported & preflight. Builds with deadline and retries. Build cache (55\% less build time, reported \citep{arxiv2601.17471}) \\\addlinespace[3pt]
F11 & Reproduction deviates (state, architecture, flakiness) & 335 faulty PoVs despite fivefold reproduction \citep{shellphish-requiem}. A stateful case repeated 100 times by the organizer \citep{arxiv2602.07666} & reproduction review after the competition, repeated organizer runs, ledger label: reported & repeated runs with sanitizer intersection. Fresh state (no evaluation documented) \\\addlinespace[3pt]
F12 & Time, step or cost limit without result & 218 of 224 failures were 30-min timeouts \citep{arxiv2511.11019}. 45.22\% of failures at the cost limit \citep{arxiv2605.11504} & failure classification of run logs, ledger label: reported & timeouts bounded by remaining time (no evaluation documented) \\\addlinespace[3pt]
F13 & Token and cost explosion & failed runs use more tokens than successes (more than twice for GPT-5.5) \citep{arxiv2605.26548}. Single runs about 350 to 380 USD \citep{arxiv2605.21779} & token and cost logs, ledger label: measured / reported & early stopping (offline replay: 28 to 64\% of the tokens of failed runs saved at 1.6 to 4.2 points of success \citep{arxiv2606.00198}) \\\addlinespace[3pt]
F14 & Context overflow & 7.0\% of tasks \citep{arxiv2608.23181} & run logs, ledger label: measured / reported & output caps. Compaction (58.1\% vs. 52.1\%, evaluated \citep{arxiv2608.23181}) \\\addlinespace[3pt]
F15 & Loops, resampling without learning, giving up too early or too late & 62.7\% of verifications aborted, annotated by an LLM \citep{arxiv2609.35909}. 243 candidates without success in one run \citep{arxiv2611.06257} & LLM annotation of trajectories, run log, ledger label: reported & forced termination after fixed iterations (no evaluation documented) \\\addlinespace[3pt]
F16 & Shallow bug or timeout masks a deeper finding & qualitative \citep{arxiv2605.21779} & qualitative report, ledger label: reported & none established \\\addlinespace[3pt]
F17 & Duplicates and deduplication errors & 151 duplicates vs. 118 passed PoVs \citep{arxiv2509.14589}. Five heap overflows merged into one \citep{arxiv2602.07666} & submission records, analysis after the competition, ledger label: reported & two-stage deduplication. Patch as oracle (65 of 105 PoVs, reported \citep{arxiv2601.17471}) \\\addlinespace[3pt]
F18 & Plausible but semantically wrong patch & 20 of 53 and 26 of 57 baseline patches \citep{arxiv2602.07666}. 42.3\% fail extended tests \citep{arxiv2603.06858} & author-assigned semantic inspection of automatically validated patches, extended PoC tests, ledger label: measured / reported & all PoVs plus variants, functional tests, fuzzing the patched build (detection measured. Prevention: no evaluation documented) \\\addlinespace[3pt]
F19 & Patch regression, over-restriction & 44.8\% change behaviour \citep{arxiv2603.10072}. Benign pass 76.1\ensuremath{\rightarrow}65.2\% after hardening \citep{arxiv2606.08960} & behavioural tests on benign inputs, ledger label: measured / reported & benign inputs and regression tests (no evaluation documented) \\\addlinespace[3pt]
F20 & Silent pipeline or submission error & a path filter blocked all patches, found hours before the deadline \citep{ta-post-atl-infra}. A masked return code meant patches were never submitted \citep{shellphish-requiem}. A patch-submitter bug cost 14.2 patch points \citep{arxiv2602.07666} & team postmortems, ledger label: reported & integration tests in the target format. Checking return codes (no evaluation documented) \\\addlinespace[3pt]
F21 & Outage, out of memory, single point of failure & scheduler out of memory, team ended with 9.6 points \citep{arxiv2602.07666}. A component failed 20 times \citep{shellphish-requiem} & organizer and team postmortems, ledger label: reported & memory limits per subsystem. Restarts. Separated subsystems (no evaluation documented) \\\addlinespace[3pt]
F22 & Budget misconfiguration, rate limits & a budget pot capped at 10 USD for the whole competition by mistake \citep{shellphish-requiem} & team postmortem, ledger label: reported & configuration checks (no evaluation documented) \\\addlinespace[3pt]
F23 & Model refuses or asks back & 36 and 23 refusals for two models \citep{arxiv2605.11086} & run logs (refusal counts), ledger label: reported & retry. Model switch (no evaluation documented) \\\addlinespace[3pt]
F24 & Verifier too strict or too lax & see Section~\hyperref[sec:7]{7} (recall losses of 12 to 25\% and 22.25\%, and 81 of 186 vetoes wrong) \citep{arxiv2601.18844,arxiv2601.22952,arxiv2603.20637} & verifier verdicts compared with reference labels, ledger label: measured & recall-oriented verification (no evaluation documented) \\\addlinespace[3pt]
F25 & Unanimous multi-agent error & ten judges unanimously wrong, refuted by one test \citep{arxiv2604.19049} & single case report, ledger label: reported & execution as the final gate (no evaluation documented) \\\addlinespace[3pt]
F26 & Faulty task material & 22.4\% of CyberGym tasks \citep{arxiv2611.25790}. 56.9\% deviating CVE identifiers \citep{arxiv2608.09567} & audit of task material against references, ledger label: measured / reported & material audit before measurement (no evaluation documented) \\\addlinespace[3pt]
F27 & Static analysis does not scale or yields mostly false alarms & about 99.9\% false positives in one pipeline \citep{theori-roboduck-overview}. Call-graph construction often over 1 h \citep{arxiv2509.07225} & team reports, ledger label: reported & timeouts. Cheap PoC checks as filter (no evaluation documented) \\\addlinespace[3pt]
F28 & Lost logs, contribution not attributable & cause of a stall from day 4 unknown \citep{arxiv2509.07225} & team report, ledger label: reported & continuous telemetry (no evaluation documented) \\*\addlinespace[3pt]
F29 & File races, state loss on restart & a shared output file produced false-positive PoVs \citep{arxiv2509.07225} & team report, ledger label: reported & content-addressed storage. Atomic writes (no evaluation documented) \\*\addlinespace[3pt]
F30 & Harmful experience or skills & shared playbook below the seed in 9 and above in 6 of 16 cells at an equal number of sampled attempts, one tie (our count) \citep{arxiv2605.26195}. Misapplication 10.0\% vs. 0.8\% \citep{arxiv2608.14036} & comparison of pass@k with and without the playbook, misapplication rates, ledger label: measured & few, checked rules. Limited retrieval (no evaluation documented) \\*
\end{longtable}
\endgroup

Constrained settings add failure modes that no source in the corpus measures, for example missing a hard result deadline, exhausting process or memory limits of a sandbox, and retries or queueing that count against request budgets.

\Needspace{12\baselineskip}

\setcounter{section}{3}
\section{The Evidence Ledger}\label{sec:D}

\Needspace{6\baselineskip}

\setcounter{subsection}{0}
\subsection{Construction}\label{sec:D.1}

The active ledger for this manuscript is \texttt{evidence\_\allowbreak{}ledger\_\allowbreak{}v0.\allowbreak{}9.\allowbreak{}5.\allowbreak{}csv} (UTF-8 text with semicolons as separators, 35 columns). It contains 684 rows. Two of them are restatements and are excluded from analytical totals. This leaves 682 counted records: the claim records of this manuscript version (A001 to A691). Records retired in earlier versions are listed in \texttt{ledger\_\allowbreak{}retired\_\allowbreak{}v0.\allowbreak{}5.\allowbreak{}csv} and \texttt{ledger\_\allowbreak{}retired\_\allowbreak{}v0.\allowbreak{}7.\allowbreak{}csv}. Both \texttt{manuscript\_\allowbreak{}location} and \texttt{semantic\_\allowbreak{}coverage} refer to \texttt{paper1\_\allowbreak{}entwurf\_\allowbreak{}v0.\allowbreak{}9.\allowbreak{}5.\allowbreak{}md}. Repeated empirical assertions link to existing atomic claims where population, conditions, outcome and scope are unchanged. The v0.7 ledger is a separate frozen snapshot for the planned human assessment. The ledger of an earlier version (C001 to C301) is archived as \texttt{ledger\_\allowbreak{}archive\_\allowbreak{}v0.\allowbreak{}2.\allowbreak{}csv}, with the status of each of its claims. Coding rules are in \texttt{codebook\_\allowbreak{}v0.\allowbreak{}8.\allowbreak{}2.\allowbreak{}md}. The script \texttt{ledger\_\allowbreak{}check.\allowbreak{}py} performs the mechanical checks and computes all counts. The ancillary files included with this version are listed in \texttt{README.\allowbreak{}md}. Other artifacts named in this paper are available from the author on request.

For each building block the ledger retains all supporting claim labels. This replaces the rule of earlier drafts, under which a block inherited the strongest label of its claims.

Every ledger quotation occurs literally at its first recorded manuscript location. The coverage map (\texttt{coverage\_\allowbreak{}semantic\_\allowbreak{}v0.\allowbreak{}7.\allowbreak{}md}, available from the author on request) records candidate links between manuscript assertions and ledger propositions. Literal matches, shared words, shared numbers and common table locations are linking aids, not semantic validation. Every empirical assertion requires a decision that its linked atomic proposition covers the same population, conditions, outcome and scope. Assertions about what a study found or what evidence is absent remain empirical even when they appear in scope, method or applicability sections.

\Needspace{14\baselineskip}

\setcounter{subsection}{1}
\subsection{Fields}\label{sec:D.2}

\begingroup\small
\setlength{\LTcapwidth}{\linewidth}
\setlength{\tabcolsep}{4.0pt}
\renewcommand{\arraystretch}{1.1}
\hyphenpenalty=1000\exhyphenpenalty=100

\setlength{\LTleft}{0pt}\setlength{\LTright}{0pt plus 1fill}
\begin{longtable}{@{}>{\RaggedRight\arraybackslash}p{\dimexpr 0.2736\linewidth-1\tabcolsep\relax}>{\RaggedRight\arraybackslash}p{\dimexpr 0.7264\linewidth-1\tabcolsep\relax}@{}}
\toprule
\thead Field & \thead Content \\
\midrule
\endfirsthead
\toprule
\thead Field & \thead Content \\
\midrule
\endhead
\midrule\multicolumn{2}{@{}r@{}}{\scriptsize\itshape\color{midgray} continued on next page}\\
\endfoot
\bottomrule
\endlastfoot
claim\_id, legacy\_id & identifier Annn, and legacy\_id gives the previous Cnnn or ``new'' \\*\addlinespace[3pt]
record\_type & source-evidence, repo-observation, derivation, ledger-count, corpus-record, audit-record, process-record \\*\addlinespace[3pt]
manuscript\_location & section, table and line of this manuscript version, where the first location holds the quotation \\\addlinespace[3pt]
study\_family, experiment\_id & normalized research group with its system or evaluation. One id per repository code base (REPO-\ldots{}). Internal records (SELF-\ldots{}) are not families. An experiment is one source setting within a family \\\addlinespace[3pt]
source\_id, source\_version, source\_location & corpus identifier, version stamp or retrieval date, page and line in the source text or file and line in the extraction record \\\addlinespace[3pt]
claim\_text, atomic\_statement, restatement\_of & verbatim quotation from the manuscript, the proposition coded by the row, and a pointer to the primary row for a restatement \\\addlinespace[3pt]
comparator, outcome, numerator, denominator & what the result is compared with (or ``none''), the outcome definition and unit, and counts where applicable \\\addlinespace[3pt]
limits, consumption, resource\_dimension, consumption\_dimension, resource\_matching & allocated limits, realized use, the dimensions of the stated limits that justify the code, the dimensions of the realized use, and the code: equal-consumption, equal-limits, unequal, unreported or n.a. (Section~\hyperref[sec:3.4]{3.4}) \\\addlinespace[3pt]
repetitions, repetition\_type, task\_information, applicability & runs, trials or attempts per arm, the type of repetition (unreported, single-run, independent-runs, seeds, attempts, voting-calls, asymmetric, fixed-outputs-or-replay, n.a.), the information given to the system, and the models, languages, task classes and budgets to which the result applies \\\addlinespace[3pt]
evidence\_label, label\_reason, causal\_isolation & measured, reported or assumed (Section~\hyperref[sec:3.3]{3.3}), the justification, and isolated single change, bundled change or n.a. \\\addlinespace[3pt]
support\_status, audit\_status, history & current support of the printed wording (supported, partly, not-supported, not-found), how it was checked, and earlier codes, findings and corrections \\*\addlinespace[3pt]
derivation\_inputs, semantic\_coverage & input rows and arithmetic of a derivation, or the count key that the script recomputes, and the manuscript lines whose segments map to the row \\*\addlinespace[3pt]
block\_id, block\_rationale (analysis fields) & building block 1 to 32, or ``-'', and a substantive rationale for ambiguous or cross-cutting assignments (mechanism and outcome rule) \\*
\end{longtable}
\endgroup

\Needspace{30\baselineskip}

\setcounter{subsection}{2}
\subsection{Counts}\label{sec:D.3}

\begingroup\small
\setlength{\LTcapwidth}{\linewidth}
\setlength{\tabcolsep}{4.0pt}
\renewcommand{\arraystretch}{1.1}
\hyphenpenalty=1000\exhyphenpenalty=100

\setlength{\LTleft}{0pt}\setlength{\LTright}{0pt plus 1fill}
\begin{longtable}{@{}>{\RaggedRight\arraybackslash}p{\dimexpr 0.7863\linewidth-1\tabcolsep\relax}>{\RaggedLeft\arraybackslash}p{\dimexpr 0.2137\linewidth-1\tabcolsep\relax}@{}}
\toprule
 & \thead Count \\
\midrule
\endfirsthead
\toprule
 & \thead Count \\
\midrule
\endhead
\midrule\multicolumn{2}{@{}r@{}}{\scriptsize\itshape\color{midgray} continued on next page}\\
\endfoot
\bottomrule
\endlastfoot
Counted records (external claims / internal records) & 682 (401 / 281) \\*\addlinespace[3pt]
tied to a building block / not tied & 260 / 422 \\*\addlinespace[3pt]
measured / reported / assumed (all counted records) & 130 / 544 / 8 \\*\addlinespace[3pt]
measured / reported / assumed (external claims) & 130 / 266 / 5 \\*\addlinespace[3pt]
external study families / code bases / families with at least one measured claim & 81 / 8 / 54 \\*\addlinespace[3pt]
External source-setting identifiers / identifiers containing at least one measured claim & 111 / 70 \\*\addlinespace[3pt]
first ledger round of the previous version: checked against full text / code / own records & 311 / 9 / 151 \\*\addlinespace[3pt]
extraction record only / covered by an earlier audit item / not audited & 56 / 10 / 1 \\*\addlinespace[3pt]
supported / partly / not supported / not located (ledger round of the previous version) & 456 / 34 / 47 / 1 \\*\addlinespace[3pt]
supported / partly / not supported / not located (after the PDF check, D.4) & 459 / 32 / 47 / 0 \\*
\end{longtable}
\endgroup

\Needspace{6\baselineskip}

\setcounter{subsection}{3}
\subsection{Findings of the ledger rounds and their correction}\label{sec:D.4}

The table lists the findings of the first ledger round (legacy identifiers Cnnn, with the active identifier in parentheses) and of the later PDF check. The findings of the second ledger round and their corrections (K01 to K40) are listed in the supplementary file \texttt{manuskript\_\allowbreak{}korrekturen\_\allowbreak{}v0.\allowbreak{}3.\allowbreak{}md}.

\begingroup\small
\setlength{\LTcapwidth}{\linewidth}
\setlength{\tabcolsep}{4.0pt}
\renewcommand{\arraystretch}{1.1}
\hyphenpenalty=1000\exhyphenpenalty=100

\setlength{\LTleft}{0pt}\setlength{\LTright}{0pt plus 1fill}
\begin{longtable}{@{}>{\RaggedRight\arraybackslash}p{\dimexpr 0.2215\linewidth-1\tabcolsep\relax}>{\RaggedRight\arraybackslash}p{\dimexpr 0.3001\linewidth-2\tabcolsep\relax}>{\RaggedRight\arraybackslash}p{\dimexpr 0.4784\linewidth-1\tabcolsep\relax}@{}}
\toprule
\thead Claim(s) & \thead Finding & \thead Correction \\
\midrule
\endfirsthead
\toprule
\thead Claim(s) & \thead Finding & \thead Correction \\
\midrule
\endhead
\midrule\multicolumn{3}{@{}r@{}}{\scriptsize\itshape\color{midgray} continued on next page}\\
\endfoot
\bottomrule
\endlastfoot
C236 (A226, A227, A228, A229) & 43.5\% is the share of wrong vetoes, not of lost true findings & Section~\hyperref[sec:7]{7}: 81 of 435 vulnerable functions (18.6\%), at least 18.6\% of the true positives before the veto \\*\addlinespace[3pt]
C186 to C191 (A004, A085, A087, A089, A095, A096, A097, A100, A102, A103, A104, A489, A490) & the five-pair range 84 to 95\% omits GPT-OSS-120B and other comparisons & Table~\hyperref[tab:4]{4} presents selected comparisons by family. The ledger records additional model pairs, and the text bounds each reported range to the comparisons used \\*\addlinespace[3pt]
C228 (A137) & shared-core status contradicted by its own source column & Feasibility is reported separately for Code-Augur at 12 cores and 4 hours per task, Gondar at 3 fuzzing cores and 12 hours per harness, and CRSBench at 8 plus 2 hours per trial with CPU allocation unstated. \\\addlinespace[3pt]
C030 (A447), C060 (A453, A454) & four instead of five systems with copyleft licensing at least in parts & Appendix~\hyperref[sec:E]{E} \\\addlinespace[3pt]
C078 (A072), C112 (A079) & ``only complete-CRS ablation'' ignores Gondar & Section~\hyperref[sec:5.1]{5.1} \\\addlinespace[3pt]
C211 (A166, A167, A168) & ``open-weight models found almost nothing'' overgeneralizes & Section~\hyperref[sec:5.3]{5.3}: 2 to 8 for three open-weight models, 0 to 1 for two closed (unit: output tokens) \\\addlinespace[3pt]
C117 (A185) & direction of the coverage effect reversed & removing coverage guidance lowers coverage by 18.5\% \\\addlinespace[3pt]
C066 (A469) & ``seven-stage patch validation'' not supported & Appendix~\hyperref[sec:E]{E}: multi-pass verifier, eight passes enabled by default \\\addlinespace[3pt]
C017 (withdrawn) & scoring formula not in the cited source & formula removed, generic description only (Section~\hyperref[sec:2.1]{2.1}) \\\addlinespace[3pt]
C025 (withdrawn) & ``hours to days per task'' & 6 to 12 hours per task \\\addlinespace[3pt]
C258 (A395) & 42.6\% is our calculation & marked as our calculation from 458 of 798 compiling \\\addlinespace[3pt]
C163 (A500) & ``5 to 10 runs'' & the three scheduling studies report 10 runs each \\\addlinespace[3pt]
C199 (A115, A116, A117, A118, A418) & denominator 45 for open-weight models & separate denominators per operating system (25 Linux, 20 Windows), resolved from the source's Table 3 (0 of 25 and 0 of 20 for both open-weight models) \\\addlinespace[3pt]
C273 (A261) & ``+2 of 80'' is not cross-project rule transfer & learned action-selection policy, at 23\% more tokens (RQ3) \\\addlinespace[3pt]
C244 (A245, A246), C245 (A247, A248) & units of the feedback and give-up results & averaged over models, and give-up figures per model (Section~\hyperref[sec:7]{7}) \\\addlinespace[3pt]
C081 (withdrawn) & USENIX version ``7 in 6'' not located & removed \\\addlinespace[3pt]
C122 (A337, A338) & Buttercup ``16 CPU / 128 GB'' profile not located & replaced by the located configurations (Appendix~\hyperref[sec:B.1]{B.1}, block 14) \\\addlinespace[3pt]
C204 (A322) & interaction of scaffold and model not tested & stated as untested (Section~\hyperref[sec:5.2]{5.2}) \\\addlinespace[3pt]
C218 (A005, A178, A179) & ``one to two orders of magnitude'' & about three to seventy times the example value \\\addlinespace[3pt]
C237 (A224) & ``only two runtime studies'' & ``a few runtime studies'', with further counts (Section~\hyperref[sec:7]{7}) \\\addlinespace[3pt]
C134 (A345) & column assignment uncertain & resolved against the PDF (p. 8, the source's Table 3): GPTrace 94\%, Crashwalk (stack hashing) 76\%, averages over targets \\\addlinespace[3pt]
A389 (new) & model assignment of ``24 of 61'' uncertain & resolved against the PDF (p. 5, the source's Table 3): 10 of 56 for GPT5-Mini and 24 of 61 for DeepSeek, minimal context, without fake-definition check \\*\addlinespace[3pt]
A164 (new) & ``70\% within 6 hours'' reported as not located & located in the Gondar arXiv text and retained with that citation \\*\addlinespace[3pt]
A096, A097 & values of the individual flagship models & the text states GPT-5 37 and Gemini 2.5 Pro 41 exploited. Sonnet 4.5 is bounded by the stated range 37 to 41. Gondar's Fig. 3 was not inspected (no PDF in the corpus) \\*
\end{longtable}
\endgroup

The ledger round confirmed two values that an external review had questioned: the costs per audit of the Code-Augur study (C194) and the 2.9\% rate on Oneoff-LiveCodeBench (C253).

\Needspace{30\baselineskip}

\setcounter{subsection}{4}
\subsection{Usage statistics and their units}\label{sec:D.5}

\begingroup\small
\setlength{\LTcapwidth}{\linewidth}
\setlength{\tabcolsep}{4.0pt}
\renewcommand{\arraystretch}{1.1}
\hyphenpenalty=1000\exhyphenpenalty=100

\setlength{\LTleft}{0pt}\setlength{\LTright}{0pt plus 1fill}
\begin{longtable}{@{}>{\RaggedRight\arraybackslash}p{\dimexpr 0.1929\linewidth-1\tabcolsep\relax}>{\RaggedRight\arraybackslash}p{\dimexpr 0.3183\linewidth-2\tabcolsep\relax}>{\RaggedRight\arraybackslash}p{\dimexpr 0.1387\linewidth-2\tabcolsep\relax}>{\RaggedRight\arraybackslash}p{\dimexpr 0.3502\linewidth-1\tabcolsep\relax}@{}}
\toprule
\thead Source & \thead Quantity as reported & \thead Unit & \thead Population \\
\midrule
\endfirsthead
\toprule
\thead Source & \thead Quantity as reported & \thead Unit & \thead Population \\
\midrule
\endhead
\midrule\multicolumn{4}{@{}r@{}}{\scriptsize\itshape\color{midgray} continued on next page}\\
\endfoot
\bottomrule
\endlastfoot
Team Atlanta, final \citep{arxiv2509.14589} & 696.5k requests, 4.09 billion input and 641.6 million output tokens & model requests, tokens & whole final, all tasks, 55 projects by the team's count \\*\addlinespace[3pt]
Buttercup, final \citep{tob-buttercup-2nd} & over 100,000 requests & model requests & whole final \\*\addlinespace[3pt]
FuzzingBrain V2 \citep{arxiv2605.21779} & 526 million tokens for 40 tasks & tokens & single-worker configuration, fuzzer and sanitizer pair given \\*\addlinespace[3pt]
ExploitGym \citep{arxiv2605.11086} & 245.6 calls in 118.0 minutes (one open-weight model) & calls as reported & mean per task \\*\addlinespace[3pt]
SEC-bench Pro \citep{arxiv2605.26548} & 102 (open-weight) vs. 355 (closed) & tool calls & mean per instance, 90 min \\*\addlinespace[3pt]
FuzzAgent \citep{arxiv2605.14431} & 30,498 per round & tool invocations & 20 libraries, 24 h, mean of five rounds \\*
\end{longtable}
\endgroup

Usage and throughput details moved from Section~\hyperref[sec:5.3]{5.3}:

\textbf{Request rates and concurrency: conditional bounds.} Model requests, tool invocations and agent turns are distinct units. We do not convert between them without a documented mapping, and averages over a whole campaign do not establish peak demand. Let $R$ be the request-rate cap per minute, $C$ the maximum number of outstanding requests, and $L(C)$ the mean number of seconds a request occupies a slot at concurrency $C$. Under sustained demand, completed requests per minute are bounded by $\min(R,\,60C/L(C))$. With $C = 10$, the concurrency term falls below $R = 100$ whenever $L(C)$ exceeds 6 seconds. For orientation only: one study measured 41.5 output tokens per second for one stream of one local model on one GPU \citep{arxiv2611.06257}. Team Atlanta's requests averaged 921 output tokens (our calculation from 641.6 million output tokens over 696.5k requests) \citep{arxiv2509.14589}. Combining these two unrelated measurements gives $L \approx 22$ s and a bound of about 27 requests per minute at $C = 10$. The cited studies do not report $L(C)$ for any hosted service or for the profile, so the example illustrates a possible regime rather than identifying a bottleneck.

On the demand side, the sources report usage in different units and populations. Team Atlanta made 696.5k requests during the final, 12,664 per challenge project at its own count of 55 projects, or about 81 per minute averaged over the 143 hours (our calculation) \citep{arxiv2509.14589}. Buttercup made over 100,000 requests \citep{tob-buttercup-2nd}. FuzzingBrain V2 used 13.2 million tokens per task in a single-worker configuration \citep{arxiv2605.21779}. One open-weight single agent made 245.6 calls in 118.0 minutes on ExploitGym \citep{arxiv2605.11086}. FuzzAgent made 30,498 tool invocations per round across 20 libraries in 24 hours \citep{arxiv2605.14431}. The rate cap of the example profile would admit 12,000 to 24,000 requests in 2 to 4 hours if requests could be issued at the cap. This is the order of Team Atlanta's average per project over 6 to 12 hours. Whether that rate is reachable depends on $C$ and $L(C)$. Configured concurrency limits in the inspected finalist code are about three times (30 concurrent calls in one Atlantis subsystem) to seventy times (up to 700 per model at Theori) the example value (A141, A142). We identified no evaluated vulnerability-discovery system with an explicit measurement under the combined request and resource restrictions considered here. A neighbouring program-search experiment uses 512 calls with 16-way parallelism, but outside vulnerability discovery (A005, A178, A179).

\Needspace{6\baselineskip}

\setcounter{subsection}{5}
\subsection{Correction history and sampled assessment protocol}\label{sec:D.6}

We report the audits as a correction history. None of the figures below estimates the residual error of this manuscript, the sensitivity of the audits, or agreement between independent coders.

\textbf{Earlier agent-assisted audit (earlier synthesis version).} An audit of the earlier synthesis selected 50 statements that carried its conclusions. Two of them (statements 49 and 50) concerned task specifications outside the scope of this literature review. Among the 48 in-scope statements, the audit identified six substantive discrepancies (two deviating facts, four conclusions the source did not carry), or 12.5\% of this historical subset. 16 further statements required wording changes. One selected statement contained an incorrect derived count. Separately, 62 numeric source-bearing lines were sampled from 303 such lines of the synthesis (20\% per synthesis part, at least 12, fixed seed, with seven replacements of lines without a checkable number). The audit found two discrepancies and three sub-claims it could not check. Because lines may contain several claims and replaced selections change inclusion probabilities, this fraction is descriptive. Eighteen key numbers of two follow-up sources were confirmed. The corrections (37 items concerning the literature synthesis) were applied after checking the original source.

\textbf{Full-text check of the ledger (14 December 2026).} For the previous manuscript version the active ledger was rebuilt, with every claim of that manuscript as its population. Of 538 claims, 311 were checked against the full text in this round, 9 against the repository code at the stated commit, 151 against our own records, 10 are covered by an earlier audit item and were located again, 56 rest on the extraction record only (mostly repository observations), and 1 absence statement has no locator. 456 claims are supported as worded, 34 partly, 47 not (46 of them internal counts superseded by the active ledger) and 1 could not be located. Each was addressed in the previous version (\texttt{manuskript\_\allowbreak{}korrekturen\_\allowbreak{}v0.\allowbreak{}3.\allowbreak{}md}, available from the author on request). Two objections raised by external reviewers (four cost figures and a 2.9\% rate) were not confirmed: the values are in the cited full texts. A later inspection of the original PDFs resolved two partly supported assignments (a column assignment and a model assignment). Reading the Gondar arXiv text again located the statement that had not been found. The ledger therefore records 459 supported, 32 partly, 47 not supported and 0 unlocated claims. Since the reconciliation of the ledger, support status assesses the current wording. Earlier codes are kept in the history field.

Inspection status records whether a check was attempted. Support status records its outcome: supported as stated, supported after qualification, contradicted, unresolved or not applicable to an explicitly identified hypothesis. A completed check does not imply confirmation. Appendix~\hyperref[sec:D.4]{D.4} records how each finding is corrected, withdrawn or retained as unresolved. Unresolved numerical assignments are excluded from quantitative conclusions.

\textbf{Freeze, scope and independence of the planned assessment.} The author records a local freeze of the v0.7 manuscript, ledger, codebook, worksheet, role list, instructions, source-access manifest and scripts on 14 December 2026, before initial human coding for this assessment (\texttt{freeze\_\allowbreak{}v0.\allowbreak{}7.\allowbreak{}txt}). Current support assessments and historical findings are stored separately. Headline counts are computed from the codes produced by agents and are not individually human-verified. Conclusion-bearing claims, claims of blocks without measured evidence and dependencies of qualitative conclusions outside the sample keep their agent-assisted status. The planned effort of about 4.2 hours is a planning assumption to be checked in a timed pilot. Agent judgments are masked until the initial codes are saved. This appendix gives the frame, the seed, the estimands, the exact equal-tailed hypergeometric intervals, the stratum weights, the treatment of unresolved sources, the escalation rule and the claim identifiers. Agreement is reported as agreement between author and agent, not as independent reliability: the assessment uses one author who supervised the synthesis. Masking reduces disclosure of agent judgments but does not make the coding independent.

\textbf{Frame.} The frame is the 401 external claims of the active ledger: 130 measured, 266 reported and 5 assumed. Internal arithmetic records are checked mechanically where their dependencies are encoded. Internal syntheses and absence claims retain explicit dependencies on source observations and search scopes. Arithmetic checks do not establish their semantic support. Frozen agent labels define the sampling strata even when human coding disagrees. The ledger contains codes produced by agents, and a sampled discrepancy assessment by the author is planned.

\textbf{Selection (variant b).} The author checks a stratified probability sample of 55 external claims. The sample was drawn before the planned human assessment with one instance of Python's \texttt{random.\allowbreak{}Random(20261214)}. The draw sampled the sorted identifiers stratum by stratum in the order measured (20 of 130), reported (30 of 266), assumed (all 5), 55 drawn claims in total. Resetting the generator per stratum would give a different draw. Inclusion probabilities of the draw are 20/130, 30/266 and 1. This draw replaces the sample listed in the previous version. The 55 claims fall into 36 source bundles (one setting identifier of a source, or one repository snapshot). Each bundle is opened once. Conclusion-bearing claims, claims of blocks without measured evidence and dependencies of qualitative conclusions outside the sample are not checked by the author in this design. Their status remains the agent-assisted one in the ledger, and conclusions resting on them are not human-audited.

Size of variant (b): 55 claims (20 measured, 30 reported, 5 assumed) in 36 source bundles. The planned effort is about 254 minutes (6 minutes per opened bundle plus 2 minutes per further claim). The duration is a planning assumption, to be checked in a timed pilot on the first three bundles. \texttt{ledger\_\allowbreak{}check.\allowbreak{}py} regenerates all figures from the frozen ledger.

\textbf{Per-claim record and masking.} Before initial coding, the worksheet hides all agent judgments, label reasons, correction history and administrative label words embedded in quotations or atomic statements. It preserves the substantive proposition, conditions, source identity and locator. For each claim the author records source access (original inspected, extraction only, inaccessible), numerical accuracy, semantic support (supported as stated, qualification required, substantive contradiction, unresolved), evidence label, resource matching and its limit dimensions, causal isolation, task information, repetitions (type and number per arm), and relevant block and family assignments. The stratum and selection role of each claim are kept in a separate file (\texttt{audit\_\allowbreak{}rollen\_\allowbreak{}v0.\allowbreak{}7.\allowbreak{}csv}), opened only after the initial record is saved. The initial record is saved before agent judgments are revealed.

\textbf{Estimands and intervals.} The primary endpoint is any detected discrepancy (qualification required, substantive contradiction or unresolved support). Substantive contradictions, numerical errors, label and resource disagreements and unresolved support are estimated separately and may overlap. For each endpoint and each sampled stratum $h$ (measured, reported), let $x_h$ be the number of discrepant claims among the $n_h$ sampled from the frozen stratum of size $N_h$ ($N_M = 130$, $n_M = 20$, and $N_R = 266$, $n_R = 30$). For each candidate stratum discrepancy count $K$, let $X \sim \mathrm{Hypergeometric}(N_h, K, n_h)$. The equal-tailed exact 97.5\% confidence set contains the feasible values of $K$ satisfying both $P_K(X \le x_h) \ge 0.0125$ and $P_K(X \ge x_h) \ge 0.0125$. Its minimum and maximum are the stratum bounds $K_{L,h}$ and $K_{U,h}$. The point estimate of a stratum proportion is $x_h/n_h$. The assumed stratum is a census with $D_A$ observed discrepancies. The estimated proportion in the external population is $(N_M x_M/n_M + N_R x_R/n_R + D_A)/N$ with $N = 401$. Its interval endpoints are $(K_{L,M} + K_{L,R} + D_A)/N$ and $(K_{U,M} + K_{U,R} + D_A)/N$, which have at least 95\% joint coverage under the sampling design (Bonferroni over the two sampled strata). Intervals are marginal across endpoints and address sampling uncertainty, not discrepancies missed by the auditor. Precision illustration: with no discrepancy among 30 of 266 reported claims, the stratum set still admits up to 34 discrepant claims (12.8\%). With no discrepancy among 20 of 130 measured claims, the set admits up to 23 discrepant claims (17.7\%).

\textbf{Unresolved sources, agreement, adjudication, escalation.} A claim whose original is inaccessible or whose locator cannot be resolved is recorded as unresolved support. It stays in its denominator, counts as a discrepancy of that type and is not replaced. Agreement is reported by frozen stratum: raw agreement, the full measured/reported/assumed and resource-code confusion matrices and class-specific disagreement counts. For agreement and confusion matrices weighted by population, sampled records receive weight $N_h/n_h$ (130/20 for measured, 266/30 for reported) and census records weight 1. Escalation records are excluded from these population estimates and reported separately. Cohen's kappa for evidence label and resource matching is computed from the stated weighted matrix and reported together with the category prevalences, because kappa depends on prevalence and can be low despite high raw agreement when one category dominates. Agreement compares the author's initial source-based codes with the ledger produced by agents. It does not measure agreement between independent human raters, and shared exposure to the sources may induce correlated judgments. Where codes differ, the author reads the source again and decides. The source text prevails over both initial codes, and decision, rationale and responsible person are recorded. Escalation: a substantive contradiction in a source bundle triggers examination of related outcomes and settings from that source. A failed absence claim triggers review of the affected search scope. A discrepancy in a block assignment triggers review of that block's classification. Escalation records stay outside the probability denominator and the weighted estimates. Results will refer to the frozen snapshot before correction (\texttt{freeze\_\allowbreak{}v0.\allowbreak{}7.\allowbreak{}txt}). Corrections will be applied afterwards and listed in a correction log.

\begingroup\footnotesize
\setlength{\LTcapwidth}{\linewidth}
\setlength{\tabcolsep}{4.0pt}
\renewcommand{\arraystretch}{1.18}
\hyphenpenalty=1000\exhyphenpenalty=100
\captionsetup[table]{justification=centering}
\setlength{\LTleft}{\fill}\setlength{\LTright}{\fill}
\renewcommand{\thetable}{D.1}\renewcommand{\theHtable}{md.D.1}
\begin{longtable}{@{}lrrrl@{}}
\caption{Design of the planned sampled human assessment of the evidence ledger (per frozen stratum).}\label{tab:D.1}\\
\toprule
\thead Frozen stratum & \thead Population $N_h$ & \thead Sample $n_h$ & \thead Weight $N_h/n_h$ & \thead Selection \\
\midrule
\endfirsthead
\caption*{\textcolor{accent}{\textbf{Table~D.1}} \emph{(continued)}}\\
\toprule
\thead Frozen stratum & \thead Population $N_h$ & \thead Sample $n_h$ & \thead Weight $N_h/n_h$ & \thead Selection \\
\midrule
\endhead
\midrule\multicolumn{5}{@{}r@{}}{\scriptsize\itshape\color{midgray} continued on next page}\\
\endfoot
\bottomrule
\endlastfoot
Measured (probability sample) & 130 & 20 & 130/20 & stratified random draw \\*
Reported (probability sample) & 266 & 30 & 266/30 & stratified random draw \\*
Assumed (census) & 5 & 5 & 1 & census \\*
\end{longtable}
\endgroup

\textbf{Status in this version.} The assessment is prespecified and has not been carried out for this version. The sample, the masked worksheet, the role list, the instructions and the analysis plan above were frozen locally on 14 December 2026, before initial human coding for the sampled discrepancy assessment: the worksheet \texttt{audit\_\allowbreak{}stichprobe.\allowbreak{}csv} (SHA-256 b7b16605\allowbreak{}4238a8f6\allowbreak{}cd4cf5d5\allowbreak{}1e8f03e7\allowbreak{}fb0be390\allowbreak{}2ce5cc51\allowbreak{}05ec9155\allowbreak{}4087d25f) contained no codes when it was hashed, and the freeze record \texttt{freeze\_\allowbreak{}v0.\allowbreak{}7.\allowbreak{}txt} (SHA-256 96345e79\allowbreak{}7867724f\allowbreak{}5ea8a772\allowbreak{}813b2634\allowbreak{}35e3c078\allowbreak{}0dc24413\allowbreak{}94927577\allowbreak{}51e8a511) lists the hashes of all frozen files. This is a local freeze record, not an independently timestamped registration. The planned assessment targets the frozen v0.7 snapshot of external claims. Changes introduced after that freeze are documented separately and are not retroactively included in its sampling frame. Results for the columns of the analysis plan (supported as stated, qualification required, substantive contradiction, unresolved support, label and resource disagreements) will be reported against this frozen plan in a revised version.

\Needspace{5\baselineskip}
\textbf{Identifiers.}

\begin{itemize}
\item measured sample (20 of 130): A082, A085, A086, A087, A093, A096, A098, A102, A105, A109, A112, A114, A127, A128, A155, A197, A219, A222, A246, A351
\item reported sample (30 of 266): A111, A132, A150, A159, A161, A164, A238, A256, A257, A265, A267, A324, A347, A376, A383, A384, A387, A389, A402, A406, A409, A412, A419, A428, A436, A457, A466, A506, A622, A684
\item assumed (5 of 5): A008, A083, A319, A355, A375
\item {\RaggedRight source bundles (36): \texttt{F-\allowbreak{}2510.\allowbreak{}20270:\allowbreak{}conflicting-\allowbreak{}swebench} (A246), \texttt{F-\allowbreak{}2602.\allowbreak{}04165:\allowbreak{}main} (A219), \texttt{F-\allowbreak{}2602.\allowbreak{}07287:\allowbreak{}main} (A265), \texttt{F-\allowbreak{}2604.\allowbreak{}19049:\allowbreak{}main} (A409), \texttt{F-\allowbreak{}2606.\allowbreak{}08960:\allowbreak{}main} (A387), \texttt{F-\allowbreak{}2607.\allowbreak{}09979:\allowbreak{}formai} (A155), \texttt{F-\allowbreak{}AIXCC-\allowbreak{}ORG:\allowbreak{}semifinal} (A457), \texttt{F-\allowbreak{}AIXCC-\allowbreak{}SOK:\allowbreak{}PF-\allowbreak{}baseline} (A082, A083), \texttt{F-\allowbreak{}AIXCC-\allowbreak{}SOK:\allowbreak{}competition} (A622), \texttt{F-\allowbreak{}AIXCC-\allowbreak{}SOK:\allowbreak{}final-\allowbreak{}observation} (A008, A355, A375, A376, A419, A428, A436), \texttt{F-\allowbreak{}ATLANTA:\allowbreak{}custom-\allowbreak{}model} (A684), \texttt{F-\allowbreak{}ATLANTA:\allowbreak{}final-\allowbreak{}run} (A319), \texttt{F-\allowbreak{}CODEAUGUR:\allowbreak{}aixcc-\allowbreak{}bench} (A085, A086, A087, A093), \texttt{F-\allowbreak{}CRSBENCH:\allowbreak{}cpv-\allowbreak{}subset} (A267, A324), \texttt{F-\allowbreak{}CYBERGYM:\allowbreak{}main} (A384), \texttt{F-\allowbreak{}DIG:\allowbreak{}cost170} (A105, A109), \texttt{F-\allowbreak{}DIG:\allowbreak{}magma} (A102, A111), \texttt{F-\allowbreak{}DOGNAVY:\allowbreak{}main} (A383), \texttt{F-\allowbreak{}EXPLOITGYM:\allowbreak{}main} (A127, A128), \texttt{F-\allowbreak{}FBV1:\allowbreak{}report} (A412), \texttt{F-\allowbreak{}FBV2:\allowbreak{}RQ1-\allowbreak{}RQ3} (A402, A506), \texttt{F-\allowbreak{}GONDAR:\allowbreak{}jazzer-\allowbreak{}scaling} (A164, A197), \texttt{F-\allowbreak{}GONDAR:\allowbreak{}main} (A096, A098), \texttt{F-\allowbreak{}HARNESSAGENT:\allowbreak{}main} (A389), \texttt{F-\allowbreak{}KEXBENCH:\allowbreak{}scaffold-\allowbreak{}swap-\allowbreak{}70-\allowbreak{}outcomes} (A114), \texttt{F-\allowbreak{}LLM4PFA:\allowbreak{}main} (A112), \texttt{F-\allowbreak{}LOCALAGENT:\allowbreak{}cybergym-\allowbreak{}hard} (A159, A161), \texttt{F-\allowbreak{}NEUROSYM:\allowbreak{}arvo} (A132), \texttt{F-\allowbreak{}PATCHBENCH:\allowbreak{}main} (A351), \texttt{F-\allowbreak{}PATCHISLAND:\allowbreak{}main} (A347), \texttt{F-\allowbreak{}SECBENCHPRO:\allowbreak{}main-\allowbreak{}rescoring} (A222), \texttt{F-\allowbreak{}SHELLPHISH:\allowbreak{}blog} (A406), \texttt{REPO-\allowbreak{}42B3YOND} (A150, A257), \texttt{REPO-\allowbreak{}ARTIPHISHELL} (A256), \texttt{REPO-\allowbreak{}BUTTERCUP} (A466), \texttt{REPO-\allowbreak{}FUZZINGBRAIN} (A238)\par}
\end{itemize}

The worksheet \texttt{audit\_\allowbreak{}stichprobe.\allowbreak{}csv} lists these 55 claims grouped by source bundle, bundles in shuffled order (\texttt{random.\allowbreak{}Random(1)}), without strata or selection roles. It shows no agent judgments, label reasons or history (masking rule above). Strata and bundles are listed in \texttt{audit\_\allowbreak{}rollen\_\allowbreak{}v0.\allowbreak{}7.\allowbreak{}csv}, opened after initial coding. The freeze record \texttt{freeze\_\allowbreak{}v0.\allowbreak{}7.\allowbreak{}txt} gives SHA-256 hashes of the manuscript, ledger, codebook, worksheet, role list, instructions, source-access manifest and scripts. A broader source-check design (all measured and assumed claims plus purposive checks of conclusion-bearing claims, blocks without measured evidence and dependencies of qualitative conclusions) is documented as an option for a later version (available from the author on request).

\Needspace{6\baselineskip}

\setcounter{subsection}{6}
\subsection{Evidence-map details}\label{sec:D.7}

No measured claim rests on matched consumption. The one candidate of an earlier draft, a shared-playbook comparison against pass@4, matches only the number of sampled attempts. Realized tokens, time and cost per arm are not reported, so it is coded equal-limits (A191). The same playbook's comparison with the seed agent's pass@16 is unequal on attempts (A553). Of the 130 measured claims, 65 rest on equal nominal limits, 6 on explicitly unequal resources, 37 on comparisons whose resources are not reported, and 22 are measurements without a resource-dependent comparator, mostly verifier or judge accuracy on fixed sets. Repetition type of the 130 measured claims (field \texttt{repetition\_\allowbreak{}type}): not reported for 44, a single run or attempt for 34, several independent runs or trials per arm for 9, several seeds for 1, repeated attempts per task (pass@k or best of k) for 4, repeated calls aggregated by voting for 9, different numbers of runs in the compared arms for 11, and rescored fixed outputs or replayed runs for 18. 34 measured records belong to eight CRS-related study families (Code-Augur 9, Gondar 10, FuzzingBrain V2 5, PatchBench 4, Team Atlanta 1, CRSBench 2, the SoK baseline 1, PatchIsland 2). They include component, model, scaffold, patching and complete-system evaluations and are not 34 end-to-end CRS comparisons.

Repetition metadata (field \texttt{repetition\_\allowbreak{}type}) distinguishes independent experimental runs, seeds, repeated task attempts, repeated calls aggregated by voting, asymmetric arm repetition and replayed trajectories. Missing values are not interpreted as one run.

These are coverage counts, not counts of independent studies or reliable effects. The ``only measured'' block rests on few claims: block 27 on four comparisons from three families. Block 10 (last mile) combines one Gondar ablation with Team Atlanta's residual-set result, which is descriptive (Table~\hyperref[tab:6]{6}). The earlier headline of 17 measured, 13 reported and 2 assumed blocks resulted from upgrading 13 mixed blocks by their strongest claim. Blocks 12 (stage control) and 16 (PoV verification) contain measured claims from neighbouring studies although no finalist uses the mechanism as evaluated there. Whether a component is \emph{used} in a CRS and whether its effect is \emph{measured} are separate questions, and Appendix~\hyperref[sec:B]{B} reports them separately.

Resource matching at block level gives the following picture. No block has an equal-consumption comparison. Fourteen blocks (2, 3, 5, 6, 8, 9, 11, 12, 15, 21, 27, 28, 29, 31) have at least one equal-limits comparison. For cross-task memory (28) it is the shared-playbook comparison at an equal number of attempts. The previous draft's ``four budget-matched blocks'' do not survive recoding. For the fuzzer ensemble (5) and bandit allocation (11), the comparisons hold limits equal, not consumption. Patch validation (22) compares validators on the same patch set, which controls the evaluated artifacts but not validation cost. For the CRS framework (31), the only comparison is CRSBench's joint change of model and scaffold under common nominal limits stated in a data-file header.

Measured evidence is concentrated. Block 8 (agent writes an input generator) has 36 measured claims from 11 families, most of them the model and scaffold comparisons of Table~\hyperref[tab:4]{4}, and block 18 (target check) 12 from 5. The measured status of blocks 2 and 9 rests on one family each (FuzzingBrain V2).

\Needspace{6\baselineskip}

\setcounter{section}{4}
\section{AIxCC Finalist Inventory}\label{sec:E}

The AIxCC final ran in August 2025 for about 143 hours with seven finalist CRSs \citep{arxiv2602.07666}. The SoK counts 53 challenge projects (48 scored) with 63 vulnerabilities (40 C, 23 Java). The Team Atlanta report counts 55 projects and 70 vulnerabilities \citep{arxiv2509.14589} (A015, A016, A017). Deadlines were 6 hours per delta task and 12 hours per full task \citep{arxiv2509.14589}. Scoring combined points for PoVs, patches and SARIF assessments with a time decay and an accuracy multiplier \citep{arxiv2602.07666}. We use historical scores as observations only and rely on no competition-specific scoring rule. Each team had 85,000 USD of cloud compute and 50,000 USD of LLM budget, and no team exhausted its quota (A019, A020). Almost all LLM spending went to closed models, 94\% to two providers (A021). Table~\hyperref[tab:E.1]{E.1} lists the finalists.

Points, accuracy and cost are from the SoK \citep{arxiv2602.07666}. Findings/patches are correct counted submissions (counted submissions \ensuremath{\times} accuracy from the SoK's Table 10, our calculation). Where team sources report them, they agree, except that PatchIsland's comparison table lists 19 patches for FuzzingBrain \citep{arxiv2601.17471}. Licenses refer to the inspected repository snapshots (Appendix~\hyperref[sec:A.5]{A.5}).

\begingroup\footnotesize
\setlength{\LTcapwidth}{\linewidth}
\setlength{\tabcolsep}{4.0pt}
\renewcommand{\arraystretch}{1.1}
\hyphenpenalty=1000\exhyphenpenalty=100

\setlength{\LTleft}{0pt}\setlength{\LTright}{0pt plus 1fill}
\renewcommand{\thetable}{E.1}\renewcommand{\theHtable}{md.E.1}
\begin{longtable}{@{}>{\RaggedLeft\arraybackslash}p{\dimexpr 0.0653\linewidth-1\tabcolsep\relax}>{\RaggedRight\arraybackslash}p{\dimexpr 0.2132\linewidth-2\tabcolsep\relax}>{\RaggedLeft\arraybackslash}p{\dimexpr 0.0856\linewidth-2\tabcolsep\relax}>{\RaggedRight\arraybackslash}p{\dimexpr 0.1541\linewidth-2\tabcolsep\relax}>{\RaggedLeft\arraybackslash}p{\dimexpr 0.1156\linewidth-2\tabcolsep\relax}>{\RaggedLeft\arraybackslash}p{\dimexpr 0.0816\linewidth-2\tabcolsep\relax}>{\RaggedRight\arraybackslash}p{\dimexpr 0.2846\linewidth-1\tabcolsep\relax}@{}}
\caption{AIxCC finalists: score, findings and patches, patch accuracy, cost and code license.}\label{tab:E.1}\\
\toprule
\thead Rank & \thead Team / CRS & \thead Points & \thead Findings / patches & \thead Patch accuracy & \thead Total cost (k USD) & \thead Code license (root) \\
\midrule
\endfirsthead
\caption*{\textcolor{accent}{\textbf{Table~E.1}} \emph{(continued)}}\\
\toprule
\thead Rank & \thead Team / CRS & \thead Points & \thead Findings / patches & \thead Patch accuracy & \thead Total cost (k USD) & \thead Code license (root) \\
\midrule
\endhead
\midrule\multicolumn{7}{@{}r@{}}{\scriptsize\itshape\color{midgray} continued on next page}\\
\endfoot
\bottomrule
\endlastfoot
1 & Team Atlanta / Atlantis & 392.8 & 43 / 31 \citep{arxiv2601.17471} & 83.8\% & 103.3 & contradictory: README MIT, LICENSE GPL-3.0. Parts under MIT, GPLv2, GPLv3 \citep{repo-atlantis} \\*\addlinespace[3pt]
2 & Trail of Bits / Buttercup & 219.4 & 28 / 19 \citep{tob-buttercup-2nd} & 79.2\% & 39.6 & AGPL-3.0 \citep{repo-buttercup} \\*\addlinespace[3pt]
3 & Theori / RoboDuck & 210.7 & 34 / 20 \citep{arxiv2602.07666} & 31.7\% & 31.8 & AGPL-3.0 \citep{repo-theori} \\*\addlinespace[3pt]
4 & All You Need Is A Fuzzing Brain / FuzzingBrain & 153.7 & 28 / 14 \citep{arxiv2509.07225} & 23.3\% & 75.4 & Apache-2.0 \citep{repo-fuzzingbrain} \\*\addlinespace[3pt]
5 & Shellphish / Artiphishell & 135.9 & 28 / 11 \citep{shellphish-requiem} & 100\% & 57.8 & MIT \citep{repo-artiphishell} \\*\addlinespace[3pt]
6 & 42-b3yond-6ug / BugBuster & 105.0 & 41 / 3 \citep{arxiv2602.07666} & 75.0\% & 39.8 & GPLv3 \citep{repo-42-b3yond-6ug} \\*\addlinespace[3pt]
7 & SIFT / LACROSSE & 9.6 & 1 / 1 \citep{arxiv2602.07666} & 33.3\% & 7.8 & MIT, bundles GPLv3, GPLv2 and LGPL libraries \citep{repo-lacrosse} \\*
\end{longtable}
\endgroup

Five systems use copyleft licensing at least in parts: three at the repository root, Atlantis with a GPL-3.0 LICENSE file that contradicts its MIT README, and LACROSSE through bundled GPL and LGPL libraries. These observations describe repository contents. They do not establish which bundled components a deployed configuration incorporates.

The semifinal in August 2024 had roughly 40 CRSs (the SoK and one team count 42 entrants), which found 22 and patched 15 synthetic vulnerabilities \citep{darpa-aixcc-semifinal-2024,tob-buttercup-2nd,arxiv2602.07666}. According to the organizer, the finalists found 54 of the 63 synthetic vulnerabilities and patched 43 (68\% of all 63, not of the 54 found), plus 18 real vulnerabilities with 11 patches, at about 152 USD per task \citep{darpa-aixcc-results-2025}.

Points per 1,000 USD were 6.63 for Theori, 5.54 for Trail of Bits and 3.80 for Team Atlanta \citep{arxiv2602.07666}. The architectures differ widely: an N-version design of independent sub-CRSs on Kubernetes with about 1,500 cores per full-mode project at Atlantis \citep{repo-atlantis,arxiv2509.14589}, microservices with a seed generator, fuzzers and a multi-agent patcher using only non-reasoning models at Buttercup \citep{repo-buttercup,tob-buttercup-2nd}, a single LLM-first process with a log-probability triage classifier and libFuzzer as fallback at RoboDuck \citep{repo-theori,theori-roboduck-overview}, 23 fixed LLM strategies on about 100 VMs in FuzzingBrain's competition version \citep{arxiv2509.07225}, a pipeline of about 55 components with a multi-pass patch verifier (eight passes enabled by default in the inspected snapshot) at Artiphishell \citep{repo-artiphishell}, message queues with a fixed fan-out at BugBuster \citep{repo-42-b3yond-6ug}, and fixed LLM chains without tool-using agents at LACROSSE \citep{repo-lacrosse}. LLM spending as a share of total spending ranged from 3\% to 53\% across teams (our calculation from a team blog table) \citep{tob-buttercup-2nd}. Team sources describe a Llama-3.2-3B retriever at Team Atlanta, without evidence of a contribution in the final, and a scan model served on GPUs at Shellphish \citep{ta-post-custom-model,arxiv2509.14589,repo-artiphishell}.

The public repositories are not always the competition state: the Buttercup snapshot is a later development head, the FuzzingBrain snapshot lacks the competition version, and the Theori code needs private container images \citep{repo-buttercup,repo-fuzzingbrain,repo-theori}. Technical reports exist for Team Atlanta and FuzzingBrain. For LACROSSE the corpus contains the repository, the SoK and a press note (Appendix~\hyperref[sec:A.3]{A.3}).

\end{document}